\documentclass[fleqn,usenatbib]{mnras}

\usepackage{newtxtext,newtxmath}

\usepackage[T1]{fontenc}

\DeclareRobustCommand{\VAN}[3]{#2}
\let\VANthebibliography\thebibliography
\def\thebibliography{\DeclareRobustCommand{\VAN}[3]{##3}\VANthebibliography}

\usepackage{graphicx}	
\usepackage{amsmath}	
\usepackage{rotating}
\usepackage{subcaption}

\newcommand{\Gaia}{\textit{Gaia}}
\newcommand{\todchi}{\textit{TOD}\ensuremath{\chi}}

\newcommand{\Teff}{$T_\mathrm{eff}$}
\newcommand{\logg}{$\log{g}$}
\graphicspath{{Paper3_images/}}

\newcommand{\qSAAD}{\ensuremath{q_{\mathrm{Saad}}}}

\defcitealias{saad_spectroscopic_2026}{Saad26}

\providecommand{\chisq}{\ensuremath{\chi^2}}
\providecommand{\sini}{\ensuremath{\sin{i}}}

\providecommand{\msun}{\ensuremath{\mathrm{M}_\odot}}

\providecommand{\yr}{\ensuremath{\mathrm{yr}}}
\providecommand{\au}{\ensuremath{\mathrm{au}}}

\providecommand{\mass}[1]{\ensuremath{M_{\mathrm{#1}}}}
\providecommand{\kay}[1]{\ensuremath{K_{\mathrm{#1}}}}
\providecommand{\teff}[1]{\ensuremath{T_{\mathrm{eff, #1}}}}
\providecommand{\vel}[1]{\ensuremath{v_{\mathrm{#1}}}}

\providecommand{\sma}[1]{\ensuremath{a_{\mathrm{#1}}}}
\providecommand{\flux}[1]{\ensuremath{f_{\mathrm{#1}}}}
\providecommand{\period}{\ensuremath{P}}

\title[Untangling binary systems with single-epoch APOGEE spectra]{Untangling binary star systems with single-epoch APOGEE spectra}

\author[R. Seeburger et al.]{
Rhys Seeburger, $^{1,2}$\thanks{E-mail: l.m.seeburger@ljmu.ac.uk (RS)} 
Andrew K. Saydjari, $^{3,4}$ \thanks{Hubble Fellow} 
Hans-Walter Rix, $^{1}$
Johanna Müller-Horn, $^{1,5}$
Kareem El-Badry, $^{6}$
\newauthor
Jaime Villaseñor, $^{1}$
Jiadong Li, $^{1}$
Ben Pennell, $^{1,5}$
Christian Moni Bidin, $^{7}$
Juna Kollmeier, $^{8}$
\newauthor
Richard Lane, $^{9}$
Alexandre Roman Lopes, $^{10}$
Serat Saad, $^{11}$
Abhinna Sundar Samantaray, $^{5,12}$
\newauthor
Sergio Sánchez-Sanjuán, $^{13}$
Andrew Tkachenko, $^{14}$
and
José G. Fernández-Trincado $^{9}$
\\
$^{1}$Max Planck Institute for Astronomy, Koenigstuhl 17, 69117 Heidelberg, Germany\\
$^{2}$Astrophysics Research Institute, Liverpool John Moores University, 146 Brownlow Hill, Liverpool L3 5RF, United Kingdom\\
$^{3}$Princeton University, Princeton, NJ 08544, United States\\
$^{4}$Department of Astronomy, New Mexico State University, Las Cruces, NM 88001 United States\\
$^{5}$Universität Heidelberg, Department of Physics and Astronomy, Im Neuenheimer Feld 226, 69120 Heidelberg, Germany\\
$^{6}$California Institute of Technology, 1200 E California Blvd, Pasadena, CA 91125, United States\\
$^7$ Instituto de Astronomía, Universidad Católica del Norte, Av. Angamos 0610, Antofagasta, Chile \\
$^{8}$ The Observatories of the Carnegie Institution for Science, 813 Santa Barbara Street, Pasadena, CA 91101, United States \\
$^{9}$ Centro de investigación en Astronomía, Facultad de Ingeniería, Ciencia y Tecnología, Universidad Bernardo O’Higgins, Av. Viel 1497, Santiago, 8370993, Chile \\
$^{10}$ Departamento de Astronomia, Universidad de La Serena, Avenida Raúl Bitrán Nachary 1305, La Serena, Chile \\
$^{11}$ Department of Astronomy, The Ohio State University, 4055 McPherson Laboratory, 140 West 18th Avenue, Columbus, Ohio 43210-1106, United States \\
$^{12}$Astronomisches Rechen-Institut, Zentrum f\"{u}r Astronomie der Universit\"{a}t Heidelberg, M\"{o}nchhofstra\ss e 12-14, 69120 Heidelberg\\
$^{13}$ Instituto de Astronomía, UNAM, Campus Ensenada, Mexico \\
$^{14}$ Institute of Astronomy, KU Leuven, Celestijnenlaan 200D, 3001, Leuven, Belgium \\
}

\date{Accepted XXX. Received YYY; in original form ZZZ}

\pubyear{\the\year{}}

\begin{document}
\label{firstpage}
\pagerange{\pageref{firstpage}--\pageref{lastpage}}
\maketitle

\begin{abstract}

The third \Gaia\ data release provides $\sim$440,000 non-single-star (NSS) solutions – astrometric, spectroscopic (SB1, SB2), and eclipsing – the largest homogeneous ensemble of binary orbits to date. Yet most characterise their systems only incompletely: astrometric orbits constrain the photocentre rather than the components, and the limited resolution and optical bandpass of Gaia's RVS mean double-lined systems may be catalogued as single-lined. In both cases, the components' flux ratio and effective temperatures are the missing quantities for a physical characterisation of the two stars. Here we constrain \flux{H}, \teff{A}, and \teff{B}, for Gaia NSS binaries using $\sim$60,000 APOGEE visit spectra, whose resolving power ($R\approx22{,}500$) is double that of RVS and whose $H$-band coverage aids detection of cool secondaries. We fit each visit with pairs of synthetic spectra, minimising the 2D-\chisq\ surface over both component velocities, with stellar parameters drawn from isochrones and constrained by \Gaia\ and 2MASS photometry. Injection tests show we are sensitive to secondaries with velocity separations $\gtrsim 20\,$km\,s$^{-1}$ and $\flux{H} \gtrsim 0.2$ ($q = \mass{B}/\mass{A} \gtrsim 0.6$ on the main sequence), with recovery most efficient for main-sequence primaries and declining for luminous giants. We confirm SB2 status in 76\% of \Gaia\ SB2 visits, and flag $\sim$9\% of \Gaia\ SB1 visits and $\sim$15\% of astrometric-binary visits as double-lined. We sketch four applications: breaking the photocentre degeneracy of astrometric orbits; identifying SB1s with potential compact companions; testing orbital inclinations via the binary mass function; and extracting epoch RVs for both components.
\end{abstract}



\section{Introduction}\label{sec:introduction}

A large fraction of all stars are members of binary or higher-order
multiple systems \citep{raghavan_survey_2010, duchene_stellar_2013,
moe_mind_2017}, and at the distances probed by
even surveys of the nearest binaries, the vast majority of these systems are
spatially unresolved. Their binary nature must therefore be inferred
indirectly: astrometrically, from the orbital wobble of the
photocentre \citep[eg.][]{halbwachs_gaia_2023, penoyre_binary_2020, belokurov_unresolved_2020};
photometrically, from eclipses or from colours and magnitudes
inconsistent with a single star \citep[e.g.][]{el-badry_discovery_2018}; or spectroscopically, from composite
spectra or from radial velocity (RV) variability \citep[e.g.][]{traven_galah_2020}. Each of these
channels is incomplete in its own way, and each suffers from false
positives and false negatives. One quantity is pertinent to them all: the
flux ratio between the components. It carries information about the mass and
temperature ratios of the components, determines the amplitude of the
astrometric and photometric signals, and sets the detectability of
the secondary's spectral lines \citep[e.g.][]{perez-couto_methodology_2024, gonzalez_detection_2024}. Yet it is precisely this quantity
that most binary detections do not deliver.

\medskip

The third \Gaia\ data release \citep{gaia_collaboration_gaia_2023}
transformed the field of binary stars by providing a vast and homogeneous
sample of binary orbits: some 440,000 non-single-star (NSS)
solutions \citep{gaia_collaboration_arenou_2023}, derived from
astrometry \citep[``Orbital'';][]{halbwachs_gaia_2023}, from Radial Velocities (RVs)
measured with the Radial Velocity Spectrometer
\citep[RVS;][]{cropper_gaia_2018} as single- or double-lined
spectroscopic orbits (SB1, SB2), from photometry as eclipsing
systems \citep{mowlavi_gaia_2023}, and from combinations thereof.
This catalogue has spawned a renaissance in binary-star
astrophysics, \citep[see][for a review]{el-badry_gaias_2024}
most prominently the identification of binaries with compact
companions: dormant black holes
\citep{el-badry_sun-like_2023, el-badry_red_2023,gaia_collaboration_bh3_2024},
a population of neutron-star candidates
\citep{el-badry_population_2024}, and censuses of white dwarf
companions \citep{shahaf_triage_2023, shahaf_triage_2024}.

\medskip

There are two limitations of Gaia's NSS catalogue that motivate the present work.
First, the spectroscopic classifications are not perfect: at the RVS
resolution of $R \sim 11{,}500$ and in \Gaia's red-optical RVS band,
a genuine SB2 with a modest velocity separation, or with a cool,
red secondary, may well be catalogued as an SB1 -- and occasionally
vice versa. Second, and more fundamentally, an astrometric orbit
constrains only the motion of the \emph{photocentre}. Converting the
photocentre semimajor axis into the semimajor axes of the two
components -- that is, into a full dynamical characterisation of the
system -- requires knowledge of both the mass ratio $q = \mass{B}/\mass{A}$ and the flux
ratio $\flux{}=F_{\textrm B}/F_{\textrm A}$ \citep{shahaf_triage_2019, penoyre_binary_2020}. Here, we label the more luminous, generally more massive component as \textbf{A}, with the companion, whether seen or unseen, labelled \textbf{B}. The spectral and photometric fit provides the component properties and hence $q$, while the same model gives the relevant bandpass flux ratio. The triage of astrometric binaries into those with main-sequence, close-binary, or compact companions rests entirely on assumptions about this flux
ratio \citep{shahaf_triage_2019}. Consequently, the components' flux ratio 
is the one missing number that can turn a \Gaia\ photocentre orbit into two
component orbits.

\medskip

Here we show that near-infrared spectroscopy at high spectral resolution of $R \sim 22{,}500$ can often supply this information for objects in the Gaia NSS catalogue,
even with data at only one epoch.
As part of the Milky Way Mapper \citep{bowen_optical_1973, gunn_25_2006, smee_multi-object_2013} programme of SDSS-V
\citep{SDSS-V},
the two APOGEE spectrographs \citep{majewski_apache_2017,
wilson_apache_2019} at Apache Point Observatory in New Mexico, USA, and Las Campanas  Observatory, Chile, have to date
obtained over 80,000 visit spectra of targets with \Gaia\ NSS solutions.
These $H$-band spectra, at $R \sim 22{,}500$, offer twice the
resolving power of the RVS, and their infrared bandpass favours the
detection of spectral features from cool secondaries, whose relative contribution to the
total light is largest at long wavelengths. Moreover, for main-sequence pairs the
flux ratio varies little across the $H$ band, so \flux{H} is a well-defined quantity. We infer it from the best-fitting pair of isochrone-constrained templates and can then translate it, via stellar models, into the $G$-band flux ratio that
the astrometric solution requires \citep[e.g.][]{bailer-jones_component_2026}. The conversion is reliable provided that the fitted component temperatures are accurate and the adopted models reproduce the $G-H$ colours of both components; it is least secure for large temperature contrasts or cool secondaries, where $G-H$ changes steeply with temperature. Most of these spectra are single-epoch snapshots; they cannot, by themselves, constrain
orbits, but they can reveal a second set of lines and measure the
components' flux ratio and temperatures.

\medskip

APOGEE has a proven track record as a binary-finding machine.
Multi-epoch RV monitoring has yielded orbits and close-binary
statistics \citep{price-whelan_joker_2017, price-whelan_close_2020, mazzola_close_2020},
cross-correlation analyses have produced catalogues of thousands of
double-lined systems \citep{kounkel_double-lined_2021}, and direct
spectral decomposition -- fitting composite spectra whose components
are constrained to lie on a single isochrone -- has been shown to
identify binaries with mass ratios $q \gtrsim 0.4$ even without any
velocity separation between the components \citep{el-badry_signatures_2018, el-badry_discovery_2018};
similar work exists for other surveys
\citep[e.g.][]{traven_galah_2020}. To our knowledge, previous work has not tied APOGEE systematically to the \Gaia\ NSS catalogue, with flux
ratios and component parameters that are constrained to be
photometrically and evolutionarily self-consistent, which is the
combination the astrometric applications require.

\medskip
 
That is what we set out to do in this work. We analyse the APOGEE spectra of
\Gaia\ NSS targets with \todchi,
a two-dimensional \chisq\ minimisation over pairs of synthetic component spectra, closely analogous to the TODCOR two-dimensional cross-correlation algorithm \citep{zucker_study_1994}. For Gaussian, uncorrelated noise, maximising the
normalised cross-correlation is equivalent to minimising \chisq\ with the
template amplitudes optimised at each trial velocity
\citep{zucker_cross-correlation_2003}, provided that the template norm and the
set of contributing pixels do not vary with velocity. Our formulation extends
this to pixel-dependent uncertainties and masked spectral regions, which is not possible with a standard cross-correlation. Additionally, it fixes the component flux ratio at each
$(v_A, v_B)$ via the isochrone location of the models.

\medskip

The template pairs for the (putative) two luminous binary components are physically constrained rather than being treated as free parameters:
they are drawn from PARSEC isochrones \citep{bressan_parsec_2012},
synthesised with \verb|Korg.jl| \citep{wheeler_korg_2023,
wheeler_korg_2024}, and required to be consistent with the \Gaia\
and 2MASS \citep{skrutskie_two_2006} photometry of each target, with
initial stellar parameters and extinctions taken from the catalogue of \citet{zhang_unveiling_2024}, based on \Gaia\ BP/RP spectra (often shortened as XP spectra). For each visit spectrum
\todchi\ thus obtains a classification as SB1 or SB2, RVs for one or both
components, and the $H$-band flux ratio -- measured for SB2s, a global, approximate
upper limit for SB1s -- together with masses, temperatures and
gravities anchored to the isochrones.

\medskip

The paper is organised as follows. Section~\ref{sec:paper3method}
describes the sample, the templates, and the \todchi\ fitting
procedure. Section~\ref{sec:validation} validates the method on synthetic APOGEE-like
observations and establishes the minimum flux ratio and velocity
separation to which we are sensitive. Section~\ref{sec:results_discussion} presents the
resulting classifications and parameters and compares them with the
\Gaia\ NSS labels. Section~\ref{sec:applications} demonstrates four applications that
combine the APOGEE measurements with \Gaia\ orbital solutions: the
removal of the degeneracy of astrometric orbits, the identification of candidate
compact-object companions among SB1s, consistency tests of
inclinations via the binary mass function, and epoch-RV comparisons
with \Gaia\ spectroscopic orbits. We summarise our findings and outline future
work in Section~\ref{sec:conclusion}.

We make the catalogue available at \href{https://doi.org/10.5281/zenodo.24746663}{doi.org/10.5281/zenodo.24746663}.

\section{Method} \label{sec:paper3method}

\subsection{Target Selection}

\begin{figure}
    \centering
    \includegraphics[width=\linewidth]{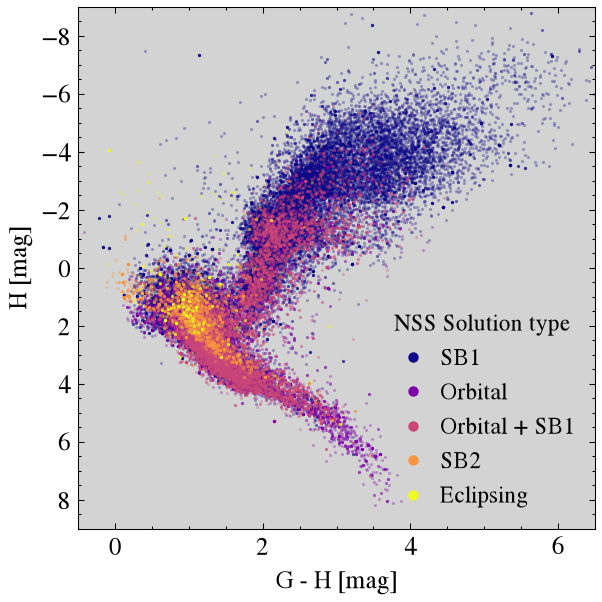}
    \caption[CMD of the sample considered in this work.]{CMD of the sample considered in this work. Photometry is from \Gaia\ and 2MASS, with absolute magnitudes shown based on distances from \citet{bailer-jones_estimating_2021}. Dots are coloured by their NSS solution type from \Gaia\ and sorted from most to least common.}
    \label{fig:CMD}
\end{figure}

\medskip

We select all spectra in the APOGEE Internal Product Launch 4 (IPL-4, data-reduction pipeline version 1.5, last visit MJD 60708, accessed 25th March 2026) catalogue, for which a \Gaia\ NSS solution is available by cross-matching the catalogues on the \Gaia\ source-id. We do this regardless of the type of NSS solution provided in \Gaia\ (Astrometric, SB1, SB2, Eclipsing, Astrometric+SB1). Further, we cross-match with the catalog from \cite{zhang_unveiling_2024} to get initial estimates of the effective temperature and surface gravity of the single star model from \Gaia\ XP spectra. \citet{zhang_unveiling_2024} also provide the relevant extinction for each target, which we adopt. We remove the extinction \citep[as given by][]{zhang_unveiling_2024} in the 2MASS \textit{H}-band and \Gaia\ \textit{G}-band. By combinding this extinction with distances from \citet{bailer-jones_estimating_2021}, we can place the targets on a de-reddened colour-magnitude diagram (CMD) in \textit{H}-magnitude and \textit{G}-\textit{H} colour. This diagram is shown in Figure \ref{fig:CMD}.

\medskip

Treating each visit to the same target separately, we find 89,565 APOGEE spectra. They are classified as SB1, SB2, Orbital (astrometric solution), Eclipsing (eclipsing binaries) and Orbital + SB1 (combined astrometric and SB1 spectroscopic solution), with numbers in each category shown in the first row in Table \ref{tab:apogee}.

\begin{figure}
    \centering
    \includegraphics[width=\linewidth]{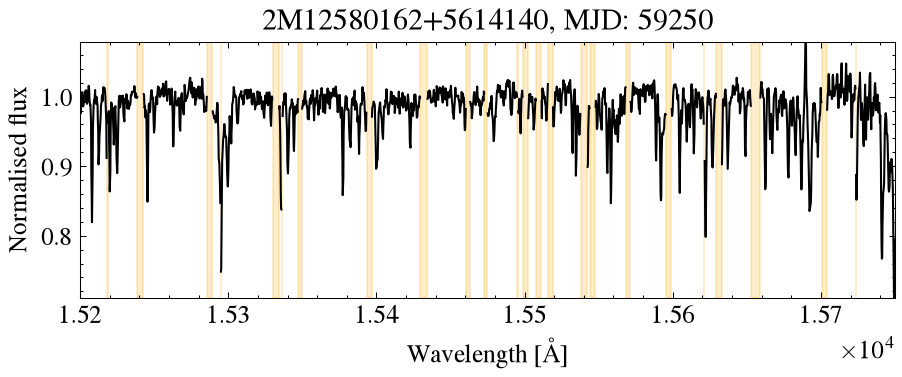}
    \caption[An example APOGEE spectrum.]{An example APOGEE spectrum, limited to the wavelength range considered in this analysis. Areas contaminated by skylines and other potentially spurious features are masked out (i.e. flux set to NaN), see yellow shaded areas.}
    \label{fig:spectrum}
\end{figure}

\medskip

The spectra are delivered by SDSS on a standard wavelength grid (with $\Delta \log{\lambda} = 6 \times 10^{-6}$), and we normalise using a running median filter. The spectra are already pseudo normalised, but we perform this step to improve the comparison with the template spectra, which we also process this way. We consider the wavelength range from 15200 - 15750 \AA\ to avoid edge-effects on the chips, and mask out areas of the spectrum with significant sky lines and bad pixels \citep[as indicated by the APOGEE Data Reduction Pipeline; see Section 4.2 in][]{SDSSV_DR19}. We identify the sky lines by averaging the model sky spectrum fit for each visit spectrum and mask out the 5\% of pixels with the highest flux. These regions are dominated by signal from the Earth's atmosphere and can lead to spurious results in \todchi\ which is focussed on modelling stellar absorption lines. An example spectrum is shown in Figure \ref{fig:spectrum}.

\medskip

We remove visit spectra with S/N below 50 and those with obvious data problems (such as all-NaN fluxes). We are left with a total of 60,593 spectra, distributed among the different categories by \Gaia\ as shown in the second row in table \ref{tab:apogee}. Of these targets, 25,959 have one associated visit, 5,499 have two, and the remaining 4,221 targets have three or more. The highest number of visits for a single target is 62.

\begin{table*}
\begin{tabular}{|l|l|l|l|l|l||l|l}
\hline
         & Orbital + SB1 & Eclipsing & Orbital & SB1   & SB2 & \textbf{TOTAL} & Number of targets \\ \hline
Pre-Cut   & 17590  (19.6\%) & 1292 (1.4\%) & 20074 (22.4\%)  & 47792 (53.4\%) & 2817 (3.1\%) & 89565 & 46241 \\ \hline
Post-Cut  & 13061  (21.6\%) & 503 (0.8\%) & 7918 (13.1\%)  & 36671 (60.5\%) & 2440 (4.0\%) &  60593 & 35679 \\ \hline
\end{tabular}
\caption[Number of APOGEE spectra with associated \Gaia\ NSS categories considered in this work]{The number of spectra considered in this work and their associated \Gaia\ NSS categories. Each cell also contains the percentage of the total sample that each category represents.}
\label{tab:apogee}
\end{table*}

\subsection{Binary Template Spectra}

At its core, our method performs 2D \chisq\ minimisation and ascertains the best-fit velocity shifts for each spectral component. We term our method \todchi, in reference to the 2D cross-correlation (CC) algorithm TODCOR, developed by \cite{zucker_study_1994}. The main difference between the methods is the use of the CC in TODCOR, which lends itself well to a Fast Fourier Transform (FFT) formalism, significantly speeding up computation. Conversely, \todchi\ utilises \chisq\ as a metric, incorporating error on the observed spectra into the optimisation, but forgoing the speed afforded by FFT. Explicitly, for an observed spectrum $S_i^{\textrm obs}$ with uncertainties
$\sigma_i$, and synthetic templates $T_A$ and $T_B$,
\begin{equation}
  \chisq(v_A, v_B) = \sum_{i \in \mathcal{P}}
  \left[ \frac{S_i^{\textrm obs} - S_i^{\textrm mod}(v_A, v_B)}{\sigma_i} \right]^2,
\end{equation}
where
$S_i^{\textrm mod} = \left[ T_A(\lambda_i; v_A) + \flux{}\, T_B(\lambda_i; v_B) \right] / (1 + \flux{})$
is the combined model, $v_A$ and $v_B$ are the RVs of the primary and secondary component, respectively, \flux{} is the flux ratio set by the isochrone, and $\mathcal{P}$ is the set of
unmasked pixels. The $\sigma_i$ are the APOGEE pipeline per-pixel
uncertainties. We treat the pixels as independent, neglecting any
correlations introduced by resampling onto the common wavelength grid or by continuum normalisation. As a result, the absolute \chisq\ values are not strictly calibrated, and we use differences in \chisq\ only through empirically calibrated thresholds.

\medskip

As such, \todchi\ requires pairs of templates and associated flux ratios to determine the best-fit spectra and their shifts. While 2D \chisq\ can determine the best combination of spectral templates to reconstruct an observed spectrum, it does not discern whether those two components would reasonably occur in a binary, or whether the spectroscopic effective temperature (\Teff) and surface gravity (\logg) make sense when considering other observations. Therefore, we included photometric information from 2MASS and \Gaia\ as a photometric constraint on which sets of templates, at which flux ratios, would be considered by our pipeline. This vastly decreases the number of possible template combinations, also aiding in speeding up computation while ensuring the pairs considered make physical sense given the input physics assumed in the models.

\medskip

\begin{figure}
    \centering
    \includegraphics[width=\linewidth]{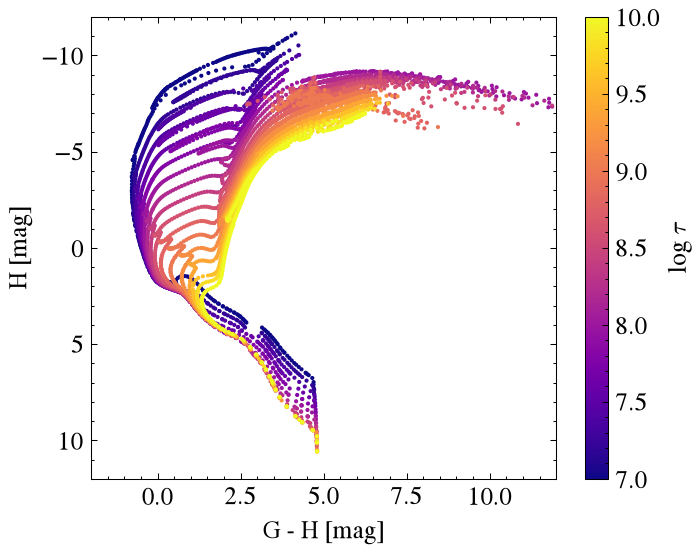}
    \caption[CMD of sample PARSEC isochrones at solar metallicity]{CMD of sample PARSEC isochrones at solar metallicity used to generate synthetic spectra. Isochrones are coloured by log age. We note a high density of samples on the MS and the red giant branch, explained by the fact that stars spend comparatively long times in these stages of their evolution.}
    \label{fig:iso}
\end{figure}

We use PARSEC \citep{bressan_parsec_2012} isochrones for a range of stellar ages ($7 \leq \rm{log}\tau \leq 10$ in steps of 0.2) and metallicities ($-2 \leq [\frac{M}{H}] \leq 0.5$ in steps of 0.5). Sample isochrones at solar metallicity, coloured by age, are shown in CMD in Figure \ref{fig:iso}. We note that these isochrones assume a fixed set of input physics, including specific prescriptions for processes such as convective core overshooting \citep[][Section 2.6.1]{bressan_parsec_2012}. Which pairs of stars count as physically plausible, and the masses, radii and fluxes assigned to each model, therefore depend on this choice. Different input physics would shift the isochrones in the CMD and change the set of admissible pairs. Our results are thus conditional on the PARSEC models, and the quoted masses and mass ratios inherit this systematic uncertainty. We do not explore it here, but we return to its implications in Section \ref{sec:applications} and Section \ref{sec:conclusion}.

\medskip

To synthesise spectra for each isochrone point within the parameter space, we use the \verb|Korg.jl| package \citep{wheeler_korg_2023, wheeler_korg_2024}. 
Additionally, we use the \verb|RotBroadInt| package \citep{carvalho_simple_2023} to emulate rotation-induced line broadening in each generated spectrum, sampling $v\sin{i} = [0, 10, 20, 50]$ km/s. We trialled higher rotational velocities, but found they lead to greater confusion between SB1 systems and SB2 systems at lower velocity separation. Additionally, as many of our stars are cool and/or giants, we do not expect a significant fraction of rapid rotators in the sample.

\medskip

We use the stellar continuum from \verb|Korg.jl| to normalise the spectra, and additionally apply a running median filter to ensure coherence between the observed and synthetic spectra data pre-processing. We convolve with a Gaussian Line-spread function (LSF) kernel to interpolate the spectra onto the same wavelength grid used by APOGEE at a resolution of 22,500.

\subsection{Spectral Modelling}

\begin{figure*}
    \centering
    \includegraphics[trim={0 8cm 0 0 },clip,width=\linewidth]{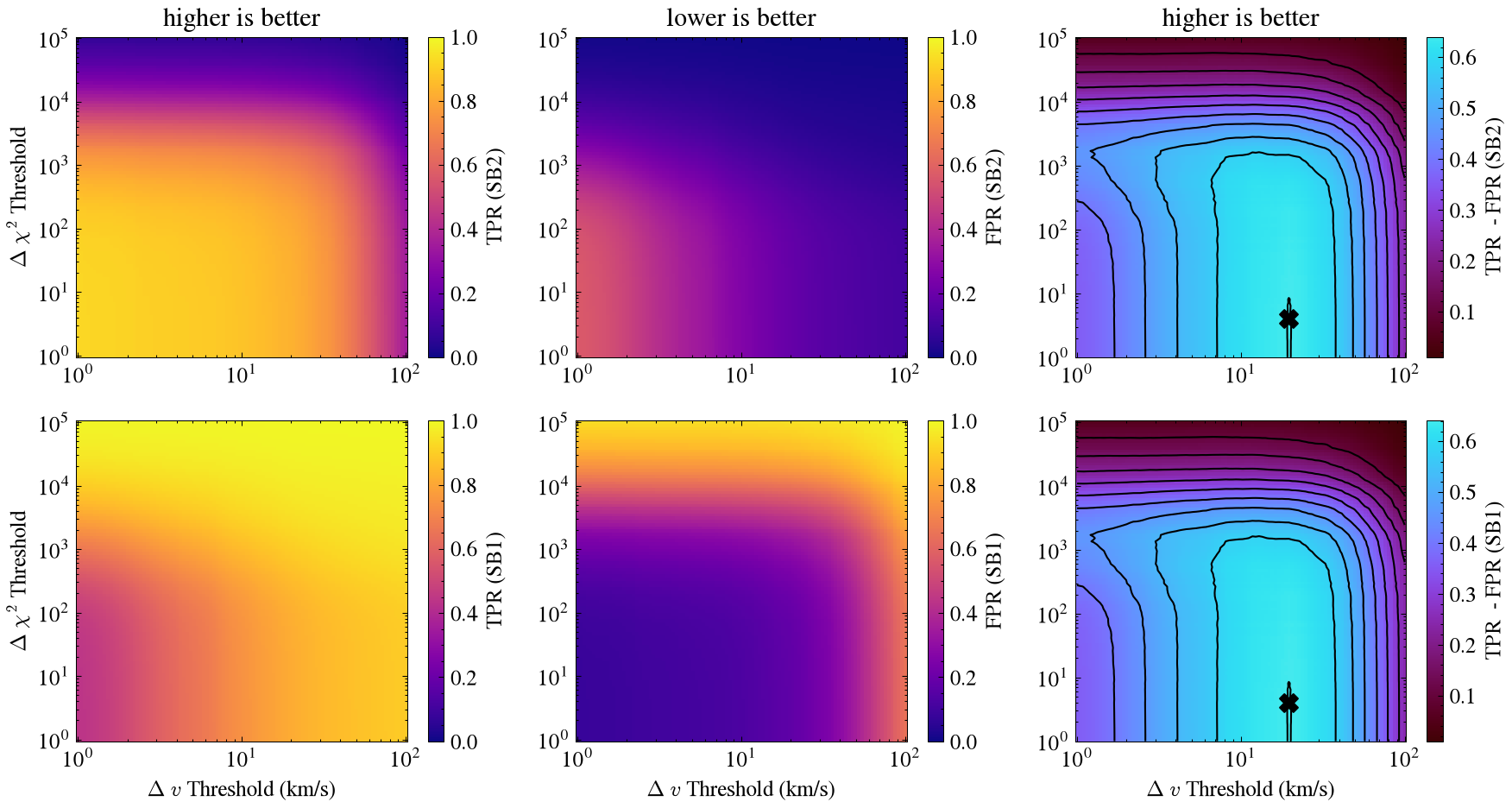}
    \includegraphics[trim={0 0 0 15.3cm},clip,width=\linewidth]{Paper3_images/TP_FP_curves_2D.png}
    \caption[TPR, FPR and their difference as a function of $\Delta\chi^2$ and $\Delta v$]{TPR, FPR and their difference as a function of $\Delta\chi^2$ and $\Delta v$. The left panels show the TPR, middle FPR and right their difference for SB2. The ``best'' threshold value of $\Delta\chi^2$ and $\Delta v$ is marked with a black cross on the right plots.}
    \label{fig:TPR_FPR}
\end{figure*}

As a starting assumption, we require pairs of stellar models to lie on the same isochrone. This excludes mass-transfer binaries, blue stragglers, evolved interacting binaries, and merger remnants, which are some of the most astrophysically interesting systems. However, we elect to ignore these divergences from the common-isochrone assumption to make the analysis computationally tractable. 

\medskip

Among the pairs of stellar models, we select those whose combined \textit{G}- and \textit{H}-band photometry falls within 5 $\sigma$  of the 2MASS and \Gaia\ photometric measurements, accounting for photometric and distance uncertainties. This deliberately wide window was selected because the photometric prior is intended to exclude only clearly unphysical models. Formal uncertainties do not capture systematic offsets in the bolometric corrections, extinction errors, or non-simultaneous photometry for variable systems, and the discrete isochrone sampling can otherwise leave few valid points. Additionally, the wide window also partially absorbs systematics offsets between isochrones and real stars. For the SB1 models, we select single isochrone points that lie in accordance with the observed photometry. To keep the computation feasible, we randomly sub-select 20\% of the template pairs, but at least 20 and at most 50. We re-ran the whole dataset with instead randomly selecting 15\% of the template pairs, and found negligible differences for the parameters on a population level between the different runs.

\medskip

For each pair of models considered, we select the corresponding two \verb|Korg.jl| spectra, as well as computing their flux ratio in the \textit{G}- and \textit{H}-band, $f_G$ and $f_H$ respectively, based on each component's magnitude in the given band. Then, for each pair, we first consider only the primary template and perform 1-D $\chisq$ minimisation to determine the primary shift. We next hold the primary template stationary and perform the same for the secondary, using the flux ratio as suggested by the isochrones. Finally, we compute the 2-D $\chisq$ value as a function of $\vel{A}$ and $\vel{B}$  near the best 1-D solutions for the primary and secondary shift. The minima in the $\chisq$ plane then provide information on the velocities of each component. 
The minimum \chisq\ is found by fitting a 1D or 2D local paraboloid to the 1D and 2D \chisq\ distribution, respectively. To do so, we find the grid point with the lowest associated \chisq\ value, and select neighbouring points on the grid to compute the finite-difference derivatives and subsequently the location of the minimum and its errors. 

\medskip

We select the pair of models whose spectra and flux ratio achieve the best $\chisq$ following this scheme. 

\medskip

As mentioned, the \chisq\ values are not strictly calibrated, potentially leading to over- or underestimation of the RV errors. To mitigate this, we perform a simple rescaling. The reduced \chisq, $\chi^2_\nu = \chi^2_{\rm min} / \nu$, where $\nu$ is the number of degrees of freedom, is expected to be near 1 for a good model fit and correctly estimated errors. We can use $\nu \approx N_{\rm pix} - N_{\rm par} \sim N_{\rm pix}$, where $N_{\rm pix}$ is the number of pixels and $N_{\rm par}$ the number of parameters in the fit (which is small compared to $N_{\rm pix}$) to compute $\chi^2_\nu$. Then, $\chi^2_{\rm scaled} = \chisq / \chi^2_\nu$ for the whole surface, and we compute the errors on the velocities based on the curvature of this rescaled surface. 

\medskip

At SNR > 100, our fits predict an RV error of 100 m/s on average. When validating by looking at the RV scatter on repeat visits for stationary targets, we find the average scatter is 300 m/s, suggesting our error bars are approximately calibrated, but underestimate the true uncertainties by a factor of 3.

\medskip

To decide whether a system is considered an SB1 or an SB2, we need to establish classification rules. Simply choosing the lower-\chisq\ model ignores the fact that the SB2 model has more free parameters, and is thus, in many cases, more likely to produce a lower \chisq, even if the system is genuinely single lined. This may be due to imperfect template match caused by rotational broadening, coarse template spacing, isochrone-based flux ratios and modelling errors, among others. The secondary template can ``mitigate`` some of these issues. We therefore use a combination of \textit{non-rescaled} \chisq\ difference between the best-fit SB1 and SB2 models ($\Delta\chi^2 = \chi^2_{\textrm SB1} - \chi^2_{\textrm SB2}$), and the velocity difference between the primary and secondary in the SB2 model ($\Delta v = |v_A - v_B|$). The latter provides an independent check that the second set of lines is physically offset from the first, rather than a template that merely absorbs residuals. While not entirely false-positive (FP) proof, these two metrics combined allow for a more stringent cut on which systems are SB2. 

\medskip

To calibrate our thresholds in $\Delta\chi^2$ and $\Delta v$, we compare our classification to the existing \Gaia\ NSS labels. A true positive (TP) is then when our label agrees with \Gaia\ (for SB1 or SB2), whereas a FP is when the labels diverge - e.g. a FP SB1 is a system we are labelling as SB1 while \Gaia\ labelled it SB2. We show the effect of the different $\Delta\chi^2$ and $\Delta v$ thresholds on the true positive rate (TPR), false positive rate (FPR) and their difference in Figure \ref{fig:TPR_FPR}. Here, the left panel shows the TPR (which we want close to 1), middle panel the FPR (which we want close to 0) and right panel the difference between the two. We seek threshold values of $\Delta\chi^2$ and $\Delta v$ that maximise TPR-FPR - that is, values that lead to as many TP detections as possible while avoiding FP. Here, we find that a combination of $\Delta\chi^2 \sim 9$ and $\Delta v \sim 20$ km/s yields the highest TPR-FPR value. 
Thus, we classify systems as SB2 if they show $\Delta\chi^2 > 9$ \emph{AND} the SB2 fit has $\Delta v > 20$ km/s. If either of these criteria fail, we label the system as SB1.

\medskip

This scheme has three main limitations. First, treating the \Gaia\ NSS labels as ``ground truth'' is only a starting point. Later, we will show that the \Gaia\ classification is itself imperfect. Second, genuine SB2 systems with small separations in velocity space, either due to intrinsically low velocity semi-amplitudes, or ``unlucky'' timing of observations, will be labelled as SB1s. In these cases, the treatment of the system as single-lined, while there is a second set of lines present, could lead to an offset of the computed RV from both the true $v_A$ and $v_B$. And finally, whether or not a secondary set of lines is distinguishable from the primary set depends on many factors beyond velocity separation. These include, but are not limited to: the spectral type and rotational velocity of each component, as broader lines make separation more difficult; the flux ratio between the two objects; the ``similarity'' of the two spectra, with more similar spectra harder to discern; the SNR; and the agreement of spectral models with the observations.

\medskip

\begin{figure*}
    \centering
    \includegraphics[width=\textwidth]{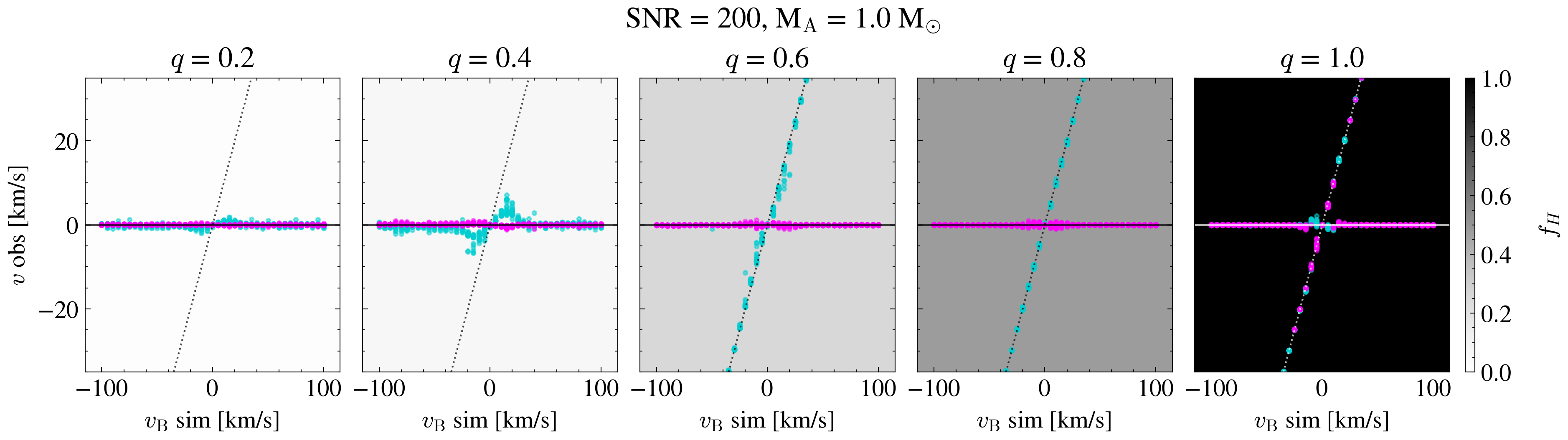}
    \caption{Pipeline performance on synthetic data with a primary mass of 1 \msun\ and SNR of 200. Different columns show panels with different mass ratios $q$. Each panel shows the simulated secondary velocity \vel{B} on the x-axis, and the measured primary and secondary velocities in magenta and cyan, respectively. We also show a horizontal and diagonal line representing the true underlying primary and secondary velocities. That is, a perfectly performing pipeline would place all magenta points on the horizontal, and all cyan points on the diagonal line. Additionally, the background of each panel has been coloured by the flux ratio in the \textit{H}-band. Corresponding plots for different primary masses can be found in the Appendix, in Figure \ref{fig:sim_velocities_all}.}
    \label{fig:velocity_sims}
\end{figure*}

Thus, by combining spectral analysis with 2-D \chisq\ minimisation and 2MASS and \Gaia\ photometry, we get information about the effective temperature, surface gravity, rotational velocity and radial velocity of one or both components, depending if the system is an SB1 or SB2, and the \textit{G}- and \textit{H}-band flux ratio, metallicity and age of the system. For SB1 systems, we can only put a sensitivity-based global upper limit on the flux ratio.

\medskip

There are, of course, many other methodologies for identifying and characterising binaries. For a brief comparison of this work with two other catalogues, see Appendix \ref{ap:comparison}.

\section{Synthetic Validations}\label{sec:validation}

To explore the capabilities and limitations of our methodology, we perform a series of tests on synthetic APOGEE-like data, employing our pipeline as described in the previous section.

\subsection{Simulating Observations}

We generate a grid of SB2 models for which we create synthetic observations. Using the PARSEC isochrones and \verb|Korg.jl| spectra, we select solar metallicity MS primaries at 0.5, 1, 1.5 and 2 \msun, and then consider lower-mass secondaries on the same isochrone, probing a variety of mass ratios. For each pair, we scale the spectra by the \textit{H}-band flux ratio from the isochrone, keep the primary spectrum stationary at \vel{A} = 0 km/s and explore a range of secondary velocities -100 km/s $\leq \vel{B} \leq$ 100 km/s in steps of 5 km/s. For each configuration, we create 20 artificial noise realisations each at signal to noise ratios (SNR) = 50, 100, 150 and 200. Noise is drawn independently for each pixel from a Gaussian with zero mean and standard deviation $\sigma = 1/\mathrm{SNR}$.

\medskip

We apply our method to these mock observations as outlined in Section \ref{sec:paper3method}, providing stellar and system parameters for each observation. By comparing these with our input parameters, we can assess the performance of our pipeline in different regimes. This also allows us to ascertain the minimum velocity separation we are able to detect with our method, an important metric when classifying real observations as SB1 or SB2. Additionally, it enables us to constrain the minimum flux ratio needed to detect a secondary component.

\medskip

It is important to note, at this point, that any constraints on parameter uncertainties are best interpreted as internal recovery precision under matched models. As we use the same models to generate and analyse the synthetic observations, the experiment excludes all sources of model mismatch. Real spectra additionally contain imperfect abundances, combinations of stellar parameters that are not on our template grid, deviations from LTE, instrumental effects (the true APOGEE line-spread function, residual telluric features and continuum normalisation errors) and isochrone systematics. The root mean square error (RMSE) values quoted below should be regarded as the best-case uncertainties. They show how well the method can perform when the models are correct, not how accurately the parameters are recovered in practice.

\subsection{Minimum flux ratio \& velocity separation}

One downside of single-epoch relative to multi-epoch spectroscopy is the lack of ability to track line shifts, and thus fit orbits. Binary systems are frequently detected and classified via their RV variations, which a single-epoch snapshot cannot encapsulate. As such, for detection, we are relying on the two spectra of the stars being distinctly discernible without the additional orbital motion. This means that, especially in near-twins ($q\sim1$), the spectra must be sufficiently separated in velocity space. A system of two solar-mass stars observed once at conjunction is, spectroscopically, essentially indistinguishable from a single solar-mass star.

\medskip

Whether a system is detectable as SB2 is also strongly dependent on the flux ratio of the components, as too dim a secondary does not affect the composite spectrum significantly enough to be detectable. This is also affected by the SNR of the observations: higher noise levels can ``hide'' more luminous secondaries.

\medskip

We observe this most clearly in Figure \ref{fig:velocity_sims}, showing the performance of our pipeline. For very low mass ratios, the algorithm struggles to detect the secondary at all, and all measured velocities lie around 0 (the simulated primary velocity). For larger $q$, the secondary is eventually detected - the exact ``threshold'' flux ratio is subject to spectral class and SNR. For our four simulated primaries (additional plots in the appendix, Figure \ref{fig:sim_velocities_all}), the associated $f_H$ for $q \sim 0.4-0.6$ ranged from 0.1 to 0.3. We thus adopted $f_H = 0.2$ as our global threshold value.

\medskip

Further, we note a zone near the (0,0) point in some panels where the two velocity measurements affect each other, i.e. for $\vel{B} \leq 0$, \vel{A} is frequently underestimated, while \vel{B} is overestimated, and vice versa for $\vel{B} \geq 0$. The width of the ``blending window'' and the observed strength of the effect is dependent on the primary mass, mass ratio, and SNR (see Figure \ref{fig:sim_velocities_all} in the appendix).

\medskip

For twins, we see frequent ``swapping'' of the velocities, meaning \vel{A} gets incorrectly attributed to the secondary, and vice versa. As the pipeline has no additional information that could break this degeneracy (e.g. an orbital fit), there is little to be done.

\subsection{Parameter estimation}

\begin{figure*}
    \centering
    \includegraphics[width=\textwidth]{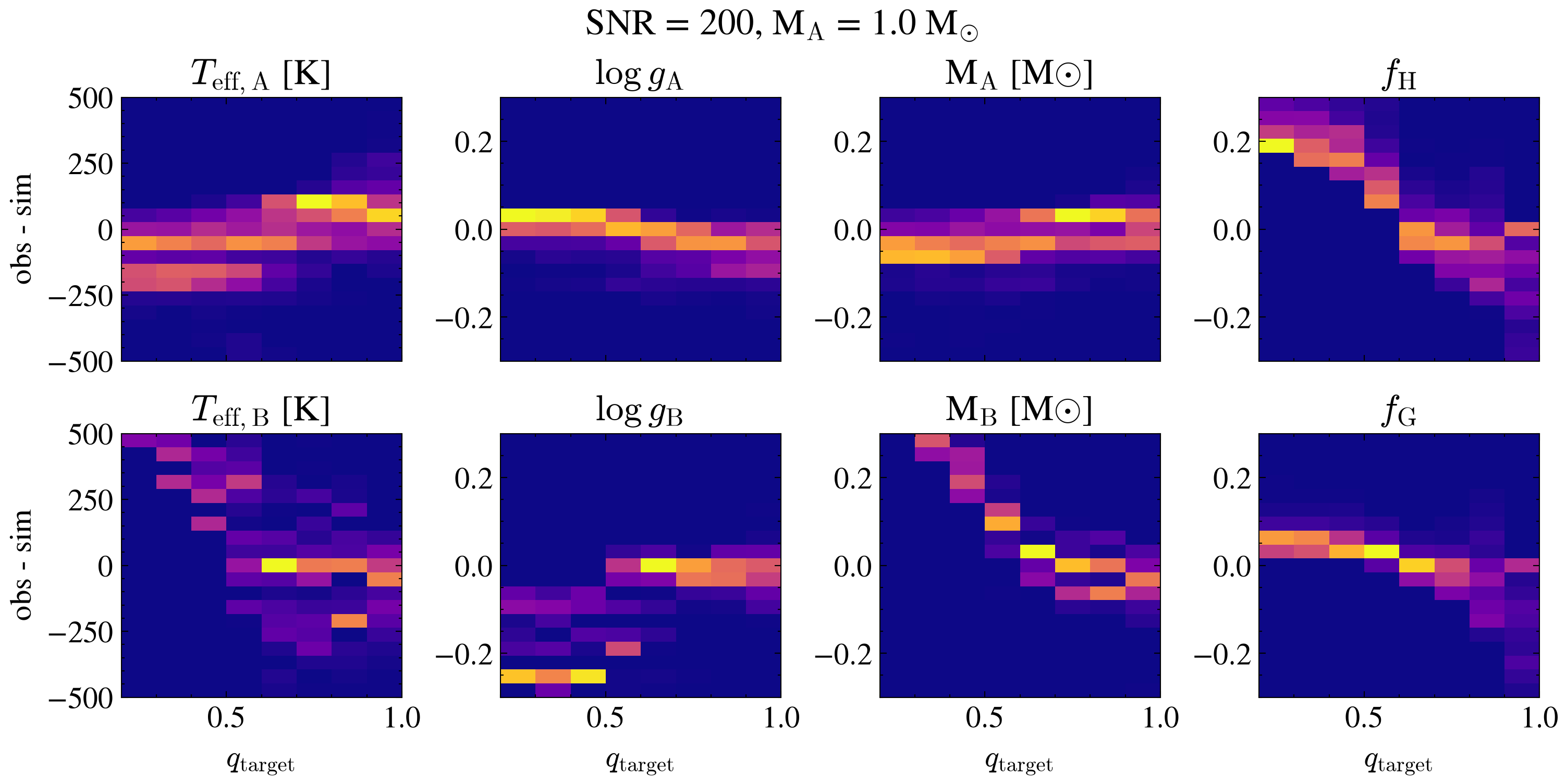}
    \caption{Pipeline performance on synthetic data with a primary mass of 1 \msun\ and SNR = 200. Different panels show the different parameters, with the columns showing \teff\, \logg\, mass and \flux respectively, from left to right. For the first three, the top panel shows the primary while the bottom shows the secondary; for the flux ratio panels, top shows the $H$ band and bottom the $G$ band. Each panel shows a 2D histogram, with the x-axis showing the mass ratio $q$ of the simulation, and the y-axis the absolute difference between the simulated and recovered parameter. Corresponding plots for different primary masses can be found in the Appendix in Figure \ref{fig:param_biases_app}.}
    \label{fig:param_biases}
\end{figure*}

From the best-fitting template pair, we are able to infer a number of stellar and system parameters. Using synthetic observations, we can compare these inferred parameters and their scatter to the underlying fiducial values, to assess precision and accuracy of our method, and identify biases.

\medskip

We demonstrate this in Figure \ref{fig:param_biases}, noting a few interesting trends.

\begin{itemize}
    \item Results are generally more accurate for $1>q \gtrsim 0.5$. Very low-mass secondaries cause issues due to their faintness, while twins lead to swapping errors.
    \item Primary parameters are found with higher accuracy and precision than secondary parameters. This is easily explained by the larger contribution by the primary towards the total light.
    \item The flux ratio is generally recovered well for the regime $q > 0.5$, but, on average, slightly underestimated. Again, performance for small mass ratios is poor.
\end{itemize}

\begin{figure*}
    \centering
    \includegraphics[width=\textwidth]{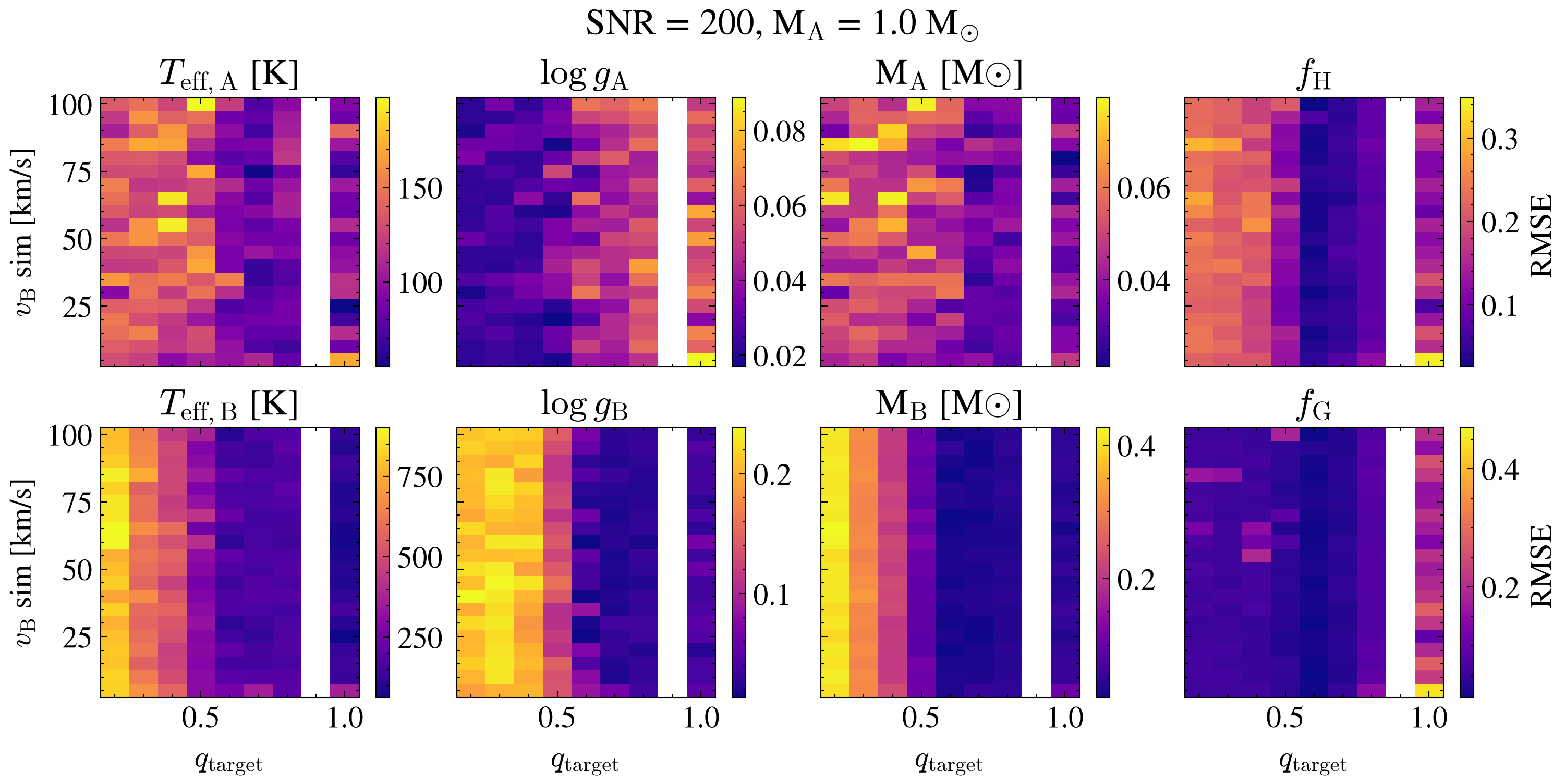}
    \caption{Pipeline performance on synthetic data with a primary mass of 1 \msun\ and SNR = 200. Different panels show (left to right) effective temperatures, surface gravities, masses and flux ratios. For the first three, the top panels show the primary and the bottom panels the secondary; for the flux ratios, the top shows the $H$ and the bottom the $G$ band . For each panel, the x-axis shows the mass ratio of the simulated binary, and the y-axis the magnitude of the secondary velocity. Cells in each panel are colour-coded by the RMSE. Corresponding plots for different primary masses can be found in the Appendix in Figure \ref{fig:RMSE_app}.}
    \label{fig:RMSE}
\end{figure*}

To more comprehensively explore the effect of different mass, velocity and mass-ratio regimes on the performance of the pipeline we consider Figure \ref{fig:RMSE}. Here, we show the RMSE for a variety of parameters and configurations. In these simulations the primary velocity is fixed at $v_A = 0$, so the velocity separation of the components is $|\Delta v| = |v_B - v_A| = |v_B|$. As previously, we note that below a certain mass ratio ($q\approx0.5$), the RMSE increases as the secondary is no longer consistently detected. For similar reasons, for many parameters the pipeline performs worse for small velocity separations ($|\Delta v| \lesssim 20$ km/s). This is comparable to our empirically determined $|\Delta v|$ threshold for SB2 detection. Generally, in the ``good'' regime (SNR = 200, \mass{A} = 1\msun, $q > 0.5$), primary effective temperatures are recovered with an RMSE $\lesssim$ 100 K, surface gravities with RMSE $\lesssim$ 0.06, and masses with RMSE $\lesssim$ 0.04 \msun. For the secondaries, the respective RMSE for these parameters is higher, even in the ``good'' regime - around 200 K, 0.08 and 0.1 \msun\ respectively for \Teff, \logg\ and M.

Analogous Figures for different primary masses can be found in the appendix (Figure \ref{fig:RMSE_app}). We use these to estimate fractional uncertainties on the primary mass (10\%), mass ratio (10\%), and flux ratios (30\% and 50\% for the $H$- and $G$-band, respectively).

\section{Results \& Discussion} \label{sec:results_discussion}

By applying the procedure as described in section \ref{sec:paper3method}, we gain insight into a number of important system and stellar parameters of the targets in the sample (masses, effective temperatures, surface gravities, radial and rotational velocities of each component, as well as the system's flux- and mass ratios), enabling us to compare them to the information obtained by the \Gaia\ NSS pipeline and \cite{zhang_unveiling_2024}.

\subsection{Individual Targets}

As discussing every single target would exceed the scope of this paper, we have selected several interesting and/or representative examples in this section to discuss the different kinds of solutions found by the pipeline. 

\paragraph*{SB1 targets}

\begin{figure*}
    \centering
    \includegraphics[width=0.8\linewidth]{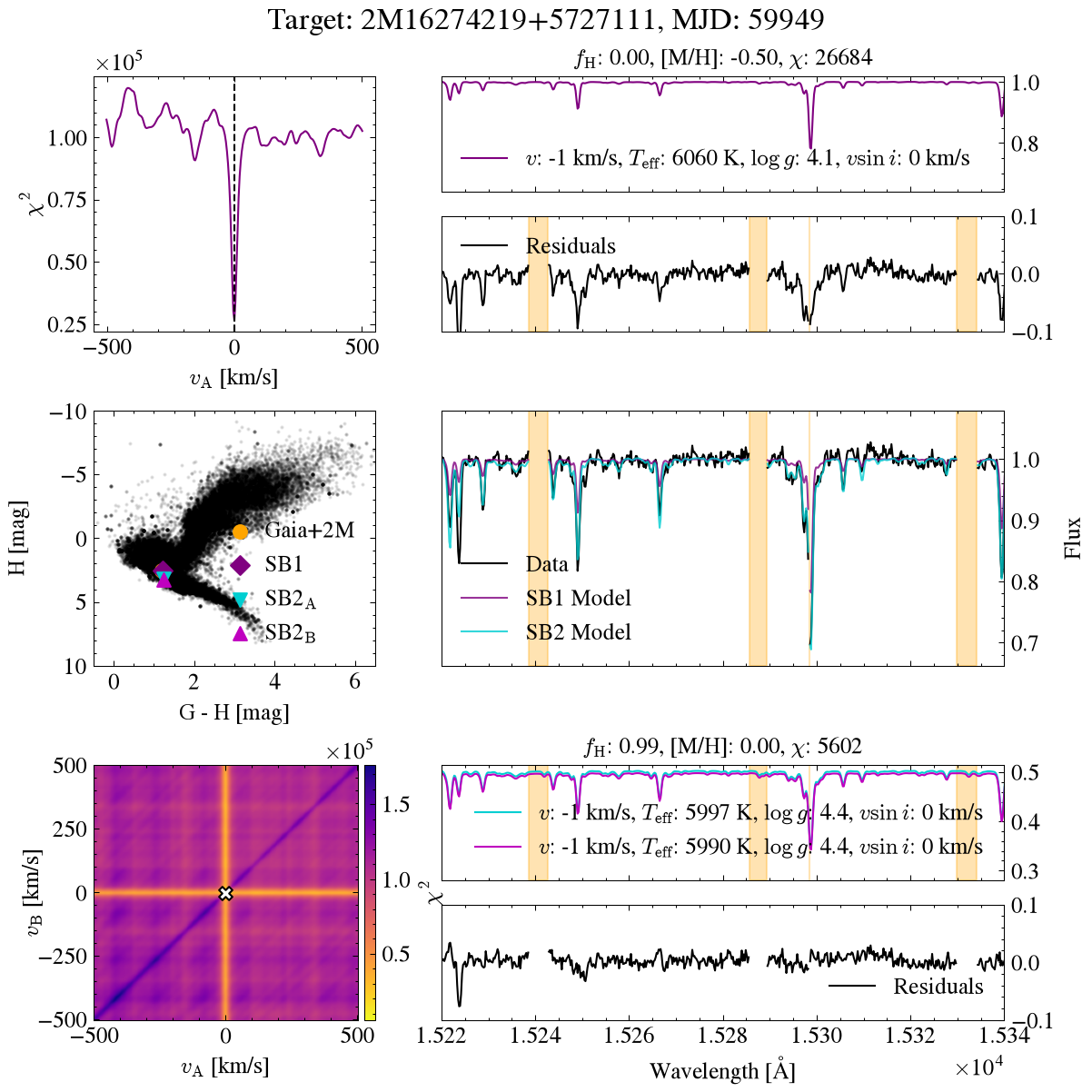}
    \caption{Result of our analysis pipeline for one SB1 candidate whose $\chi^2$ comparison favours an SB2 model. \textbf{Top left:} The 1D \chisq\ as a function of RV for an SB1 model, with the best-fit velocity shown as a dashed vertical line. \textbf{Top right:} The best-fit SB1 model (top panel), and its associated residual (bottom panel). The residual is simply the difference in normalised flux between the observation and the best-fit model. \textbf{Bottom left:} The 2D \chisq\ as a function of the RVs of both components for an SB2 model, with best-fit velocities highlighted with a white cross. \textbf{Bottom right:} The best-fit SB2 model components shown in cyan (primary) and magenta (secondary) (top panel), and the model's associated residual when the observation is subtracted (bottom panel). \textbf{Middle left:} A CMD of the entire APOGEE sample considered here. The system in question is shown with an orange circle, with photometry from \Gaia\ and 2MASS. The purple diamond shows the CMD position of the best-fit SB1 model, and the cyan and magenta triangles the positions of the best-fit SB2 model components. \textbf{Middle right:} The observed spectrum (black), as well as the best-fit SB1 (purple) and SB2 (cyan) models. Skylines and other potential contaminants have been masked out and replaced with nan (yellow shaded areas, also in the residual plots).}
    \label{fig:SB1_badchi}
\end{figure*}

For a typical SB1 candidate, the diagnostics are unambiguous. The 1D \chisq\ has a single, well-defined minimum, and the 2D \chisq\ surface is minimised where both component RVs coincide with this value, i.e.\ the best SB2 model collapses onto the SB1 solution. The minimum of the 1D \chisq\ is also lower than that of the 2D \chisq, so the SB1 model is preferred despite having fewer degrees of freedom. The fitted spectra tell the same story: the SB1 model reproduces the observed line depths well, while the SB2 model fails to match the depths of several lines and leaves correspondingly larger residuals. Even so, some structure typically remains in the SB1 residuals, indicating that the model--data match is still imperfect.

\medskip

Figure \ref{fig:SB1_badchi} shows a less clear-cut SB1 candidate. As in the typical case, there is one clear minimum in both the 1D and 2D \chisq. However, the minimum in the 1D \chisq\ is less deep than the one in the 2D version. When looking at the middle right panel, the observations (black) seem to agree better with the SB2 model (cyan) than the SB1 model (purple), which is further suggested by the smaller SB2 residuals (bottom right, bottom panel) compared to the SB1 residuals (top right, bottom panel). Based on \chisq\ alone, this system could be favoured as an SB2.

\medskip

However, closer inspection calls this conclusion into question. When looking at the model spectra (top right, top panel for SB1 and bottom right, top panel for SB2), we note an interesting feature: The SB2 model consists of two components of almost identical parameters shifted to essentially the same RV. While this composite model supplies a superior fit to the observations, it also has a larger number of degrees of freedom. An SB2 model might, in certain circumstances, provide a superior fit to data, even when the observations are of a genuine SB1. This is because the presence of two spectra allows for compensation for imperfect model-data fits. These discrepancies may arise from, for example:

\begin{itemize}
    \item Non-comprehensive coverage of the spectral parameter space (see Figure \ref{fig:CMD} and Section \ref{sec:paper3method}). For efficiency reasons, we try only a limited set of stellar parameters, such as effective temperatures, surface gravities, metallicities (as sampled from the discrete points of PARSEC isochrones) and rotational velocities.
    \item Incorrect abundances. We assume all spectra are solar-scaled, not accounting for enrichment with certain elements over others.
    \item Neglecting the effects of varying parameters such as microturbulence (for which we assumed a fixed 1.2 km/s).
    \item Imperfect spectral atmosphere and radiative transfer modelling. \verb|Korg.jl| assumes local thermal equilibrium, which, particularly for hotter stars, may lead to discrepancies between models and reality.
    \item Inequalities in model selection due to photometric constraints. As we select templates, or pairs of templates, based on their photometric agreement with \Gaia\ and 2MASS observations, there are many more possible 2-star photometries than 1-star photometries, again, due to a larger number of degrees of freedom in a 2-component photometry. 
\end{itemize}

\paragraph*{SB2 targets}

\begin{figure*}
    \centering
    \includegraphics[width=0.8\linewidth]{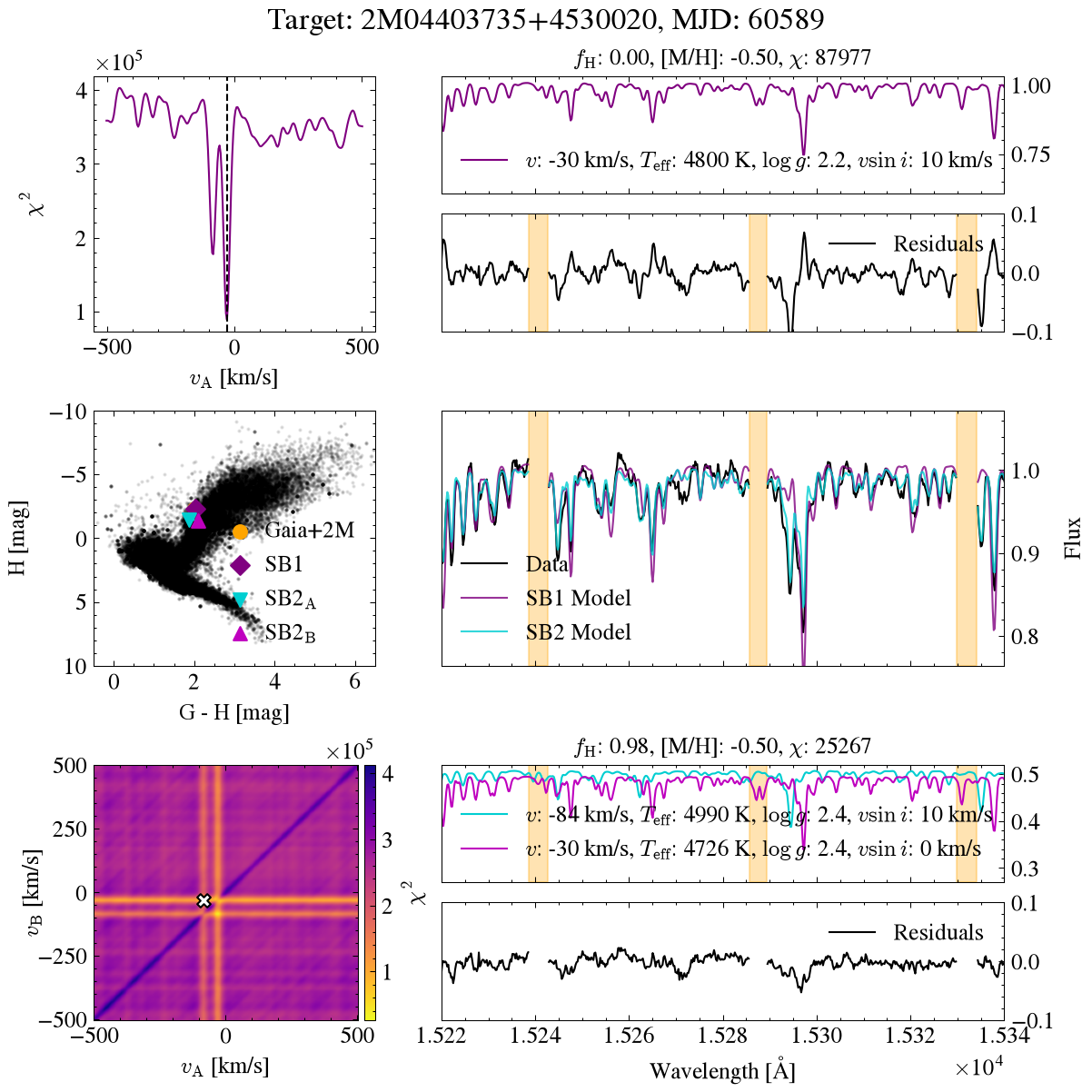}
    \caption{Result of our analysis pipeline for one SB2 candidate target spectrum with a flux ratio near 1, implying a likely twin, analogous to Figure \ref{fig:SB1_badchi}. Additionally, this system has begun ascending the RGB.}
    \label{fig:SB2_RG}
\end{figure*}

The target in Figure \ref{fig:SB2_RG} shows clear evidence of an SB2 nature, with two minima at different velocities (\vel{A} = -84 km/s, \vel{B} = -30 km/s) in each dimension of the 2D \chisq\ surface. Note that this behaviour is expected when the two component spectra are sufficiently similar to each other, as each template will obtain a \chisq\ minimum when ``matched'' with any of the two component velocities. If the spectra are very different, this effect is not observed. We also note a difference in the depth of the respective \chisq\ minima with the flux ratio. For a flux ratio near 1 (Figure \ref{fig:SB2_RG}), the two minima are of similar depth, while for significantly smaller flux ratios, their depths differ. This leads to a degeneracy in twin systems with similar fluxes (and masses): a single-epoch RV analysis cannot identify which velocity belongs to which star. Thus, care has to be taken when analysing further epochs to break this degeneracy. This can be achieved, for example, by fitting an orbit by successively swapping the two component velocities at each epoch until the fit is optimised.

\medskip

In this example the velocity difference between the two components is sufficient (relative to the resolution). Considering that APOGEE has a $R \sim 22,500$, $c/R \sim 13.3$ km/s, but due to line broadening, we adopted an empirically motivated velocity threshold of 20 km/s. For both examples shown here, the velocity difference (54 km/s) is significantly larger than this threshold. Thus, line blending is not expected to cause problems, as evidenced by the two clearly separated minima. For lower separations in velocity space, it is sometimes not possible to discern the two velocities clearly, and more careful analysis is required. 

\medskip 

In Figure \ref{fig:SB2_RG}, we see an SB2 with a flux ratio near 1 which is inferred to have evolved off the Main Sequence (MS). The positions on the CMD suggest the components are likely of similar initial mass (as vastly different masses would mean that the faster-evolving component would no longer be on the red giant branch by the time the secondary starts ascending).

\medskip

In all cases, the shifted and co-added component spectra achieve a decent reconstruction of the observed spectrum, with no major lines missed or spurious signatures. This is also evidenced by the generally small (within the noise) and mostly feature-less residuals. We see that some disagreement arises from the normalisation between the data and templates. A running median filter can cause ``wings'' on either side of wide and deep lines, and overall has a tendency to underestimate the continuum. While we apply the same running median filter both to the synthetic templates and observations, the APOGEE data-reduction pipeline includes its own normalisation step before our median filter that we are not accounting for, leading to a slight offset between the continuum-normalised median-filtered templates, and the pseudo-normalised and median filtered observations.

\paragraph*{Other targets}

\begin{figure*}
    \centering
    \includegraphics[width=0.8\linewidth]{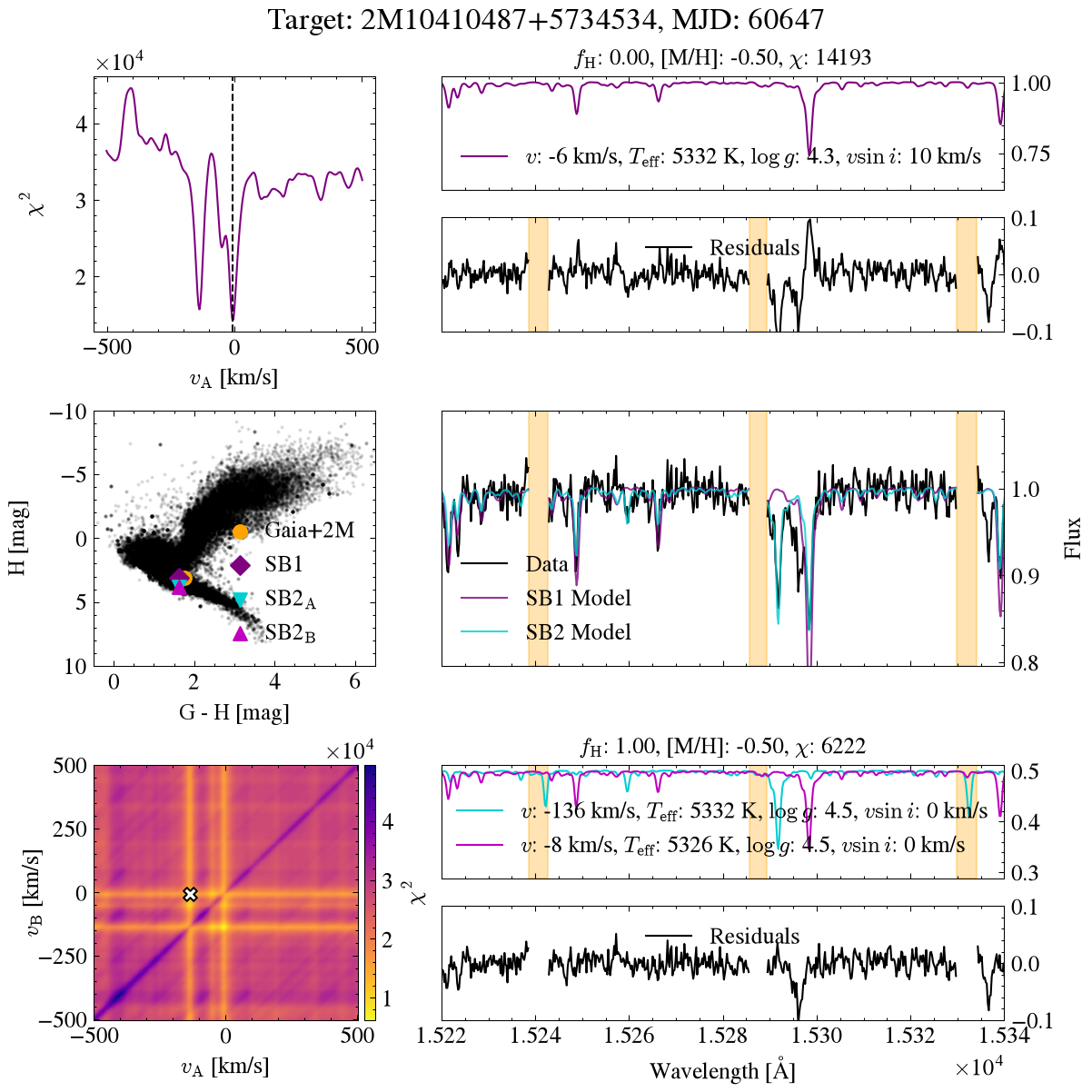}
    \caption{Result of our analysis pipeline for one triple candidate target spectrum, analogous to Figure \ref{fig:SB1_badchi}.}
    \label{fig:triple}
\end{figure*}

At times, neither the SB1 nor the SB2 model provide a satisfactory approximation to the observed data. Frequently, this is due to issues with either the data or the models themselves. Data issues take the form of poor spectral extractions or normalisation issues. Model issues likely arise from a non-comprehensively sampled parameter space, imperfect spectral modelling (especially at high temperatures), or unlucky model selection (as we only consider a fraction of the available models to keep computation feasible).

\medskip

This mismatch, however, can also be used to identify particularly interesting systems, such as the one shown in Figure \ref{fig:triple}. We note that both the 1D and 2D \chisq\ show evidence of three velocity minima (though this is more evident in the 2D surface). When investigating the residuals, we conclude that both the SB1 and the SB2 residual seem to contain remaining spectral signatures. Indeed, the third spectroscopic component visible in the observed spectrum suggests the presence of a third luminous component in the system. Additional epochs could help confirm or refute this analysis, by looking for persistence of all three components.

\medskip

As such, we deem it important to not simply discard the poor model-data fits, but instead explore them carefully, as they might present a valuable sample of astrophysically interesting systems that cannot be modelled by simple SB1 or SB2 models. This includes triples, but might also include mass transfer products, rapid rotators, and stars with emission lines.

\subsection{Population Study}

\begin{figure}
    \centering
    \includegraphics[width=\linewidth]{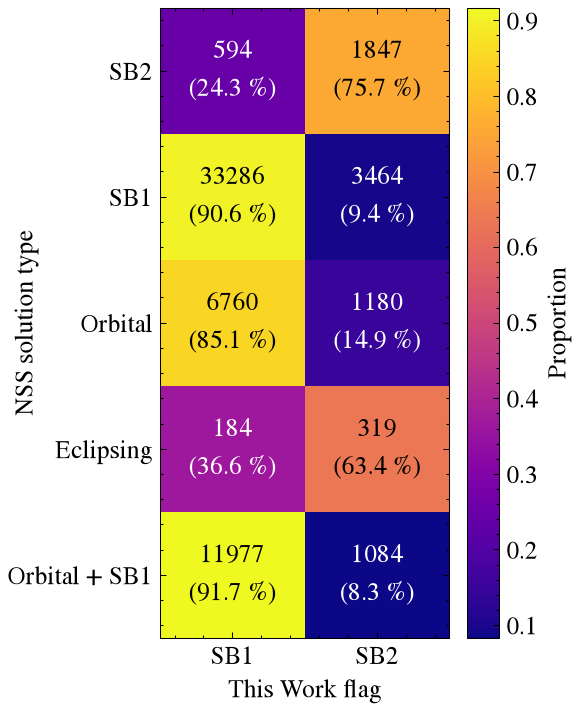}
    \caption[Matrix of labels assigned to the systems by the \Gaia\ NSS pipeline against \todchi\ labels.]{Matrix of labels assigned to the systems by the \Gaia\ NSS pipeline against our labels derived from spectral analysis with \todchi. SB1, SB2 and other flags are assigned as explained in section \ref{sec:paper3method}. We show the total number of targets in each bin as well as the column-normalised percentages.}
    \label{fig:matrix}
\end{figure}

\paragraph*{Spectroscopic Classification}

Based on the labels found in this work (SB1 or SB2) and those in \Gaia\ NSS (summarised into Orbital + SB1, Eclipsing, Orbital, SB1 and SB2), we can explore the efficacy of single-epoch APOGEE spectra at discovering SB2 systems compared to multi-epoch \Gaia\ RVS data. Figure \ref{fig:matrix} demonstrates how visits of the NSS targets were labelled in this work, with labels on each bin indicating the total number of visits in it, and each bin coloured according to the fraction of visits of \Gaia\ NSS targets that were identified as one of the categories in our work.

\medskip

We see that most visits of targets classified as SB1 in \Gaia\ NSS are also classified as SB1 in this work; this includes both \textit{Gaia}'s Orbital + SB1 (92\%) and SB1 (91\%). Similarly, the majority of visits of \Gaia\ SB2 targets are recovered as SB2 with single-epoch APOGEE data, though the relative fraction is lower (76\%). Inspection of some of the 2D \chisq\ surfaces of \Gaia\ NSS SB2 visits being identified as SB1 (24\%) reveals two main trends. First, systems for which there are clear issues with the APOGEE spectra (e.g. poor normalisation) or the data-model match (e.g. very hot stars, and rapid rotators). Using a more extensive set of spectra that takes fast rotation into account and extends to higher temperatures may help remedy this. Secondly, there are systems where the SB2 solution is good, but the velocity separation of the two components falls below the threshold adopted here (20 km/s). This may be due to line blending, if the velocity separation of the components is very small at the observed epoch. This is unlikely to be the case for all targets, but without access to the \Gaia\ RVS spectra, it is difficult to diagnose sources of the classification discrepancy. Modelling the Gaia selection function would allow us to predict what fraction of SB2s should exceed our velocity-separation threshold at a randomly chosen epoch, and hence to assess our pipeline’s performance in this regime.

\medskip

\begin{figure*}
    \centering
    \includegraphics[width=0.8\linewidth]{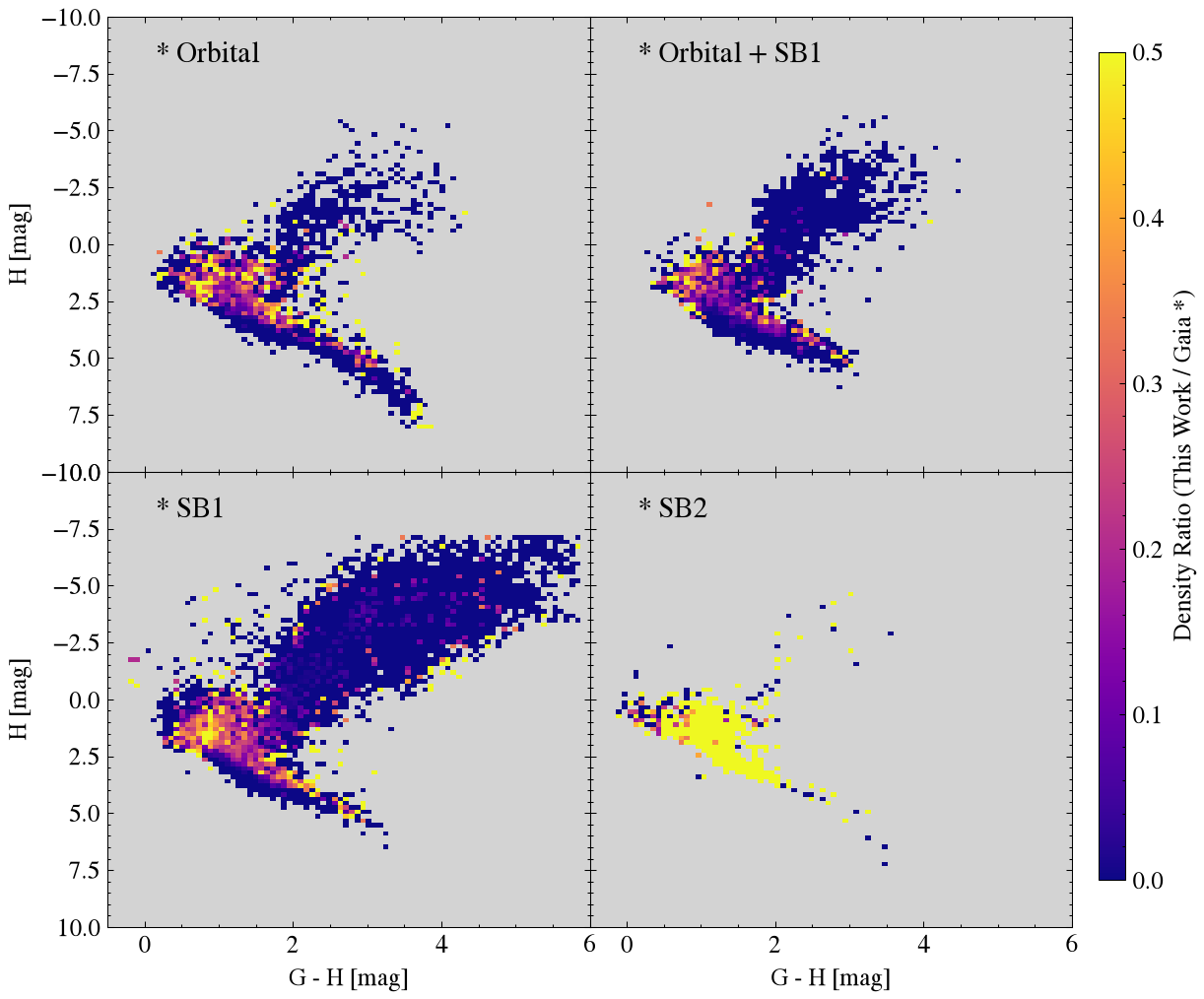}
    \caption[CMD of density ratio of APOGEE SB2s over \Gaia\ SB2s.]{CMD of the density ratio of targets identified as SB2 in this work using APOGEE data over targets identified as astrometric, astrometric + SB1, SB1 or SB2 solution types by \Gaia\ NSS.}
    \label{fig:cmd_density}
\end{figure*}

To gain a better understanding of systems we identified as SB2, we can explore their occurrence in different \Gaia\ NSS categories in greater detail, using Figure \ref{fig:cmd_density}. We plot CMDs for the ratio of the number of targets identified as SB2 by \todchi\ over the number of targets identified as the respective class in \Gaia\ NSS, given by the panel's title. 

\medskip

For astrometric (Orbital), combined astrometric and SB1 solutions, and SB1s, we note a number of things. First, we clearly see the binary MS above the single-star MS, resulting from the higher \textit{H}-band luminosity of a two component system relative to a one component system. We also see a dearth of SB2 systems in the red giant branch. This is also to be expected: red giant primaries often dominate the $H$ band light relative to any unevolved companions, making them hard to identify as SB2s. Additionally, the red giant branch lifetime of stars is generally much shorter than their MS lifetime - thus, assuming no interaction between them, for both stars of a binary to be giants at the same time, they would likely need to be very close in initial mass. 

\medskip

For the Orbital, Combined, and SB1 targets we see an excess of SB2 classifications towards the top end of the MS. This may be due to massive stars generally favouring equal-mass companions \citep{moe_mind_2017} which are more likely to show up in the spectrum, but could also be caused by selection effects. Some of these SB2 identifications may also be spurious due to the broad spectral lines of hot stars and rapid rotators, and associated difficulty with determining components accurately.

\medskip

Overall, APOGEE reveals secondary spectral components in about 9\% of visits of sources published with Gaia SB1 solutions and 8\% of visits of sources with SB1+Orbital solutions. Closer inspection of the 2D \chisq\ surface and spectra will reveal potential spurious identifications in our sample, and/or reasons why \Gaia\ did not determine them as SB2. Possible limitations of our approach could include poor spectral fits due to rapid rotation or strongly non-solar abundance scaling, as well as issues with the SDSS data reduction or normalisation. \Gaia\ may also misidentify systems because of noisy or contaminated RVS spectra (for example, low S/N or blending with a nearby source), too few or poorly sampled epochs, or low RV semi-amplitudes, which the lower RVS resolution cannot resolve as well as APOGEE.

\medskip

Most consistently challenging to \todchi\ are the eclipsing binaries. One reason for this is that they tend to occupy the hotter parts of the CMD, where our spectral models are less accurate. Further, eclipsing binaries tend to mostly be found with small orbital separation, as this makes them more easily detectable at a wider range of inclinations. These short-period systems are prone to orbital synchronisation due to tidal forces \citep{lurie_tidal_2017}, leading to rapid rotation of the components, which significantly broadens spectral lines. Both of these mechanisms give rise to broad spectral lines, and thus a broad \chisq\ minimum, making analysis difficult. Further, because \verb|Korg.jl| assumes local thermal equilibrium (LTE), stars towards the hotter end (\Teff $\gtrsim$ 10,000 K) of the sample are more likely to suffer from poor approximation by the templates.

\medskip

So far, we have been assuming that while \Gaia\ may misidentify the type of spectroscopic binary, its identification of a target as \textit{any} kind of binary is generally correct. However, we must also consider the possibility of spurious binary identifications, in which the variability detected by \Gaia\ is intrinsic or caused by noise rather than orbital motion and, therefore, cannot be fit by an orbital solution. For \Gaia\ spectroscopic binaries, multiple APOGEE spectra with no detectable RV variations, or variations small enough to fall within the expected noise, are a potential hint pointing towards this case. As APOGEE has higher spectral resolution than \Gaia\ RVS, we expect RVs to be better resolved (given sufficient S/N), unless the APOGEE observations suffer from very unlucky timing near conjunction, where component velocities are very small. The more APOGEE visits of a target there are, however, the more unlikely it is that they were all taken during low RV phases.

\paragraph*{Spectral Parameters}

\begin{figure*}
    \centering
    \includegraphics[width=0.8\linewidth]{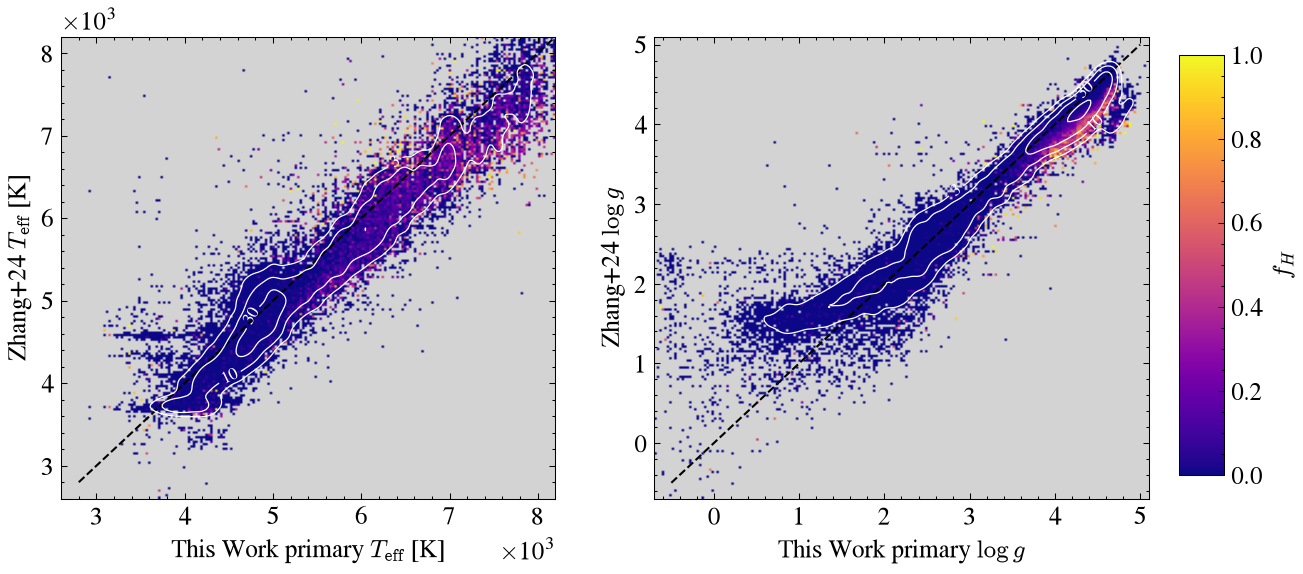}
    \caption[2D histograms of Zhang+24 vs \todchi\ parameters.]{2D histograms of spectral parameters of the primary determined in this work compared to \cite{zhang_unveiling_2024}. Left panel shows the effective temperature and right panel the surface gravity. The model used by \cite{zhang_unveiling_2024} assumes a single star, thus we do not expect full agreement. We have coloured each bin according to the average $f_H$ found for targets in that bin. Additionally, we include contours to indicate the number of targets in each bin, with levels at 3, 10, 30 and 100.}
    \label{fig:zhangvstod_fh}
\end{figure*}

In Figure \ref{fig:zhangvstod_fh}, we compare the spectral parameters we recover for the primary to those determined by \cite{zhang_unveiling_2024} from XP spectra assuming a single-star model. Due to this difference (binary vs single), we do not expect the parameters to be exactly the same; however, a strong deviation is concerning and could arise from an issue with the single-star assumption, problems with our fitting procedure, differences in template grids, extinction treatment, abundance assumptions, photometric constraints, or parameter degeneracies. Strong deviations flag systems requiring further investigation.
Generally, the agreement is good, with the scatter in temperature remaining roughly constant across \Teff. There are, however, notable discrepancies around $\approx 3800$ K, 4200 K and 4500 K, where \todchi\ assigns significantly different temperatures to a range of systems than those suggested by the \citet{zhang_unveiling_2024} fits. These systems produce horizontal overdensities in the left-hand panel of the figure at the temperatures corresponding to the $\approx 3800$ K, 4200 K and 4500 K templates. We do not investigate these features further here, as they are beyond the scope of this work, and they affect only a small fraction of the sample.

\medskip

Considering surface gravities, we see that the scatter, especially at the high \logg\ end, is qualitatively smaller than for \teff. Additionally, disagreements are larger for small \logg\ than larger \logg. This may partly arise from the photometric constraints imposed by the isochrones: main-sequence stars occupy a relatively well-defined locus in the colour–magnitude diagram, which helps constrain their masses and evolutionary states, whereas giant stars can have more degenerate photometric solutions. The resulting weaker constraints on their radii and evolutionary states propagate into larger uncertainties in \logg.

\medskip

To more closely examine trends among spectral fits, we can explore the effect of the determined flux ratio. In Figure \ref{fig:zhangvstod_fh}, we show the agreement of parameters from  \cite{zhang_unveiling_2024} with our results from \todchi\ for the SB2 targets, with the bins coloured according to the average \textit{H}-band flux ratio of targets in that bin. We also include contour levels to indicate how many visits are in each bin shown.

\medskip

For the effective temperatures, we see that there is a slight, tentative trend for higher $f_H$ at higher temperatures; these targets are also generally associated with a poorer spectral fit due to issues with hot star spectra which have been discussed. Future work with an expanded template grid may reveal different trends.

\medskip

In the right panel, we present the surface gravities. Here, we note an interesting trend where systems with small flux ratios tend to lie along the diagonal, suggesting strong agreement between \cite{zhang_unveiling_2024} and our parameters. This makes sense, as we expect binaries with little contribution from a secondary to be better approximated by single star models \citep[such as those used by][]{zhang_unveiling_2024} than those with significant light from the secondary. The discrepancy is thus expected to increase with increasing \flux{H}, if the binary decomposition is working as intended. There is a slight tendency for \cite{zhang_unveiling_2024} to report lower values of \logg\ than \todchi\ with larger flux ratios. This may be due to \logg\ being mostly determined by the photometry (\Gaia\ XP) and observed luminosity. A single-star model attributes the total system luminosity, $F_{\textrm A} + F_{\textrm B}$, to one star, whereas our binary fit assigns only $F_{\textrm A}$ to the primary. At similar \teff\, the single-star solution therefore requires a larger radius, placing the star further up the red giant branch and giving a lower \logg. The effect grows with flux ratio, as the secondary contributes more of the total light.

\section{Applications - Combining APOGEE with \textit{Gaia} solutions}\label{sec:applications}

Our analysis has given us a number of additional pieces of information which complement the \Gaia\ solutions. For all cases where we only see an SB1, we have a global, approximate sensitivity threshold on the flux ratio in the \textit{H}-band. For the cases where we see an SB2, we a) get the flux ratio in the \textit{H}-band directly, and b) via isochrones get the masses of the components, as well as the mass ratio. Combining these with existing \Gaia\ binary solutions allows us to characterise the systems in greater detail.

\medskip

It is important to note here that our masses (and thus mass ratios), as well as flux ratios are constrained using PARSEC isochrones. Thus, a change in the input physics of the isochrones would likely change the inferred masses/fluxes, and thus the constraints on other parameters obtained in this section.

\subsection{\Gaia\ Astrometry + APOGEE SB2}

\begin{figure}
    \centering
    \includegraphics[width=\linewidth]{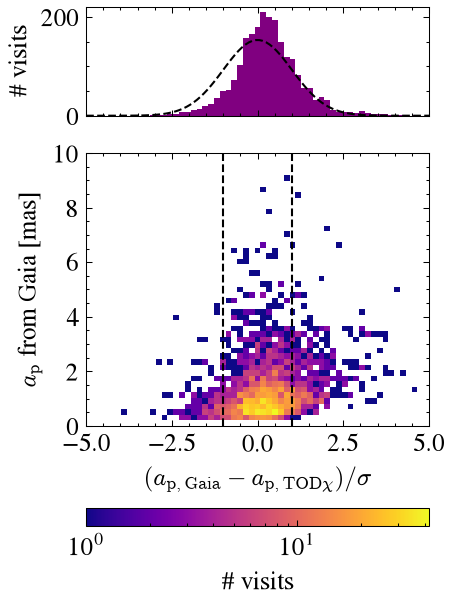}
    \caption{Comparing \Gaia's observed \sma{p} to that computed using our mass- and flux ratios combined with \Gaia\ periods and distances from \citet{bailer-jones_estimating_2021}. The top panel shows a 1D histogram of the normalised residuals $z = (a_{\rm p, Gaia} - a_{\rm p, \todchi})/\sigma$, while the bottom panel shows a 2D histogram of $a_{\rm p, Gaia}$ against $z$. We also overplot a Gaussian with mean 0 and width 1 in black in the top panel, and show the 1-$\sigma$ boundaries using vertical dashed black lines in the bottom panel.}
    \label{fig:aphot_comp}
\end{figure}

\begin{figure*}
    \centering
    \includegraphics[width=0.8\linewidth]{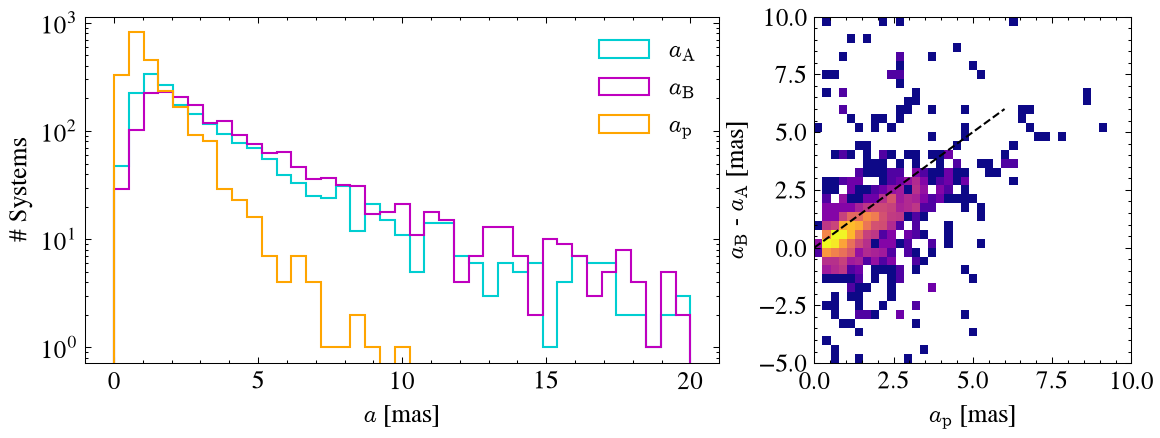}
    \caption[Histogram of photocentre and component semimajor axes for a selection of our SB2 systems with an associated \Gaia\ NSS astrometric solution.]{Left: Histogram of photocentre and component semimajor axes for a selection of our SB2 systems with an associated \Gaia\ NSS astrometric solution. Primary, secondary and photocentre semimajor axes are shown in teal, purple and orange respectively. Right: 2D histogram of the difference in secondary and primary semimajor axes against that of the photocentre.}
    \label{fig:a_hist}
\end{figure*}

About 15\% of visits to \Gaia\ astrometric binaries in the ``Orbital'' category showed evidence of an SB2 nature in our analysis. We acquire the flux ratio in the \textit{G}-band from the isochrones, which also provide masses for both components. Then, considering the \Gaia\ astrometric solution as well as flux- and mass ratios, we can determine the semimajor axes of both components. 

Following \cite{shahaf_triage_2019}, the semimajor axis of the photocentre of an unresolved binary is given by:

\begin{equation}
    \sma{p} = \sma{A} \left( 1 - \frac{f(1 + q)}{q(1 + f)} \right),
    \label{eq:sahar}
\end{equation}

where \sma{A} is the semimajor axis of the primary, $f$ is the flux ratio in the given band, and $q=\mass{B}/\mass{A}$ the mass ratio of the system. This can trivially be rearranged to give the semimajor axis of the primary as a function of \sma{p}, $f$ and $q$. \sma{B} is then simply \sma{A}/q. 

\medskip

For its astrometric orbital solutions, \Gaia\ reports the Thiele-Innes elements $A$, $B$, $F$, and $G$. These are related to \sma{p}, the inclination $i$, the position angle of the ascending node $\Omega$ and the argument of periastron $\omega$ by: 

\begin{align}
A &= \sma{p} \left( \cos \omega \cos \Omega - \sin \omega \sin \Omega \cos i \right) \\
B &= \sma{p} \left( \cos \omega \sin \Omega + \sin \omega \cos \Omega \cos i \right) \\
F &= -\sma{p} \left( \sin \omega \cos \Omega + \cos \omega \sin \Omega \cos i \right) \\
G &= -\sma{p} \left( \sin \omega \sin \Omega - \cos \omega \cos \Omega \cos i \right)
\end{align}

and can be used to recover $\sma{p}$. Thus, with $\sma{p}$ from the \Gaia\ NSS catalogue, and mass- and flux ratios from isochrones, we can compute $a_{A}$ and $a_{B}$ for APOGEE SB2s with an associated \Gaia\ orbital solution.

\medskip

To assess the quality of our \sma{A} and \sma{B} computation, we reverse the computation: for the \Gaia\ astrometric solutions where we found a convincing SB2 model, we compute the expected \sma{p} as a function of our mass- and flux ratio, combining this with \Gaia's period and parallax. Uncertainties are propagated via bootstrapping, assuming Gaussian errors on the relevant parameters. Figure \ref{fig:aphot_comp} shows our results.

\medskip

The top panel shows a histogram of the distribution of the normalised residuals, that is, the difference between the \Gaia\ measurement and our calculation, divided by the combined error. The combined error is simply $\sigma = \sqrt{\sigma_{\rm Gaia}^2 + \sigma_{\rm \todchi}^2}$, where $\sigma_{\rm Gaia}$ is reported in the NSS catalogue, and $\sigma_{\rm \todchi}$ comes from propagating errors on the input parameters using bootstrapping. For a perfect, unbiased estimator, we would expect this distribution to follow a Gaussian with mean 0 and $\sigma = 1$, shown with a black, dashed line. The lower panel shows a 2D histogram of this normalised residual on the x-axis, with the \Gaia-measured \sma{p} on the y-axis. The 1-$\sigma$ boundaries are shown with vertical dashed black lines.

\medskip

Assuming a 1D Gaussian distribution, we expect about 67\% of computations to fall within 1 $\sigma$ of their respective observations, which is in line with what we observe here (72\%). Examining the two panels, we note a tendency for the \todchi-computed \sma{p} to underestimate the \Gaia\ measurement. There does not appear to be an obvious trend with the \Gaia\ \sma{p}. Our \sma{p} is very much subject to the mass- and flux-ratios, and these values come strictly from isochrones. Therefore, the bias may have been introduced by an underlying assumption in the PARSEC isochrones. 

\medskip

Overall, however, we note good, if not perfect, agreement between the two methods for obtaining \sma{p}. This increases our confidence in our method, and we proceed to apply it to the observations to determine \sma{A} and \sma{B} for the relevant systems.

\medskip

The left panel of Figure \ref{fig:a_hist} shows histograms of the photocentre, primary and secondary semimajor axes for our selected targets. We note that component semimajor axes are generally larger than photocentre semimajor axes; this is expected except when $\flux{G} = 0$, when the photocentre traces the primary. There is also a slight trend for larger secondary semimajor axes compared to the primary - this is unsurprising for $q < 1$, as is generally the case for non-interacting MS-MS SB2. This trend can also be observed in the right panel of the same figure, where we show a 2D histogram of the difference between the secondary and primary semimajor axes vs that of the photocentre. As expected, this difference is generally positive, as would be expected from a binary with a primary that is both more massive and more luminous than the secondary. There are, however, a few targets where this is negative, implying, perhaps, an inverted mass ratio. This may occur due to mass transfer (though unlikely due to the generally wide orbits of astrometric binaries), or significant mass loss from an initially more massive evolved primary. Closer inspection of these targets can reveal their nature, or reveal a potential inaccuracy in the calculation of these values.

\medskip

For true twin systems with $q=1$ and $\flux{G}=1$, the expected astrometric signal is 0. This can easily be seen when considering Equation \ref{eq:sahar} - for $q=1$ and $f=1$, the expression in parentheses goes to 0, and thus \sma{p} is 0 irrespective of \sma{A}. The largest astrometric signal (subject to \sma{A}), can be achieved by having $f=0$, which is the case when the secondary component provides no light - an SB1 system. 

\subsection{\Gaia\ Astrometry + APOGEE SB1}

\begin{figure*}
    \centering
    \includegraphics[width=\linewidth]{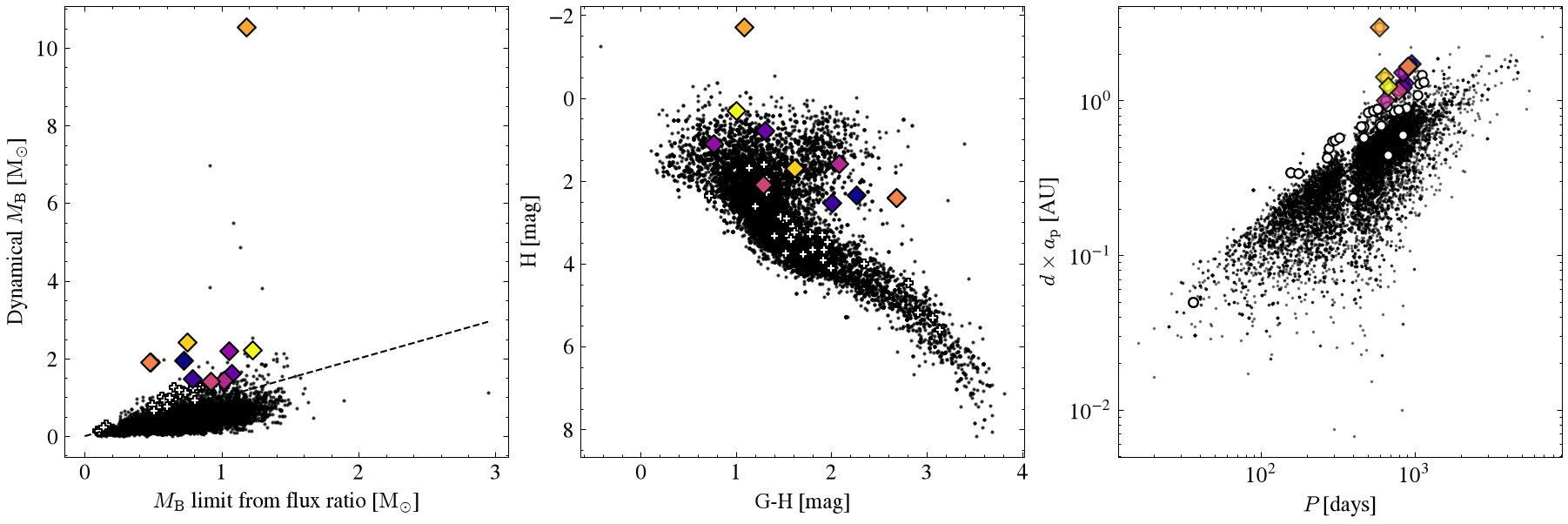}
    \caption{The SB1 candidates with the largest mass discrepancy, with the most significant disagreement between maximal and dynamic secondary mass. The overall SB1 MS sample is shown with black dots, with suspicious targets highlighted as small white crosses, and the heaviest suspicious targets ($M_{\mathrm{B,\,dyn}} \protect\gtrsim 1.4 \protect\msun$) shown as coloured diamonds. The left panel shows the maximum $M_{\mathrm{B,\,max}}$ implied by isochrones on the x-axis, and the dynamically implied $M_{\mathrm{B,\,dyn}}$ on the y-axis. The 1-to-1 line is shown black and dashed. The middle panel shows the position of these targets on a CMD, and the right panel on a $d \times \protect\sma{p}$ vs Period diagram, as in \citet{el-badry_population_2024}}
    \label{fig:suspic_SB1}
\end{figure*}

\begin{figure*}
    \centering
    \includegraphics[width=0.8\linewidth]{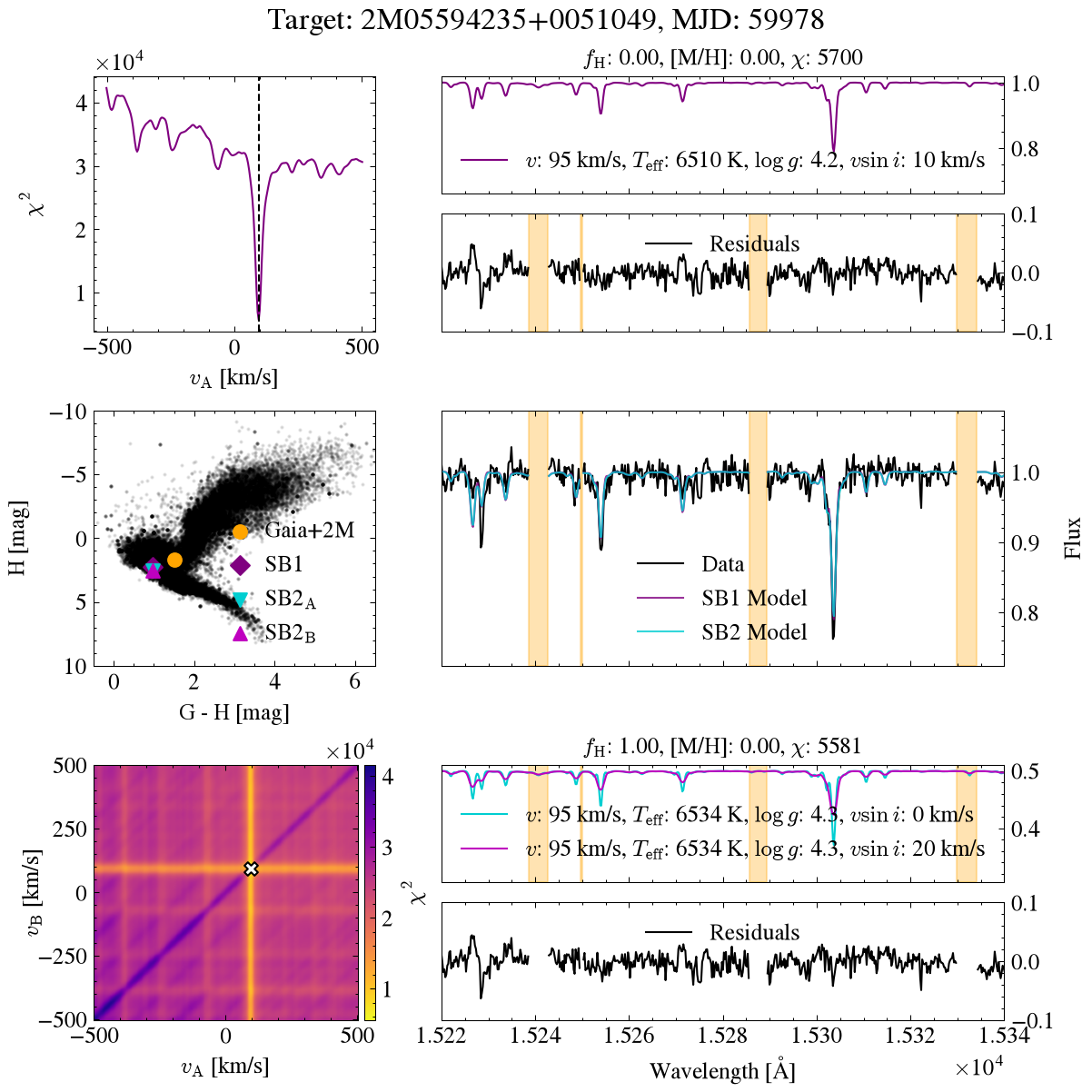}
    \caption{Result of our analysis pipeline for one of the SB1 targets with a high dynamically implied secondary mass.}
    \label{fig:sample_suspic_SB1}
\end{figure*}

For the APOGEE SB1 solutions with associated \Gaia\ astrometry, we do not know the flux- or mass ratio. However, using APOGEE data and PARSEC isochrones, we can use our upper limit in the \textit{H}-band (0.2) to make inferences on the systems by considering Equation 3 from \cite{bailer-jones_component_2026}:

\begin{equation}
  \left(\frac{\sma{p}}{\au}\right)^3 \left(\frac{\period}{\yr}\right)^{-2} \,=\,
  \left(\frac{\mass{A}+\mass{B}}{\msun}\right)
  \left[\frac{1}{1 + 1/q} - \frac{1}{1 + 1/f} \right]^3 \ .
\label{eqn:kepler3_photocentre}
\end{equation}

This relates the semi-major axis of the photocentre \sma{p} and the period \period\ of a binary to the two component masses \mass{A} and \mass{B} as well as the mass ratio $q = \mass{B}/\mass{a}$ and flux ratio $f = F_{\rm B}/F_{\rm A}$. In the case of $f \rightarrow 0$ (dark companion), this reduces to:

\begin{equation}
  \left(\frac{\sma{p}}{\au}\right)^3 \left(\frac{\period}{\yr}\right)^{-2} \,=\,
  \frac{\mass{B}^3}{\left( \mass{A}+\mass{B} \right)^2}.
\label{eqn:kepler3_SB1}
\end{equation}

This corresponds to the minimum secondary mass for a given $P$, \sma{p} and primary mass. It is evident when considering Eq. \ref{eqn:kepler3_photocentre}: any $f>0$ decreases the value of the term in square brackets, necessitating larger \mass{B}.

\medskip

As \sma{p} and \period\ are known from \Gaia, and \mass{A} from our APOGEE analysis, we can constrain \mass{B} and compute this minimum value, propagating errors via the bootstrap method.

\medskip

Further, we can use the PARSEC isochrones to place an additional constraint on \mass{B}. By asserting that the secondary cannot exceed the upper limit on the flux ratio as determined, using \mass{A} and our imposed flux ratio limit, we can compute an upper limit on the  \mass{B}, where $\flux{H} = 0.2$. Any higher mass would then mean the secondary is too bright, and should have been detected as an SB2, unless the velocity separation was unlucky.

\medskip

Thus, if we find a \mass{B} implied by Equation \ref{eqn:kepler3_SB1} that significantly exceeds the upper limit on \mass{B} from the isochrones, it could hint at a compact secondary.

\medskip

There are, of course, caveats to this. The target might have been identified as an SB1 despite consisting of a sufficiently bright secondary, purely due to insufficient velocity separation between the components. Further, if any of the \Gaia\ measurements or our inferred input quantities ($P$, \sma{p}, \mass{A}) are incorrect, the inferred lower limit on the secondary mass from dynamical relations could be spurious. Additionally, as has been discussed, isochrones assume a certain set of input physics that may not always be reflective of reality. 

\medskip

As such, we present this application only as a method of identifying potentially interesting candidates for follow-up study, rather than a definitive list of compact companions.

\medskip

Figure \ref{fig:suspic_SB1} shows the ``most suspicious'' SB1 targets from our sample, i.e. where the disagreement between isochrone implied maximal secondary mass and the dynamically implied minimum secondary mass is most significant. We define $R = \frac{\mass{2, dyn}}{\mass{2, max}}$, and then class as ``suspicious'' those targets where
$(R - 1) / \sigma_R > \theta$, where $\theta$ is some significance threshold. Less massive ($\mass{B, dyn} \lesssim 1.4 \msun$) targets are shown with white crosses, and more massive ($\mass{B, dyn} \gtrsim 1.4 \msun$) ones with coloured diamonds. 10 of these more massive targets reach 5 $\sigma$ significance. We note that while we imposed \logg\ cuts to remove non-MS targets, all the coloured diamonds can be found near the MS turnoff. As stars start ascending the RGB, the luminosity gets increasingly sensitive to mass, so care must be taken not to overinterpret any results.

\medskip

Further, we can plot the targets on a $d \times \sma{p}$ vs Period diagram, where d is the distance from Earth, such as in \cite{el-badry_population_2024}. When considering the right panel of Figure \ref{fig:suspic_SB1}, we note that the targets selected here occupy a similar parameter space as the systems identified as NS candidates in \citet{el-badry_population_2024}. This area lies above the bulk of the binaries, as a stronger astrometric ``wobble'' at the same period can, for example, be achieved by having a massive compact companion (see Equation \ref{eq:sahar}). Our candidates do not appear to share \Gaia\ IDs with the sample from \citet{el-badry_population_2024}, expanding the sample of interesting SB1 candidates.

\medskip

To more closely inspect these targets, we produced Figures similar to those already shown to assess their SB1 vs SB2 nature, and identify potential spurious spectral fits. In Figure \ref{fig:sample_suspic_SB1}, we show an example case from our sample, with the rest found in the Appendix (\ref{fig:sample_suspic_SB1_a} to \ref{fig:sample_suspic_SB1_i}).

\medskip

As with previous individual target plots, we show the 1D \chisq, CMD positions and 2D \chisq\ in the left column, as well as the best SB1 and SB2 models, their associated residuals, and the observed spectrum in the right column. We see that the SB1 model provides a good fit to the data, that is not meaningfully improved upon by the SB2 model. Further, the SB2 model consists of two similar spectra shifted to the same velocity, implying no individual strong secondary signature could be found. This reaffirms these targets as likely SB1 candidates. However, it does not establish that no luminous secondary exists, because components with small instantaneous $\Delta v$ can remain blended.

\medskip

Whether the unseen secondary is indeed a compact companion, or a simple MS star hiding in the light of the ascending primary is to be determined in future work. A potential sufficiently hot white dwarf companion can be identified at much bluer wavelengths, e.g. the GALEX UV band. Cross-matching with GALEX to ascertain which MS SB1 systems contain a hot white dwarf secondary could help shed some light onto this question.

\subsection{Gaia Spectroscopic Binaries + APOGEE Masses}

\begin{figure}
    \centering
    \includegraphics[width=\linewidth]{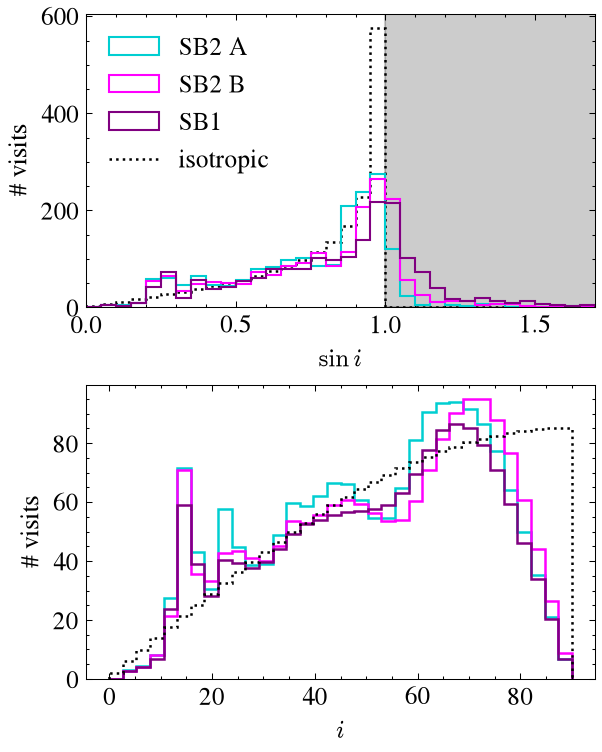}
    \caption{Histograms of \sini\ (top) and $i$ (bottom) computed for \Gaia\ SB2 targets with a \todchi\ SB2 solution using three slightly different formulae. Cyan shows SB2 method A, magenta SB2 method B, and purple the SB1 method. We also show the theoretical distribution for isotropic orientations using a black, dotted line, and mark the unphysical regime where \sini\ $>$ 1 by shading it grey. For SB2-A, $\sim 5\%$ of visits infer an average \sini\ $>$ 1, whereas for SB2-B, it is $\sim 8\%$, and for SB1, $\sim 14\%$.}
    \label{fig:fbin_comp}
\end{figure}

\begin{figure}
    \centering
    \includegraphics[width=\linewidth]{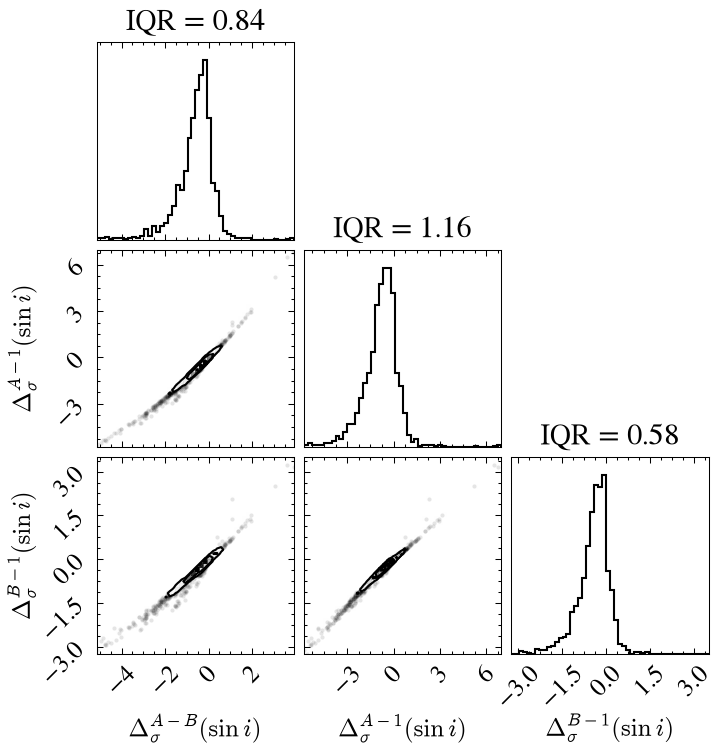}
    \caption{Cornerplot for $\Delta_{\sigma}(\sin i)$ for pairs of methods. The units of the axes are $\sigma$, with titles providing the IQR for each marginal distribution in units of $\sigma$.}
    \label{fig:fbin_corner}
\end{figure}

Another interesting use case for the combination of APOGEE and \Gaia\ observations is considering \Gaia\ spectroscopic solutions together with isochrone-inferred masses obtained in this work. The binary mass function relates the masses and inclination of a system to observables such as the period and velocity semi-amplitude (of one or both components). Depending on if the system is an SB1 or SB2, there are different formulations, which we shall term ``SB1 method'', ``SB2 method A'', and ``SB2 method B''.

\begin{align}
\mathbf{SB1}&: \frac{\mass{B}^3 \sin^3 i}{(\mass{A} + \mass{B})^2} = \frac{P(1-e^2)^{3/2}}{2\pi G} \kay{A}^3,
\label{eq:fbin-1} \\
\mathbf{SB2-A}&: \mass{A} \sin^3 i = \frac{P(1-e^2)^{3/2}}{2\pi G} \kay{B}(\kay{A}+\kay{B})^2,
\label{eq:fbin-A} \\
\mathbf{SB2-B}&: \mass{B} \sin^3 i = \frac{P(1-e^2)^{3/2}}{2\pi G} \kay{A}(\kay{A}+\kay{B})^2.
\label{eq:fbin-B}
\end{align}

If any \Gaia\ spectroscopic solution exists for a given target, \kay{A} (the velocity semi-amplitude of the primary), $P$ (period) and $e$ (eccentricity) are known. For an SB2 system, additionally, \kay{B} (the velocity semi-amplitude of the secondary) is provided. Thus, for targets where our pipeline agrees with \Gaia\ on the SB2 nature of the system, we can use these three formulae as separate methods of determining \sini. If the results are consistent, it increases both our confidence in \Gaia's orbital parameters, as well as our masses.

\medskip

Figure \ref{fig:fbin_comp} shows histograms of \sini\ and $i$ computed for the same set of targets with the three methods stated. We note that all three seem to agree well for $\sini \lesssim 0.7$. For $\sini \gtrsim 0.7$, the SB1 method tends to compute larger values than the SB2 method B, which in turn computes larger values than SB2 method A. Additionally, methods SB2-A and SB2-B essentially go to 0 for $\sini > 1$ - this is reassuring, as a $\sin$ larger than 1 is unphysical. 

\medskip

Assuming isotropic distribution of orbits, we would expect $p(\sin{i}) = \sin{i} / \sqrt{1-(\sin{i})^2}$. Similarly, for $i$ we expect $p(i) = \sin{i}$, which peaks as $i \rightarrow 90 \deg$. These distributions are shown with black, dotted lines in both plots. Our coloured lines broadly follow the overall shape, however, we do observe some discrepancies.

\medskip

First, we note a dearth of targets with inclinations larger than $\sim 75^\circ$. This cannot be explained by simple selection effects, in fact, spectroscopic binary detections are biased towards more edge-on inclinations, and become basically impossible at face-on inclinations. This is clear from Equations \ref{eq:fbin-1}, \ref{eq:fbin-A} and \ref{eq:fbin-B}: if \sini\ goes to 0, because masses and periods cannot be 0 for a physical system, the observed velocity semi-amplitude $K$ must go to 0. Thus, at near edge-on inclinations, we expect both the distribution to increase \emph{and} detection to be more likely. The distribution observed here, with the decay on the right side of the plot above $i \sim 75^\circ$ is likely due to how $i$ is calculated here. We compute $\sin{i}$ from random draws of the input parameters with Gaussian noise - of these draws, especially for near edge-on (and thus common) targets, sometimes the corresponding value of $\sin{i}$ lies above 1. As this is unphysical, we discard these draws and only calculate the $i$ values per draw and their average on the remaining draws. $\sin{i}$ near edge-on inclinations is not very sensitive to $i$: $\sin{i} = 0.95$ corresponds to $i = 72^\circ$ while $\sin{i} = 1$ corresponds to $i = 90^\circ$. Thus, for an edge-on target with $\sin{i} = 1$, about half the draws are discarded, and the remaining ones suggest $i < 90^\circ$ - this also explains the pile-up of $i$ around $65-75^\circ$.

\medskip

Further, we note an offset between our different methods. One possible reason for this discrepancy is the relative importance of the various parameters that enter into the equation for each method. The SB1 method is very sensitive to \mass{B}, where it scales to the third power, while it does not enter at all into SB2 method A and only linearly into SB2 method B. As our simulations have shown, \mass{B} is one of the more poorly constrained parameters in our pipeline. This is due to the secondary's relatively lower contribution to the total light, meaning lower SNR for the secondary contribution. In addition, the masses are not measured directly but assigned from the PARSEC isochrones, and are therefore conditional on the input physics adopted in those models, such as the convective core-overshooting prescription and the treatment of mixing length and mass loss \citep{bressan_parsec_2012}. This also means that the mass errors are likely correlated. A systematic underestimation of \mass{B}, then, could lead to a systematic overestimation of \sini\ in the SB1 method, but would not affect the results of SB2 method A. 

\medskip

Finally, there is a pile-up of targets around $i = 15^\circ$. One possible explanation for these could be an issue with \Gaia's measured orbits. For about half of the targets with $i < 30^\circ$, our measured $\Delta v$ is inconsistent with that predicted by the \Gaia\ orbit for the given observing time, while this is the case for only $\sim 20$\% of targets with $i > 60^\circ$. Further study is necessary to determine whether this alone can explain the anomalous pile-up.

\medskip

To further investigate the performance of the three methods, we compare the differences between pairs of methods, normalised by their associated errors. That is:

\begin{equation}
\Delta_{\sigma}^{A-B}(\sin i)
=
\frac{(\sin i)_{\textrm {SB2-A}} - (\sin i)_{\textrm {SB2-B}}}
{\sqrt{\sigma_{\sin i,\textrm {SB2-A}}^2 + \sigma_{\sin i,\textrm {SB2-B}}^2}},
\end{equation}

where $(\sin{i}_A)$ is the value computed for \sini\ using SB2 method A, $\sigma_{\sin i,A}$ is the associated error, and thus $\Delta_{\sigma}^{A-B}(\sin{i})$ the difference, per target, in the \sini\ as calculated by SB2 method A and SB2 method B. Similarly, for other pairs of methods.

\medskip

We show our results of this in the corner plot in Figure \ref{fig:fbin_corner}. We note a couple of interesting features. First, the differences between pairs of models are all highly correlated. This is reassuring as it means the relative cohesiveness of the histograms in Figure \ref{fig:fbin_comp} is not simply chance, but that individual targets' results are correlated - as would be expected. Secondly, for a perfect distribution we would expect the method differences to be scattered around 0, with an IQR of 1.349. While there does appear to be a pile-up around 0 (meaning for many targets, pairs of methods do agree, at least within the errors), the mean of the distribution is skewed away from this, suggesting a systematic bias in our estimates. Most notably, we see that for pairs SB2-A \& SB2-B, SB2-A \& SB1, and SB2-B \& SB1, this skew is always in the negative direction, implying that, generally, $(\sin{i})_{\textrm {SB2-B}} > (\sin{i})_{\textrm {SB2-A}}$, $(\sin{i})_{\textrm {SB1}} > (\sin{i})_{\textrm {SB2-A}}$ and $(\sin{i})_{\textrm {SB1}} > (\sin{i})_{\textrm {SB2-B}}$. This is in line with what we see in Figure \ref{fig:fbin_comp}. Additionally, the fact that the computed IQR for all three pair differences is smaller than the, for a Gaussian, expected value of 1.349, suggests that either the underlying distribution is not Gaussian, or that the error has been overestimated. As the error on \sini\ derives from the errors on the masses, period, and velocity semi-amplitude(s), this suggests that one, or multiple, of these have been overestimated. The likely culprits are our masses, as we estimated fractional, conservative errors on these from our simulations.

\subsection{\Gaia\ spectroscopic orbits + APOGEE RVs}

\begin{figure}
    \centering
    \includegraphics[width=\linewidth]{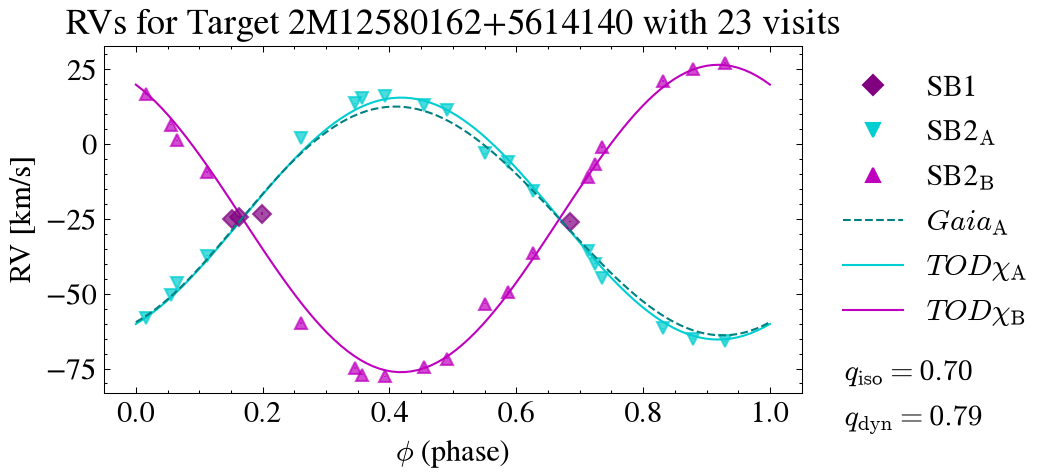}
    \caption[RVs of the components for one target and the associated \Gaia\ spectroscopic orbital solution.]{RVs of the components of one target, with cyan and magenta triangles showing the RVs of the primary and secondary in SB2 fits, and purple diamonds the RVs of the visible components in SB1 fits. We also show a best-fit orbital solution for both components (cyan and magenta lines for primary and secondary, respectively), as well as the \Gaia\ spectroscopic orbital solution (dashed teal line). \Gaia\ identified this target as SB1.}
    \label{fig:rvs_SB2}
\end{figure}

Finally, we can use the RVs determined in this work to test the consistency of, and in favourable multi-epoch cases refine, an existing \Gaia\ orbital solution. In Figure \ref{fig:rvs_SB2} we compare the epoch velocities of one or both components (depending on if the target was identified as an SB1 or SB2) acquired for different observations of a single target, to the \Gaia\ spectroscopic orbital solution (teal dashed line). This presents a test case of the procedure. We also differentiate between epochs where \todchi\ identified the system as SB1 (purple diamonds) vs SB2 (cyan and magenta triangles, for the primary and secondary respectively). Additionally, we overplot our best-fit orbital solution to our RVs using cyan and magenta lines for the primary and secondary, respectively, computed with \verb|harv| \citep{price-whelan_harv_2026}.

\medskip

The system shown in Figure \ref{fig:rvs_SB2} is particularly interesting, hence its inclusion here. For many, but not all, of the observed APOGEE spectra, we identified this target as SB2. As \Gaia\ labelled this target as SB1, we show the \Gaia\ spectroscopic solution for the primary. 

\medskip

We note the clear velocity curve drawn by the secondary RVs as measured from APOGEE spectra and remind the reader that each epoch was analysed independently, with no orbital constraints being imposed on RVs at any point in the pipeline. The presence of this curve lends credence to the identification and characterisation of this system as SB2.

\medskip

Furthermore, we note that the epochs where we fail to discern the target as SB2 are those where the primary and secondary RV are very close to each other, likely leading to line-blending and prohibiting \todchi\ from correctly identifying the target as SB2 due to our velocity separation threshold. A future multi-epoch approach that computes a joint fit for all observations of the same target may help in producing more self-consistent results \citep[such as employed in][]{seeburger_autonomous_2024}.

\paragraph{Mass ratios}

\begin{figure}
    \centering
    \includegraphics[width=\linewidth]{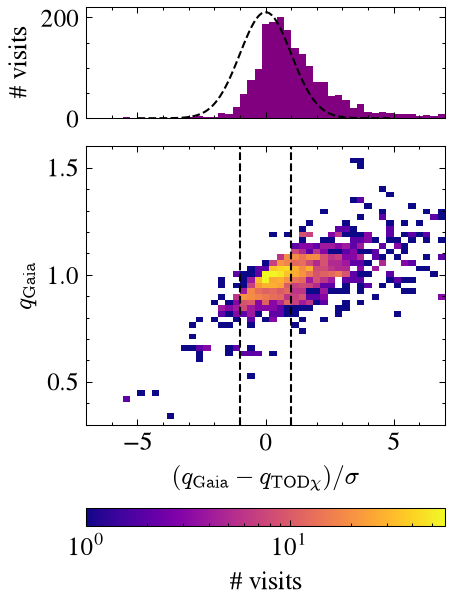}
    \caption{Comparing \Gaia's $q = K_1/K_2$ to that of our isochrone derived models. The top panel shows a 1D histogram of the normalised residuals $z = (q_{\rm Gaia} - q_{\rm \todchi})/\sigma$, while the bottom panel shows a 2D histogram of $q_{\rm Gaia}$ against $z$. We also overplot a Gaussian with mean 0 and width 1 in black in the top panel, and show the 1-$\sigma$ boundaries using vertical dashed black lines in the bottom panel.}
    \label{fig:q_comparison}
\end{figure}

For targets where \Gaia\ provides an SB2 solution, we can compare the dynamically inferred mass ratio from the ratio of the RV semi-amplitudes ($q_{\rm Gaia}$) to our isochrone-derived model $q_{\rm \todchi}$. In the top panel of Figure \ref{fig:q_comparison}, we see a histogram of the distribution of the normalised residuals $z = (q_{\rm Gaia} - q_{\rm \todchi})/\sigma$, where $\sigma$ is the combined error of the two estimates. For an unbiased estimator, we expect this distribution to follow a Gaussian with mean 0 and $\sigma = 1$, shown with a black, dashed line. The lower panel shows a 2D histogram with $q_{\rm Gaia}$ on the y-axis, and $z$ on the x-axis, and the 1-$\sigma$ boundaries with vertical dashed black lines.

\medskip

Upon closer examination, we note a tendency for $q_{\rm Gaia} > q_{\rm \todchi}$, i.e., the mean of the purple histogram is offset in the positive x-direction relative to the ``perfect'' Gaussian. The width of the two, however, is approximately comparable, suggesting errors are decently calibrated. Additionally, when considering the bottom panel, we note a trend: $z$ tends to be positive for larger $q_{\rm Gaia}$, and negative for smaller $q_{\rm Gaia}$. This hints at our method tending towards a more narrow distribution of the mass ratio than the \Gaia\ values. This may be due to a number of reasons, such as underlying assumptions in the PARSEC isochrones, selection effects, and a sparsely sampled $q$ parameter space.

\medskip

While we consider multiple visits to the same target separately in this work, there are, of course, additional benefits to be gained from analysing them together. We illustrate one of them here:

\medskip

In Figure \ref{fig:rvs_SB2}, we show our computed epoch RVs (cyan and magenta triangles) as well as a best-fit SB2 orbital solution (cyan and magenta lines) computed with \verb|harv|. By taking the ratio of the best-fit velocity semi-amplitudes for the primary and secondary, we can compute a dynamical estimate for the mass ratio, and compare this to our isochrone-based estimate - here, they agree to within the errors.

\medskip

An extension of this test, computing orbital fits for all SB2-identified targets with multiple visits to test the agreement of isochrone-derived $q$s with dynamical $q$s is a task for future work.

\section{Conclusions and Future Work}\label{sec:conclusion}

In this work, we set out to demonstrate the capability of single-epoch APOGEE spectra to determine spectral parameters for a wide variety of binaries using our \todchi\ algorithm. We explored over 60,000 spectra, treating them individually, and using PARSEC isochrones and \Gaia\ and 2MASS photometry to place physically informed priors on the analysis. We found generally good agreement between the binary categories determined in this work compared with \Gaia\ NSS. There were a number of systems identified as SB2 by \Gaia\ which we did not classify as such. Frequently this appears to be due to data issues such as poor normalisation, or a bad data-model match, particularly for hot and rapidly rotating stars. In a number of cases there was no clear velocity offset between the two templates used in the SB2 model, which we do not classify as secure SB2s. This could suggest either an unlucky timing of the observation near a low-RV phase, or perhaps an issue in the \Gaia\ identification. Conversely, we clearly identify a number of \Gaia\ SB1s as SB2s, demonstrating the power of even single-epoch high resolution NIR observations in potentially classifying spectroscopic binaries.

\medskip

There are a number of obvious extensions to this initial, exploratory work:

\begin{itemize}
    \item Expand the catalogue of model spectra by considering more effective temperatures, surface gravities, metallicities, and rotations. Particularly, accurate models extending to higher \teff\ will allow us to achieve better spectral fits for stars that are currently poorly approximated by the set of templates because their temperatures are in excess of those covered by \verb|Korg.jl|. As our templates incorporate a maximum of $v\sin i$ = 50 km/s, extending this could aid in detecting and correctly characterising rapid rotators. These stars are likely interesting targets for further study. Objects with good S/N where the algorithm performs poorly even with an expanded template set warrant closer examination. They might exhibit exotic features such as emission lines or be subject to data issues that are important to address.
    \item Explore the effect of different isochrone input physics. This could be achieved, for example, by using a different set of isochrones such as MIST \citep{Choi2016}, or computing models manually with a stellar evolution code of choice. While very time consuming, such an exercise could help analyse the effects of various stellar evolution prescriptions (e.g. wind mass loss, core overshooting) on the results of the sample explored here.
    \item Determine the coherence of parameters obtained for different observations of the same system. In principle, barring variable stars, the spectral parameters for each component should remain the same across observations, as should the flux ratio of the system. Large discrepancies between the acquired parameters for different epochs may point towards a high sensitivity to noise or systems outside of the explored parameter space, allowing us to better quantify our certainty in the results. Further, obtaining multiple RVs for the same system, we can attempt to fit an orbit. This can serve two purposes. First, to constrain orbital parameters and compare e.g. the dynamical mass ratio to that implied by the photometry + spectral fit. Second, to contrast with the \Gaia\ spectroscopic solution, if it exists, and, if in concordance, use the additional data to tighten constraints on the parameters.
    \item Select MS SB1 systems with \Gaia\ astrometric solutions and cross-match with GALEX UV photometry to identify potential hot white dwarf secondaries. For systems without UV excess, take the \textit{G}-band flux ratio to have an upper limit equal to the upper limit determined here in the \textit{H}-band, and use this information to fully solve the astrometric orbit. For systems with UV excess, attempt to constrain the radius and temperature of the white dwarf companion to derive a flux ratio in the \textit{G}-band and proceed with refining the astrometric solution.
    \item Utilise the \Gaia\ selection function and orbital solutions paired with the APOGEE selection function and \todchi\ detection function to query if the distributions of SB1, SB2 and other systems determined in this work are consistent with our understanding of the population of stellar multiplicity distribution functions. Further, test if distributions of orbital parameters among SB1 and SB2 is consistent with values reported in the literature.
\end{itemize}

\section*{Acknowledgements}

We thank Sebastian Kamann for input and feedback on the manuscript.

\medskip

RS, HWR, JMH, JV, JL and BP acknowledge support from the European Research Council through ERC Advanced Grant No. 101054731. RS additionally gratefully acknowledges funding from UKRI through a Future Leaders Fellowship (grant no. MR/Y034147/1). AKS acknowledges support for this work provided by NASA through the NASA Hubble Fellowship grant HST-HF2-51564.001-A awarded by the Space Telescope Science Institute, which is operated by the Association of Universities for Research in Astronomy, Inc., for NASA, under contract NAS5-26555. J.G.F-T gratefully acknowledges the support provided by ANID Fondecyt Regular No. 1260371.

\medskip

The research behind these results has (partially) received funding from the BELgian federal Science Policy Office (BELSPO) through PRODEX grant PLATO (ZKE8588), from the Flemish Government under the long-term structural Methusalem funding program by means of the project SOUL: Stellar evolution in full glory, grant METH/24/012 at KU Leuven, and from the Research Foundation – Flanders (FWO) (grant agreement G0ABL24N)

\medskip

This publication made extensive use of the online authoring Overleaf platform (\url{https://www.overleaf.com/}).\\
The data processing and analysis made use of
        \verb|matplotlib| \citep{hunter_matplotlib_2007},
        \verb|NumPy| \citep{harris_array_2020},
        the \verb|IPython| package \citep{perez_ipython_2007},
        \verb|SciPy| \citep{virtanen_scipy_2020}
        and
        \verb|AstroPy| \citep{the_astropy_collaboration_astropy_2013, the_astropy_collaboration_astropy_2018, the_astropy_collaboration_astropy_2022}

\medskip

Funding for the Sloan Digital Sky Survey V has been provided by the Alfred P. Sloan Foundation, the Heising-Simons Foundation, the National Science Foundation, and the Participating Institutions. SDSS acknowledges support and resources from the Center for High-Performance Computing at the University of Utah. SDSS telescopes are located at Apache Point Observatory, funded by the Astrophysical Research Consortium and operated by New Mexico State University, and at Las Campanas Observatory, operated by the Carnegie Institution for Science. The SDSS web site is \url{www.sdss.org}.

\medskip

SDSS is managed by the Astrophysical Research Consortium for the Participating Institutions of the SDSS Collaboration, including the Carnegie Institution for Science, Chilean National Time Allocation Committee (CNTAC) ratified researchers, Caltech, the Gotham Participation Group, Harvard University, Heidelberg University, The Flatiron Institute, The Johns Hopkins University, L'Ecole polytechnique f\'{e}d\'{e}rale de Lausanne (EPFL), Leibniz-Institut f\"{u}r Astrophysik Potsdam (AIP), Max-Planck-Institut f\"{u}r Astronomie (MPIA Heidelberg), Max-Planck-Institut f\"{u}r Extraterrestrische Physik (MPE), Nanjing University, National Astronomical Observatories of China (NAOC), New Mexico State University, The Ohio State University, Pennsylvania State University, Smithsonian Astrophysical Observatory, Space Telescope Science Institute (STScI), the Stellar Astrophysics Participation Group, Universidad Nacional Aut\'{o}noma de M\'{e}xico, University of Arizona, University of Colorado Boulder, University of Illinois at Urbana-Champaign, University of Toronto, University of Utah, University of Virginia, Yale University, and Yunnan University.

\section*{Data Availability}

The catalogue produced in this work is available on zenodo at the following DOI: \href{https://doi.org/10.5281/zenodo.24746663}{doi.org/10.5281/zenodo.24746663}.



\bibliographystyle{mnras}
\bibliography{references,example} 




\appendix

\section{Supplemental material}

\subsection{Comparison with other catalogues}
\label{ap:comparison}

This work does, of course, not pose the only attempt to leverage spectroscopic data to classify and characterise binary stars. The \Gaia\ NSS catalogue, heavily used here, relies in part on multi-epoch RVS observations. Furthermore, there are many other studies which employ different methods to constrain a range of parameters; it would exceed the scope of this manuscript to discuss them all, but we want to draw comparisons to two examples: the SBX catalogue \citep{pourbaix_sb9_2004, merle_sb9_2026}, and a more recent work by \citet{saad_spectroscopic_2026}. 

\subsubsection{SBX}

\begin{figure}
    \centering
    \includegraphics[width=\linewidth]{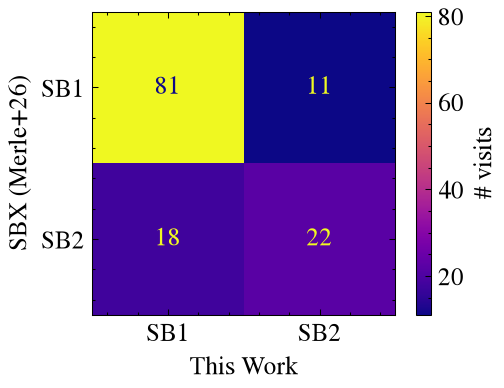}
    \caption{Confusion matrix of the SBX classification vs that of \todchi. Each square is coloured by the number of visits that fall within, with the number of visits also written on the square.}
    \label{fig:confm_SBX}
\end{figure}

\begin{figure}
    \centering
    \includegraphics[width=\linewidth]{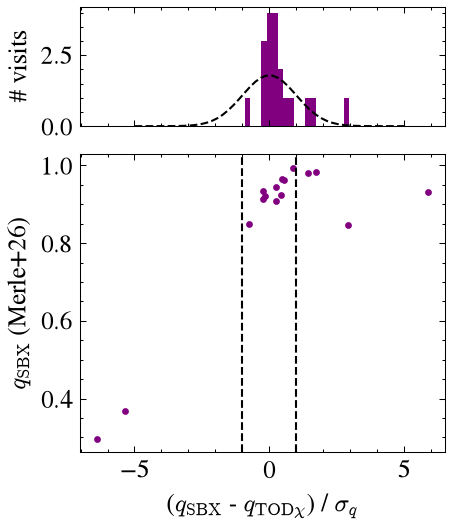}
    \caption{Comparing SBX mass ratios to \todchi\ values. The top panel shows a 1D histogram of the normalised residuals $z = (q_{\rm SBX} - q_{\rm \todchi})/\sigma$, while the bottom panel shows a scatterplot of $q_{\rm SBX}$ against $z$. We also overplot a Gaussian with mean 0 and width 1 in black in the top panel, and show the 1-$\sigma$ boundaries using vertical dashed black lines in the bottom panel.}
    \label{fig:q_SBX}
\end{figure}

SBX differs from this work in that it consists of a number of well-studied binary systems, drawing parameter constraints from different works. Much of the analysis is based on multi-epoch studies, providing a unique opportunity to constrain orbits, which is not possible using single-epoch observations.

\medskip

We show a confusion matrix of targets classified as SB1 and SB2 in SBX vs this work in Figure \ref{fig:confm_SBX}. Out of a total of 132 visits to targets which can be found in SBX, 81 are classified as SB1, and 22 classified as SB2 in both catalogues. We fail to confirm 18 of the SBX SB2s as such, and label 11 of the SBX SB1s as SB2s. Due to the much more in-depth analysis afforded to each target in SBX, the mismatch likely stems from shortcomings of our method. 

\medskip

For the SBX SB2s which we termed SB1s, a likely culprit is insufficient velocity separation between the components at the APOGEE observing epoch. Depending on the orbital configuration, this may be due to overall too-low velocity semi-amplitudes, which consistently fall below our classification limit, or unfortunately timed observations which happen to fall near conjunction, both leading to small $\delta v$. Detailed analysis of the SBX orbits and predicted $\delta v$ at the relevant observation times may help shed light on this. For targets where the velocity separation should be sufficient, a poor model match, low SNR, or incorrect isochrone physics may still lead to a spurious classification. 

\medskip

The SBX SB1s which we classified as SB2s clearly show some of the (already discussed) limitations of our analysis. In particular, visual inspection of the spectra frequently reveals hot primaries (for which models are poor), low SNR, or spurious fluxes in the reduced spectra. 

\medskip

Exploring these discrepancies in more detail will be left to future work.

\medskip

In Figure \ref{fig:q_SBX}, we compare the mass ratios for the targets which both SBX and \todchi\ identified as SB2. The top panel shows a histogram of the normalised residual, $z = (q_{\rm SBX} - q_{\rm \todchi})/\sigma$. The bottom panel shows a scatter plot, with this $z$ on the x-axis and $q_{\rm SBX}$ on the y-axis. Additionally, we overplot a Gaussian with mean 0 and $\sigma = 1$ on the top panel, and mark the 1-$\sigma$ region on the bottom panel with vertical dashed lines.

\medskip

Due to the small population (22 visits), it is difficult to make strong, conclusive statements. We note that the mean of the histogram lies within 1 $\sigma$ of 0, indicating broad agreement between the two distributions, further evidenced by the fact that most of our mass ratio values fall within 1 $\sigma$ of the SBX values. Additionally, some of the targets with the largest discrepancy have an SBX mass ratio around 0.4 and below, which we significantly overestimate. 

\subsubsection{\citet{saad_spectroscopic_2026}}

\begin{figure}
    \centering
    \includegraphics[width=\linewidth]{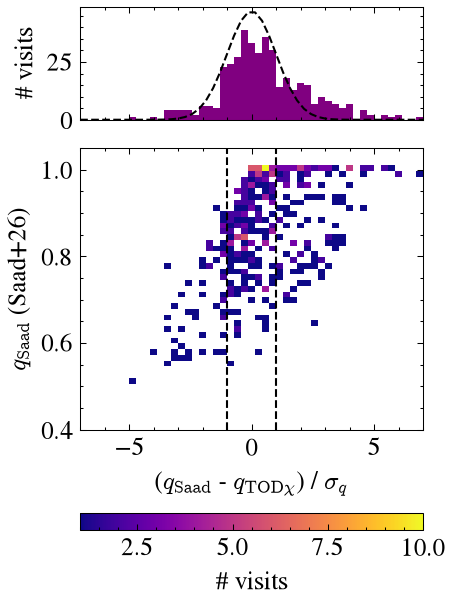}
    \caption{Comparing SBX mass ratios to \todchi\ values. The top panel shows a 1D histogram of the normalised residuals $z = (\qSAAD - q_{\rm \todchi})/\sigma$, while the bottom panel shows a 2D histogram of $\qSAAD$ against $z$. We also overplot a Gaussian with mean 0 and width 1 in black in the top panel, and show the 1-$\sigma$ boundaries using vertical dashed black lines in the bottom panel.}
    \label{fig:q_SAAD}
\end{figure}

The \citet{saad_spectroscopic_2026} catalogue (henceforth \citetalias{saad_spectroscopic_2026}) uses both comparable data and methods to this work. They leverage LLM-based classification to identify over 40,000 potential SB2 candidates among combined spectra of dwarfs from APOGEE DR 19 data. This process involves comparing single- and double-lined models and selecting a classification based on improvement of the fit. They employ MIST isochrones to constrain secondary parameters as a function of the mass ratio $q$.

\medskip

Out of $\sim$1600 visits with targets in both catalogues, we recover $\sim$25\% as SB2. While this may seem like a low fraction, we point out that multi-epoch analysis in \citetalias{saad_spectroscopic_2026} revealed around 46\% of their SB2 candidates with multiple visits as preferring a two-star model over a single-star one. For the remaining visits, similar reasons for \todchi\ classifying them as SB1 might apply as when comparing to SBX; insufficient $\delta v$, low SNR and poor model fit being the principal culprits.

\medskip

The more substantial overlap between our catalogue and \citetalias{saad_spectroscopic_2026} allows for some interesting insights into the obtained $q$ values. We show this in Figure \ref{fig:q_SAAD}, where we compare the mass ratios between the two works via the normalised residual, $z = (\qSAAD - q_{\rm \todchi})/\sigma$. It is important to note here that we were unable to identify the error on $q$ obtained by \citetalias{saad_spectroscopic_2026}, thus the total $\sigma$ is likely underestimated. 

\medskip

The top panel shows a 1D histogram of the distribution of $z$, with a Gaussian of mean 0 and $\sigma = 1$ overplotted (black dashed line). In the bottom panel we see a 2D histogram of $\qSAAD$ against $z$, revealing a strong trend with mass ratio. Generally, \todchi\ tends to overestimate the mass ratio relative to \citetalias{saad_spectroscopic_2026} for small $q$, and underestimate it for large $q$. Additionally, there is a pile-up of $q \sim 1$ in the \citetalias{saad_spectroscopic_2026} catalogue, which we do not recover. While detection is biased towards $q$ closer to 1, more in-depth analysis of the samples and their underlying selection effects is needed to determine the sources of discrepancy. Overall, however, we note that the histogram in the top panel broadly agrees with the ``ideal'' Gaussian, with a heavier tail on the right-hand side likely due to the aforementioned $q = 1$ pile-up in \citetalias{saad_spectroscopic_2026}.

\medskip

While initial comparisons between \todchi\ and the two selected catalogues show some promising results, an extended analysis, taking into account detection probability, selection effects, and biases of the various methods would allow for more comprehensive conclusions to be drawn. Such an in-depth comparison would, however, exceed the scope of this manuscript and is left to future work, along with comparison to other SB2 and binary catalogues.

\subsection{Simulations}

\begin{figure*}
    \centering
    \includegraphics[width=\linewidth]{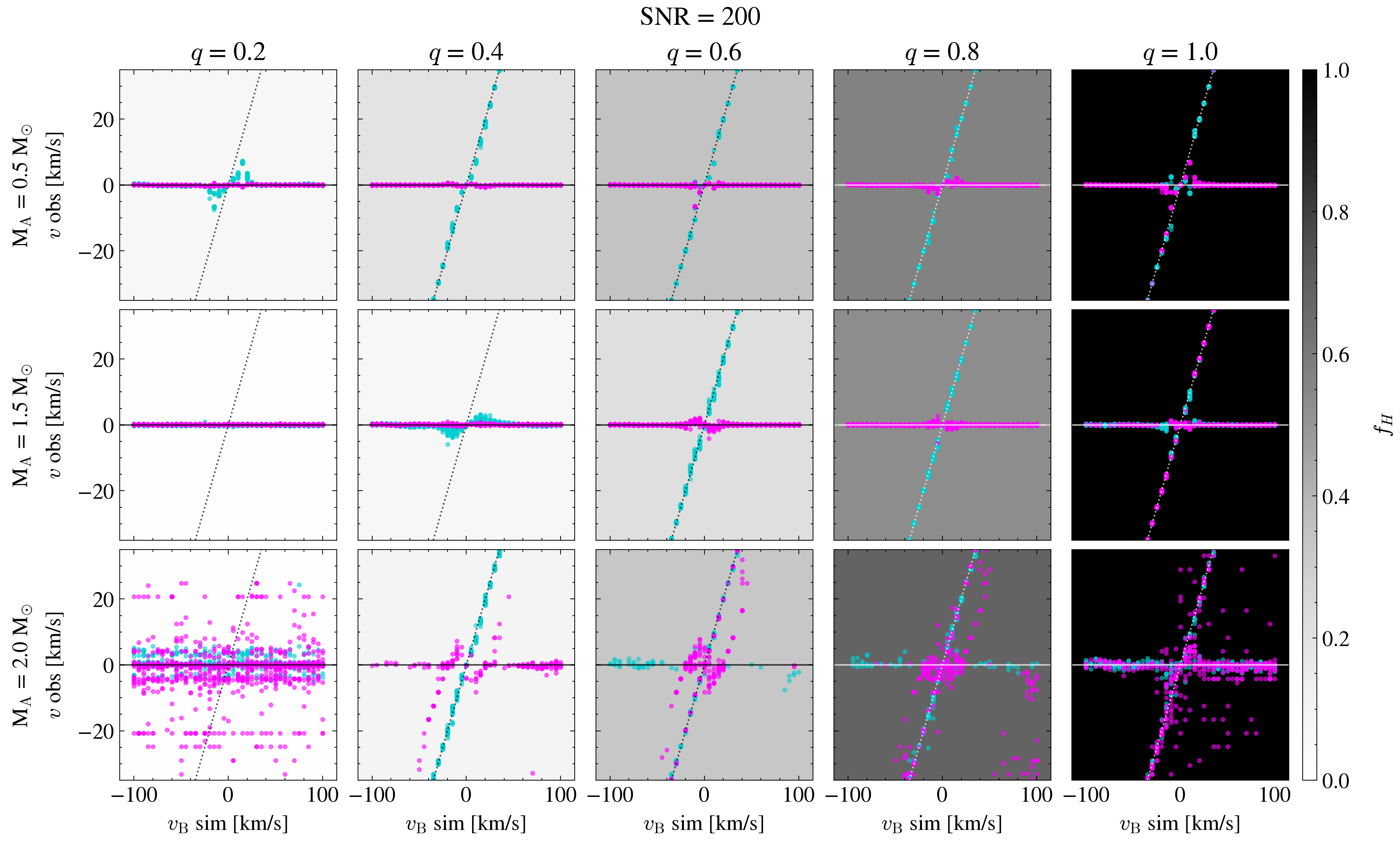}
    \caption{Pipeline performance on synthetic data with SNR = 200. Different rows show different primary masses (0.5, 1.5 and 2 \msun, top to bottom), while different columns show different mass ratios (0.2, 0.4, 0.6, 0.8, 1, from left to right). Magenta and cyan points show recovered primary and secondary velocities, respectively, while the horizontal and diagonal dotted lines show the simulated primary and secondary velocities, respectively. the background of each panel is coloured according to \flux{H}. Analogous to Figure \ref{fig:velocity_sims}}
    \label{fig:sim_velocities_all}
\end{figure*}

Here, we show the results of our simulations for primary masses of 0.5, 1.5 and 2 \msun\ and SNR of 200. Figure \ref{fig:sim_velocities_all} shows a similar result as Figure \ref{fig:velocity_sims} - below a certain flux ratio, the secondary is no longer detected, and the cyan dots no longer lie on the theoretical secondary velocity line. We also note that while for primaries up to 1.5 \msun, the scatter of velocities is generally small, this is not true for the 2 \msun\ primary. Here, the algorithm does not perform as well, leading to poor velocity accuracies. This is likely due to the absence of abundant, narrow metal lines in hotter stars, which mainly show few and broad Balmer lines, making analysis more difficult.

\medskip

\begin{figure*}
    \centering
    \includegraphics[width=0.8\textwidth]{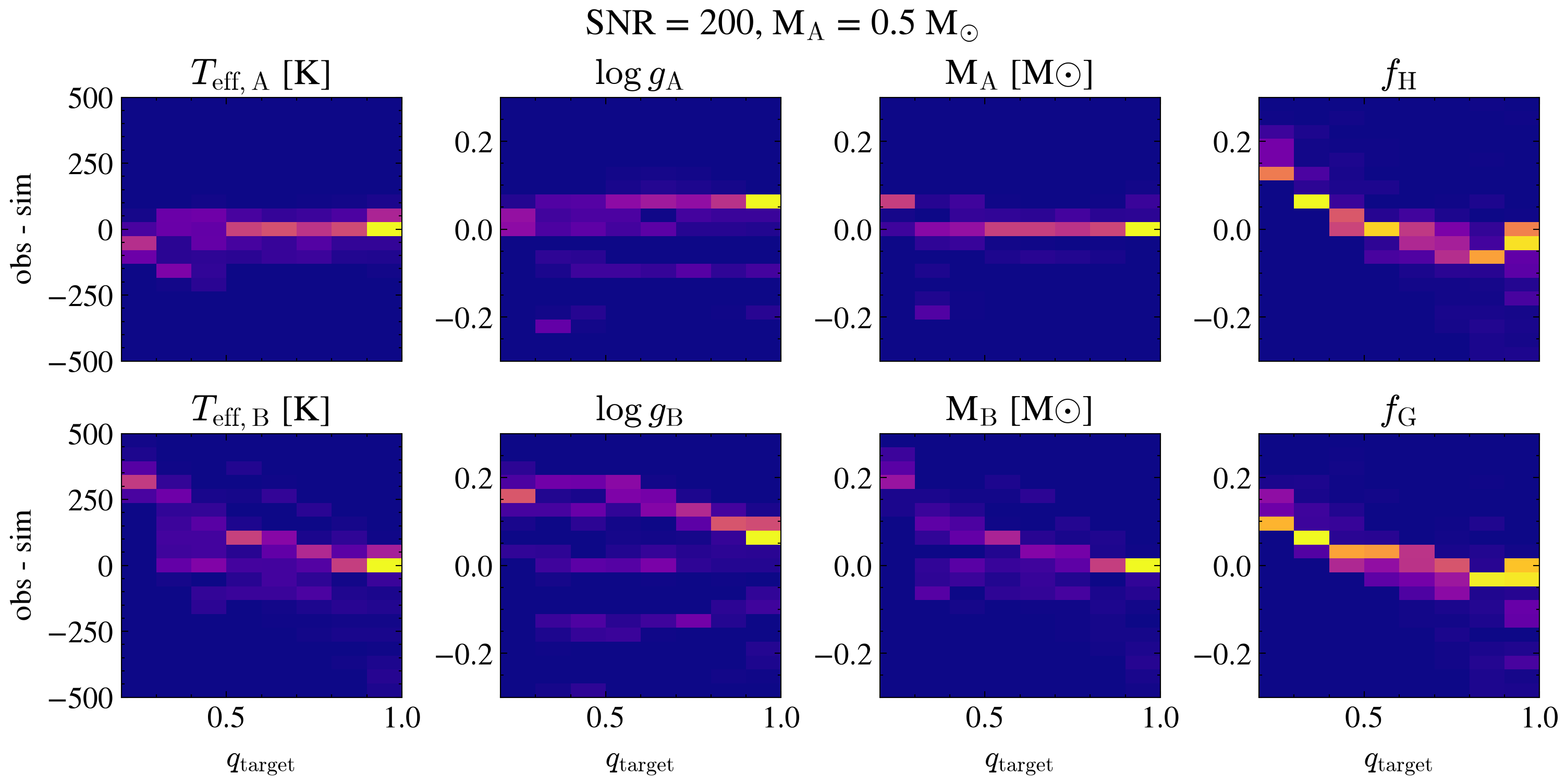}
    \includegraphics[width=0.8\textwidth]{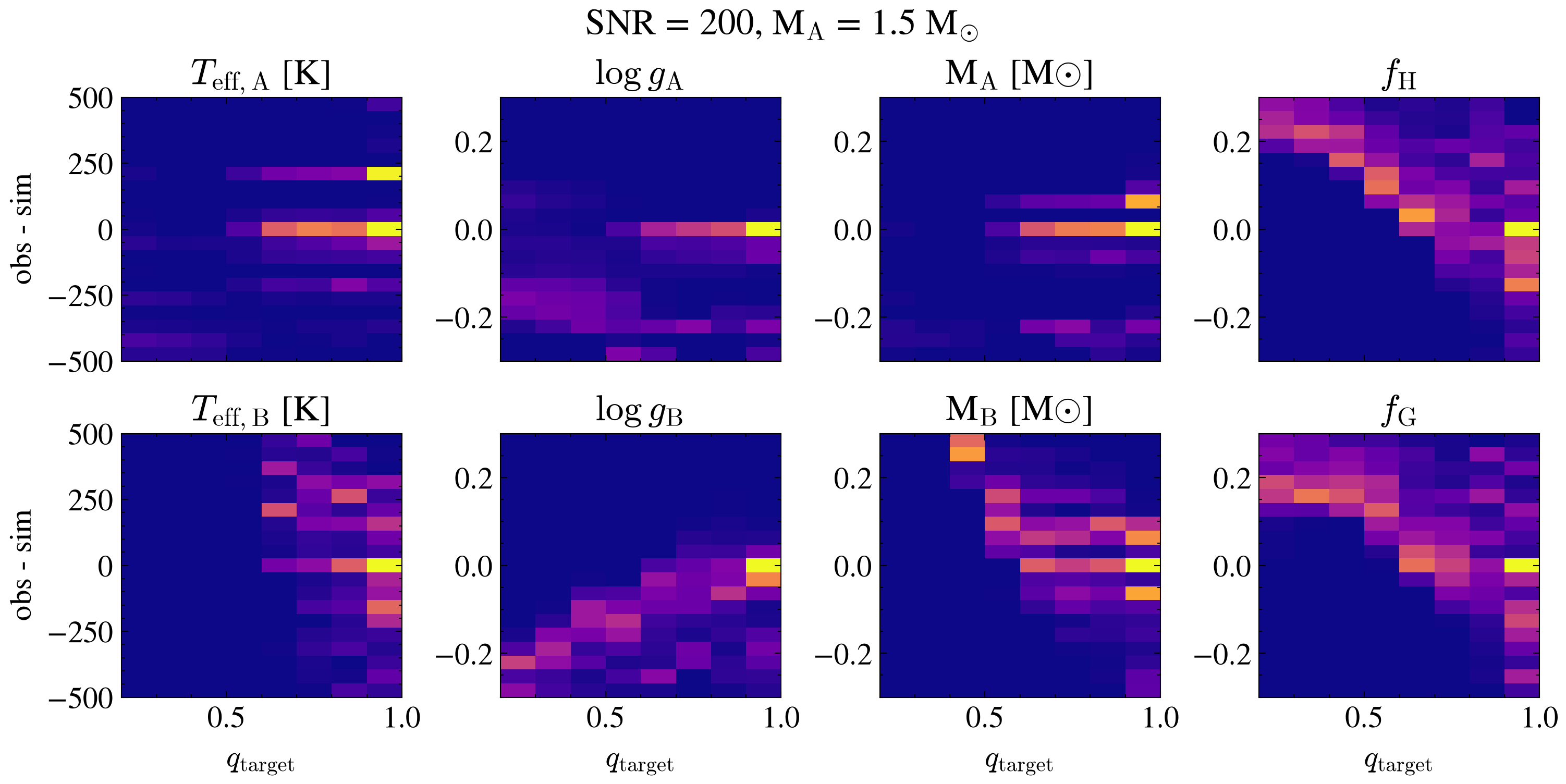}
    \includegraphics[width=0.8\textwidth]{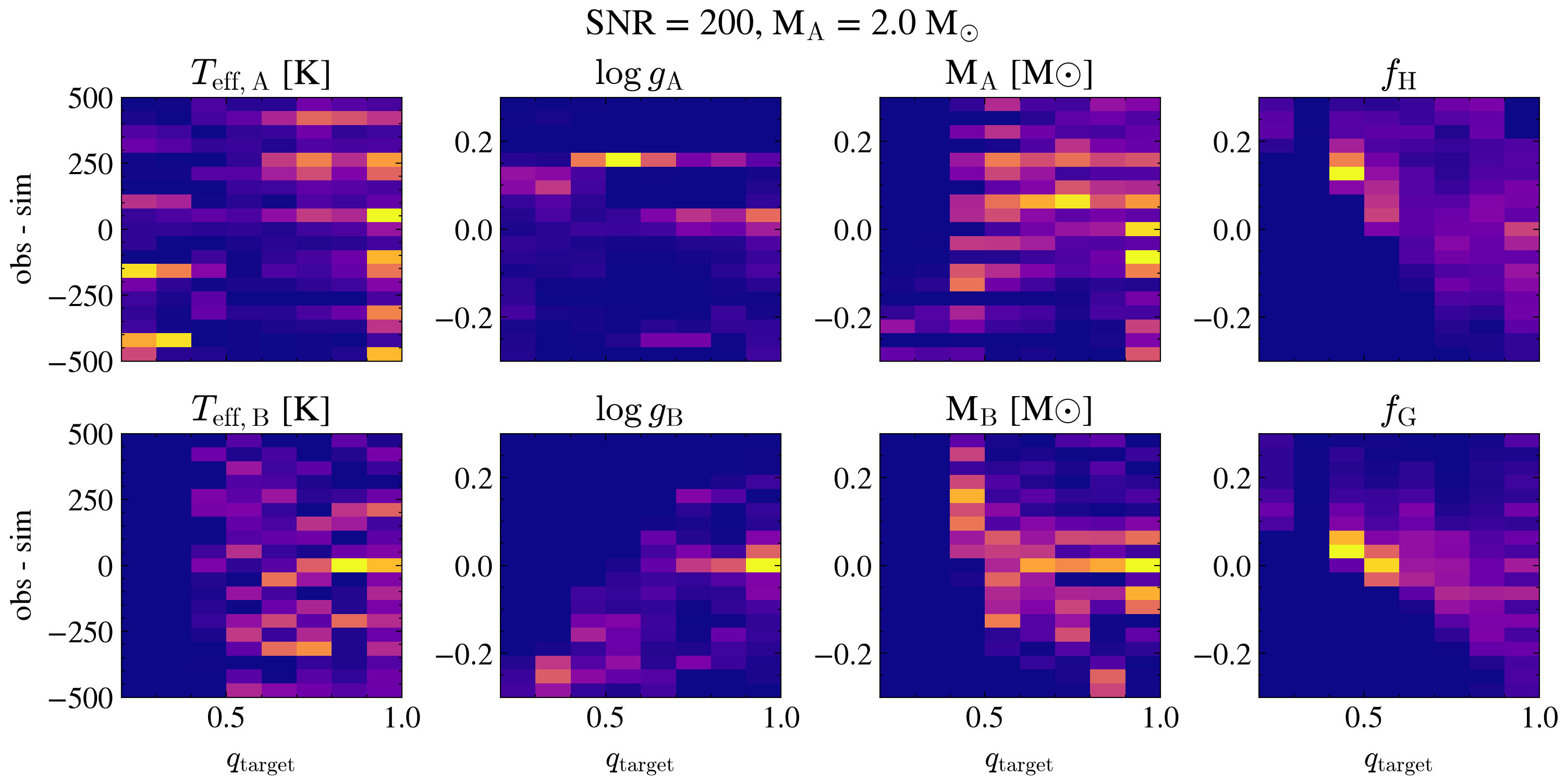}
    \caption{Pipeline performance on synthetic data with SNR = 200. The top two rows show a simulated 0.5 \msun\ primary, middle two a 1.5 \msun\ primary and bottom two a 2 \msun\ primary. For each block, different panels show the different parameters, with the columns showing \teff\, \logg\, mass and \flux respectively, from left to right. For the first three, the top panel shows the primary while the bottom shows the secondary; for the flux ratio panels, top shows the $H$ band and bottom the $G$ band. Each panel shows a 2D histogram, with the x-axis showing the mass ratio $q$ of the simulation, and the y-axis the absolute difference between the simulated and recovered parameter. Analogous to Figure \ref{fig:param_biases}.}
    \label{fig:param_biases_app}
\end{figure*}

Figure \ref{fig:param_biases_app} shows the difference between recovered and simulated parameters, as a function of the mass ratio q, for simulated observations with a primary of 0.5, 1.5 and 2.0 \msun\ at a SNR of 200. Similarly to the 1 \msun\ case shown in Figure \ref{fig:param_biases} in the main text, we see that below a certain mass ratio, the recovery of the secondary parameters deteriorates, owing to the secondary spectrum no longer being detected in the composite observation. While for the lowest mass primary, this occurs only at very small mass ratios, for the 1.5 and 2 \msun\ primaries, recovery of the secondary below a mass ratio of about 0.5 becomes nearly impossible. As with other metrics, we also see the worst performance here on the 2 \msun\ primary, for reasons previously detailed.

\medskip

\begin{figure*}
    \centering
    \includegraphics[width=0.8\textwidth]{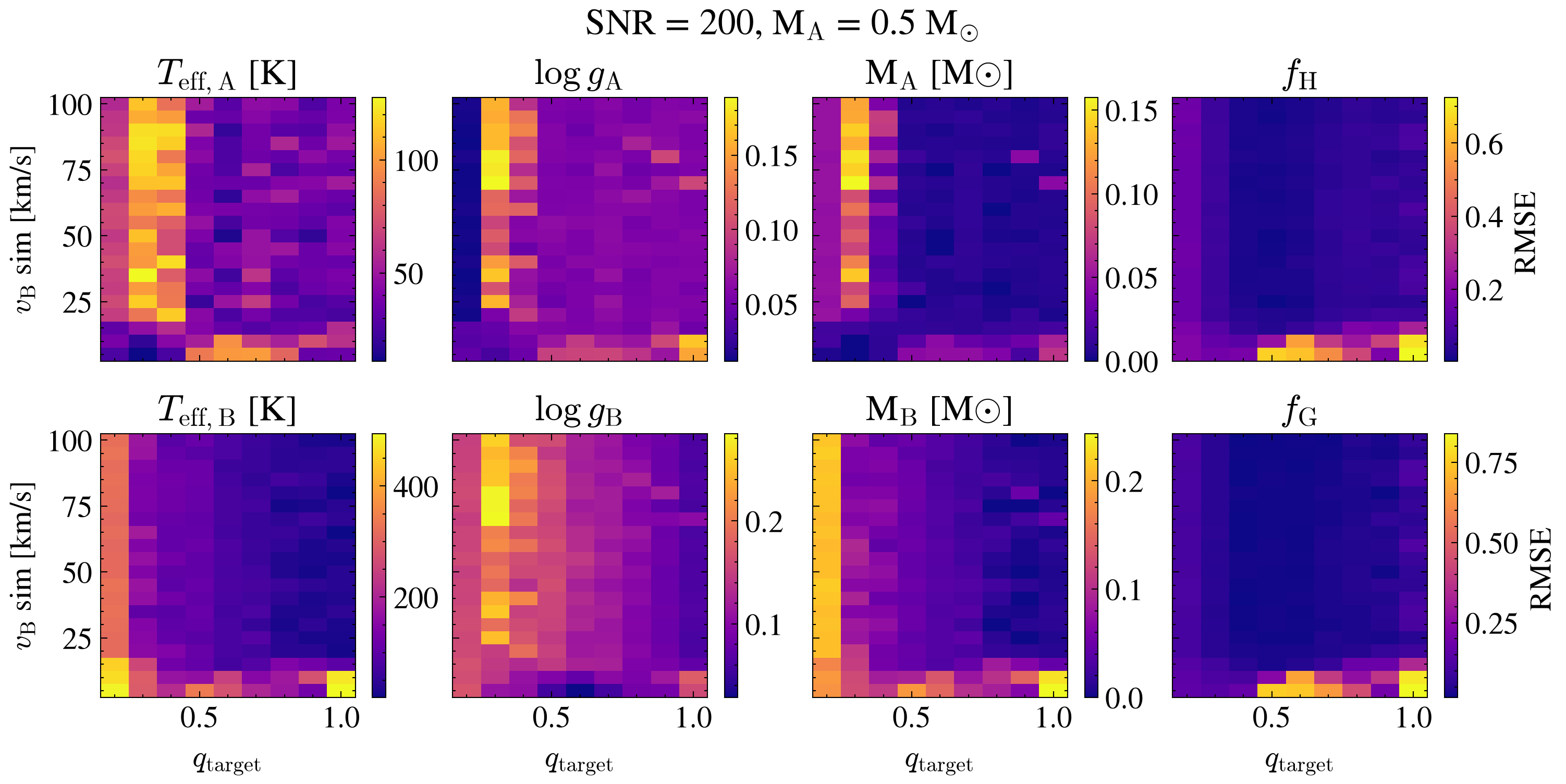}
    \includegraphics[width=0.8\textwidth]{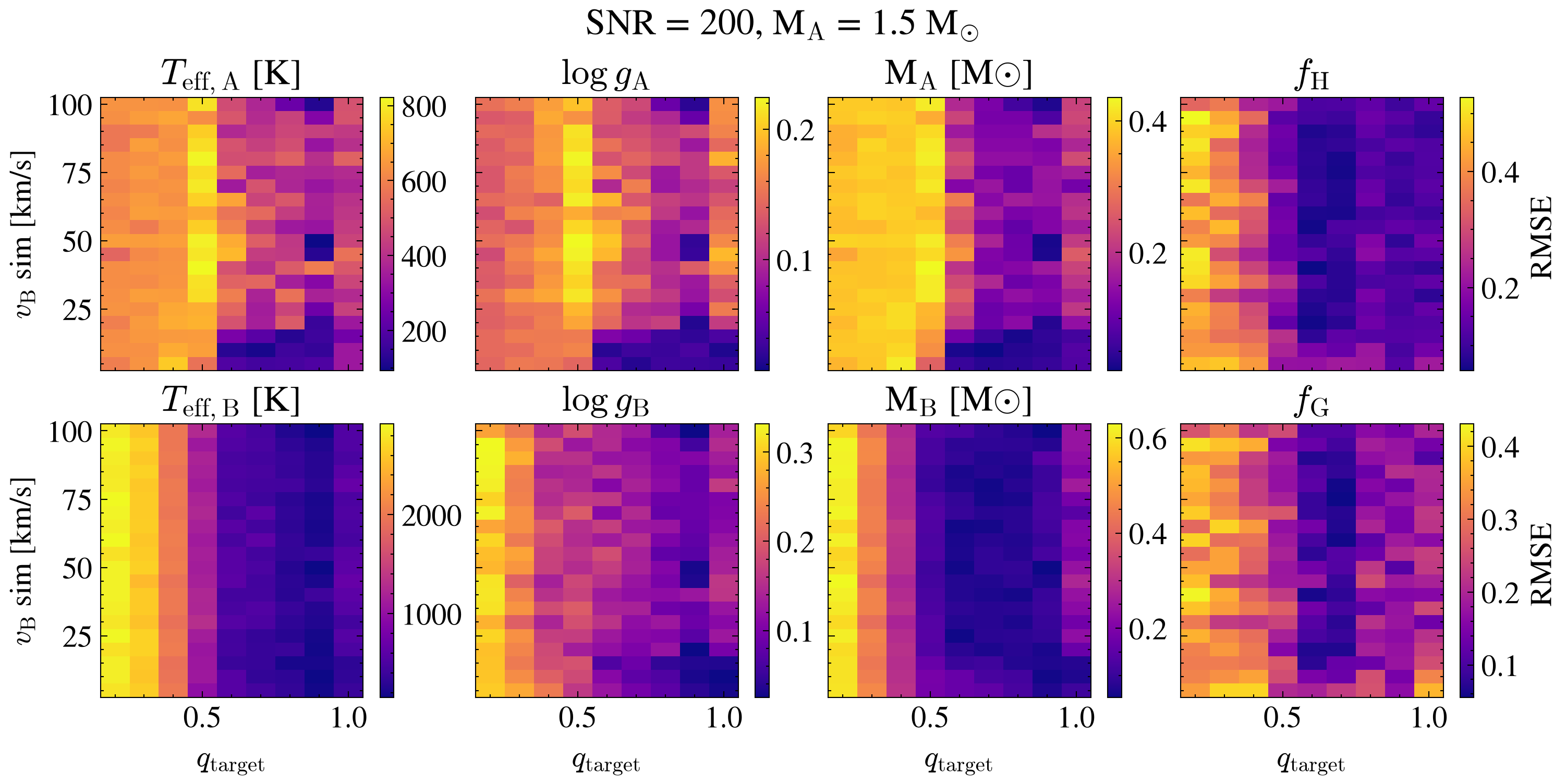}
    \includegraphics[width=0.8\textwidth]{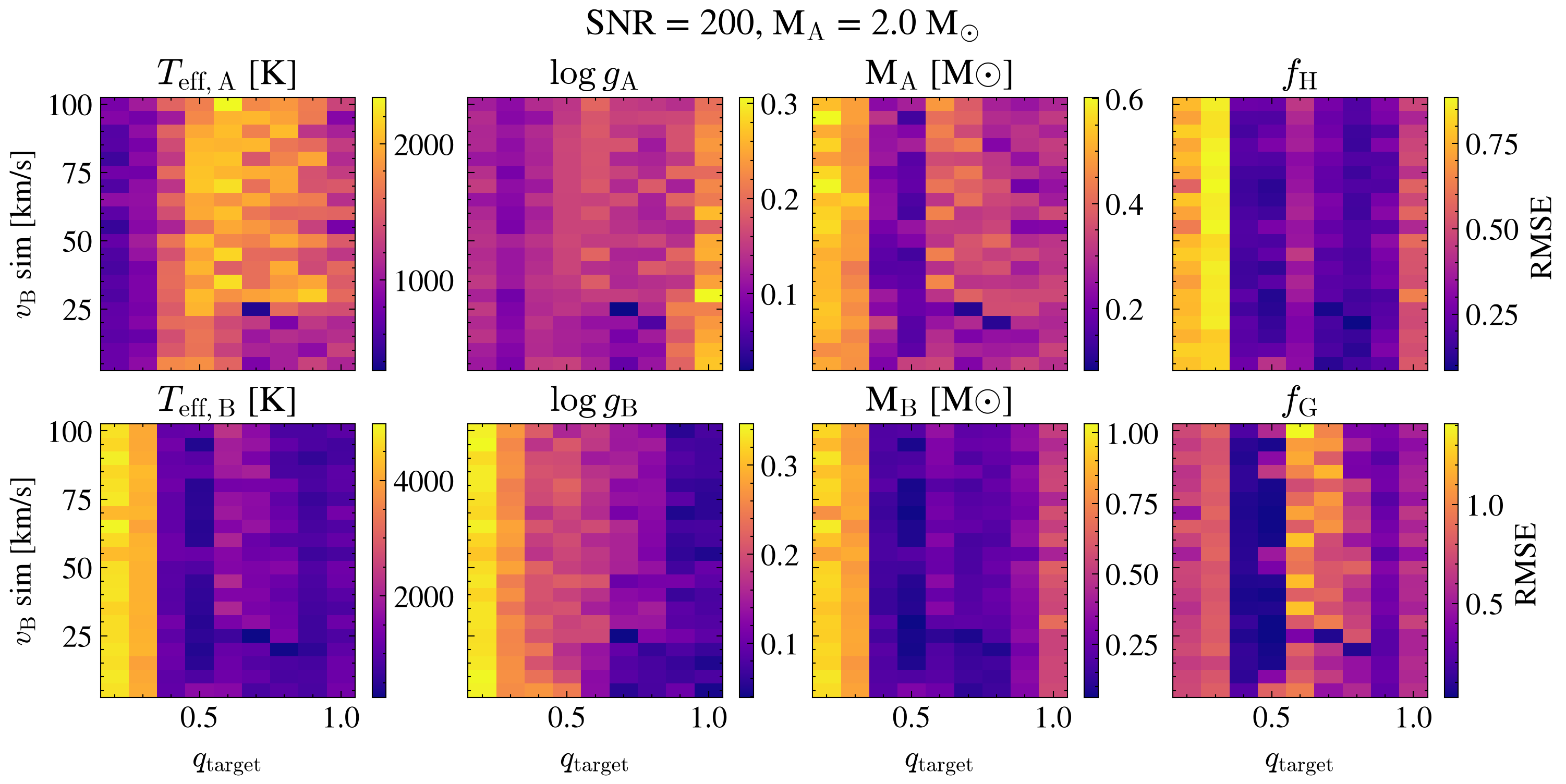}
    \caption{Pipeline performance on synthetic data with SNR = 200. The top two rows show a simulated 0.5 \msun\ primary, middle two a 1.5 \msun\ primary and bottom two a 2 \msun\ primary. For each block, different panels show (left to right) effective temperatures, surface gravities, masses and flux ratios. For the first three, the top panels show the primary and the bottom panels the secondary; for the flux ratios, the top shows the $H$ and the bottom the $G$ band . For each panel, the x-axis shows the mass ratio of the simulated binary, and the y-axis the magnitude of the secondary velocity. Cells in each panel are colour-coded by the RMSE. Analogous to Figure \ref{fig:RMSE}}
    \label{fig:RMSE_app}
\end{figure*}

In Figure \ref{fig:RMSE_app} we see the RMSE on the various parameter recoveries as a function of mass ratio and secondary velocity (with primary velocities fixed at 0). In the main text, we showed this for a 1 \msun\ primary, while here we display the other simulated cases, with a 0.5, 1.5 and 2.0 \msun\ primary, respectively, all with simulated spectra of SNR 200. Again, we observe a breaking down of the secondary recovery below a certain mass ratio, and an overall better recovery of the (brighter) primary parameters. Additionally, we see poor determination of parameters for small velocity separations for the 0.5 \msun\ primary, but not necessarily for the 1.5 and 2.0 \msun\ primaries.

\subsection{SB1 Candidates}

\begin{figure*}
    \centering
    \includegraphics[width=0.6\linewidth]{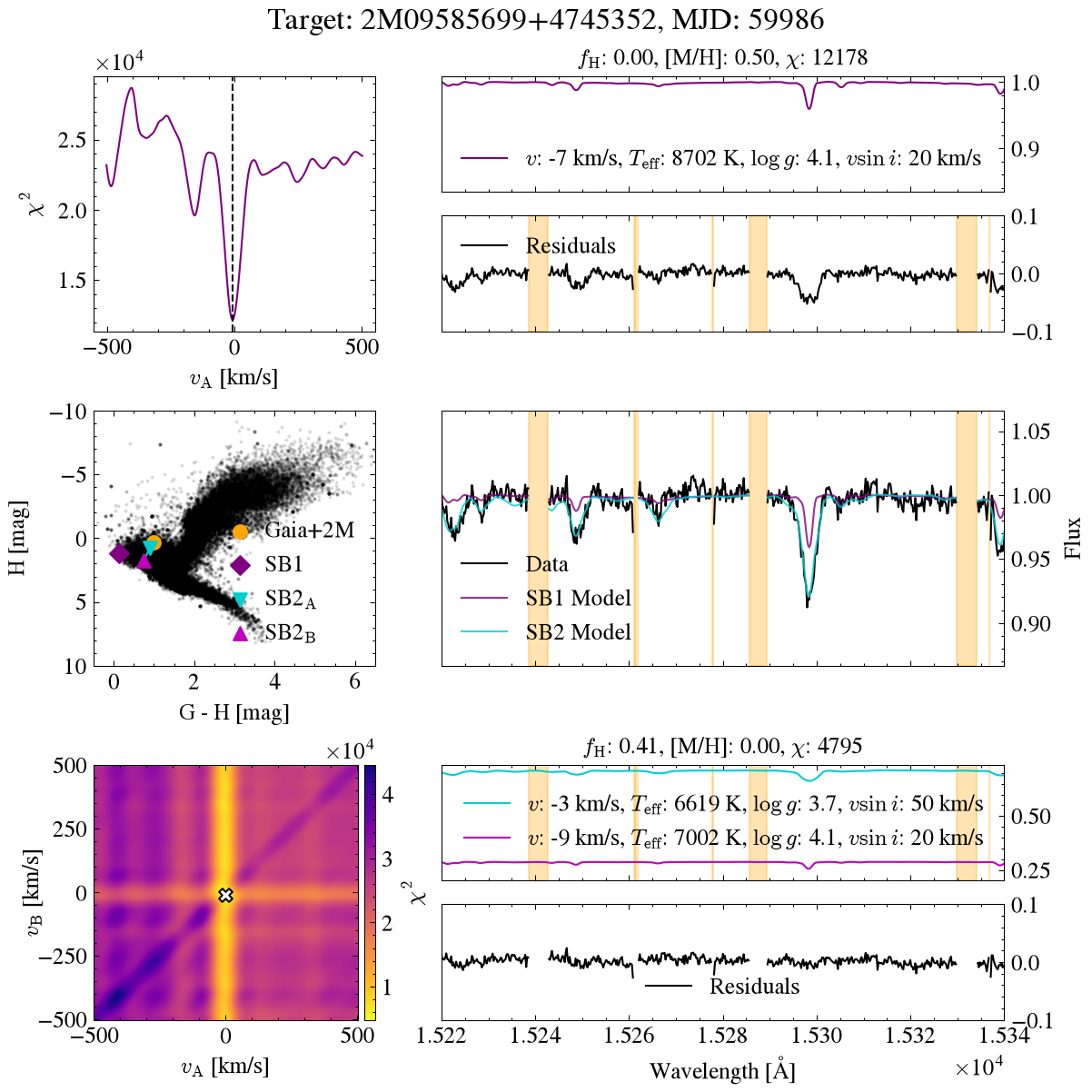}
    \caption{Result of our analysis pipeline for one of the SB1 targets with a high dynamically implied secondary mass.}
    \label{fig:sample_suspic_SB1_a}
\end{figure*}

\begin{figure*}
    \centering
    \includegraphics[width=0.6\linewidth]{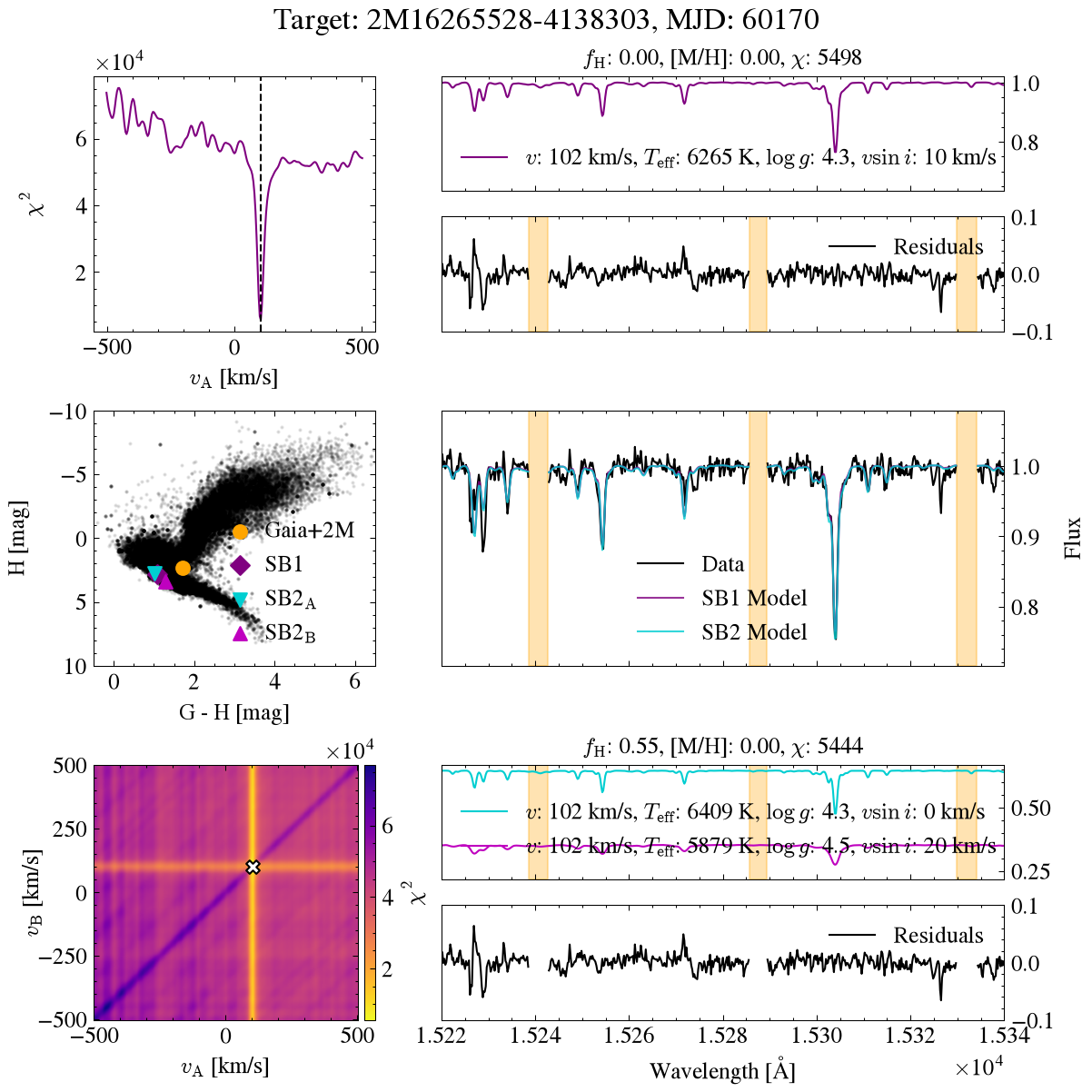}
    \caption{Result of our analysis pipeline for one of the SB1 targets with a high dynamically implied secondary mass.}
    \label{fig:sample_suspic_SB1_b}
\end{figure*}

\begin{figure*}
    \centering
    \includegraphics[width=0.6\linewidth]{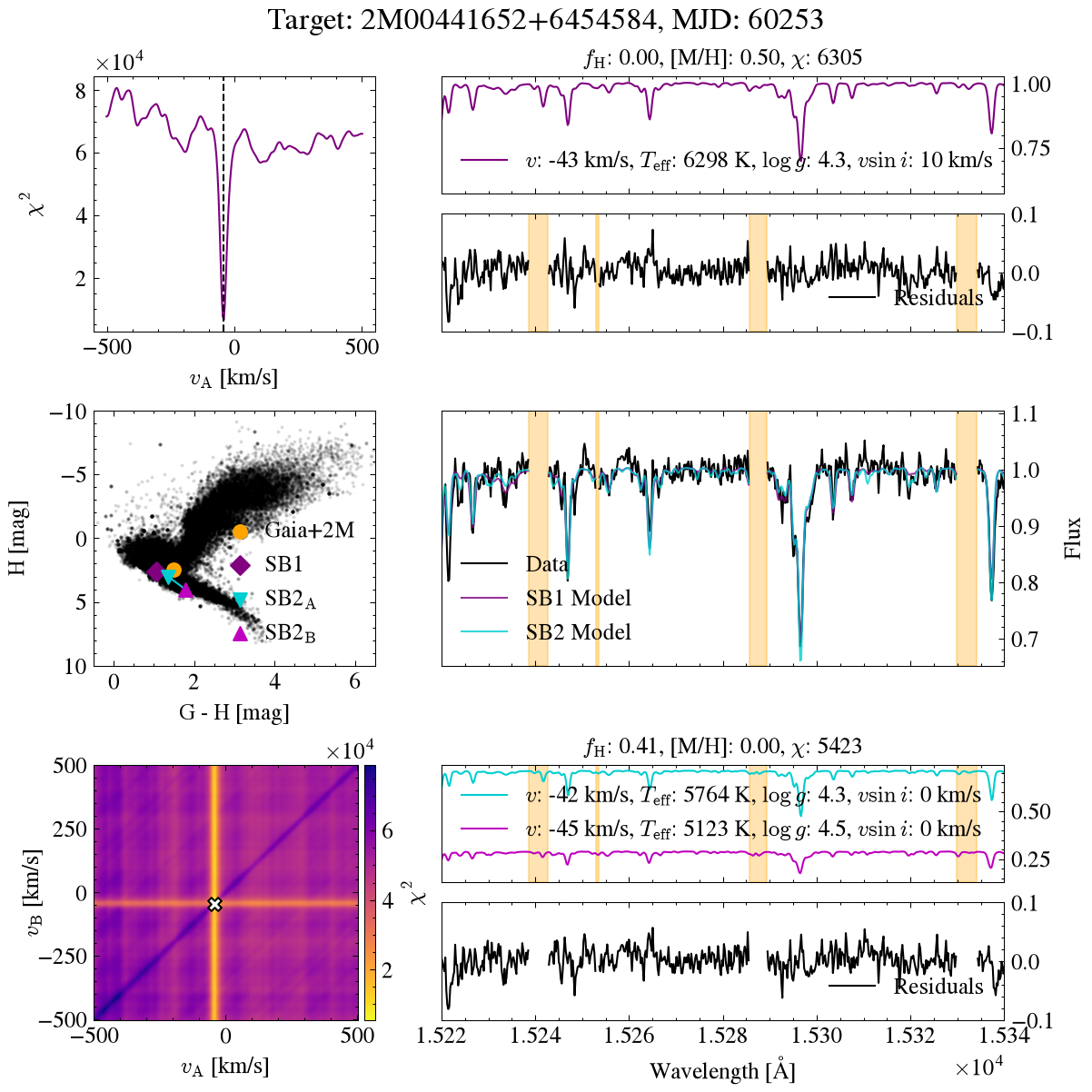}
    \caption{Result of our analysis pipeline for one of the SB1 targets with a high dynamically implied secondary mass.}
    \label{fig:sample_suspic_SB1_c}
\end{figure*}

\begin{figure*}
    \centering
    \includegraphics[width=0.6\linewidth]{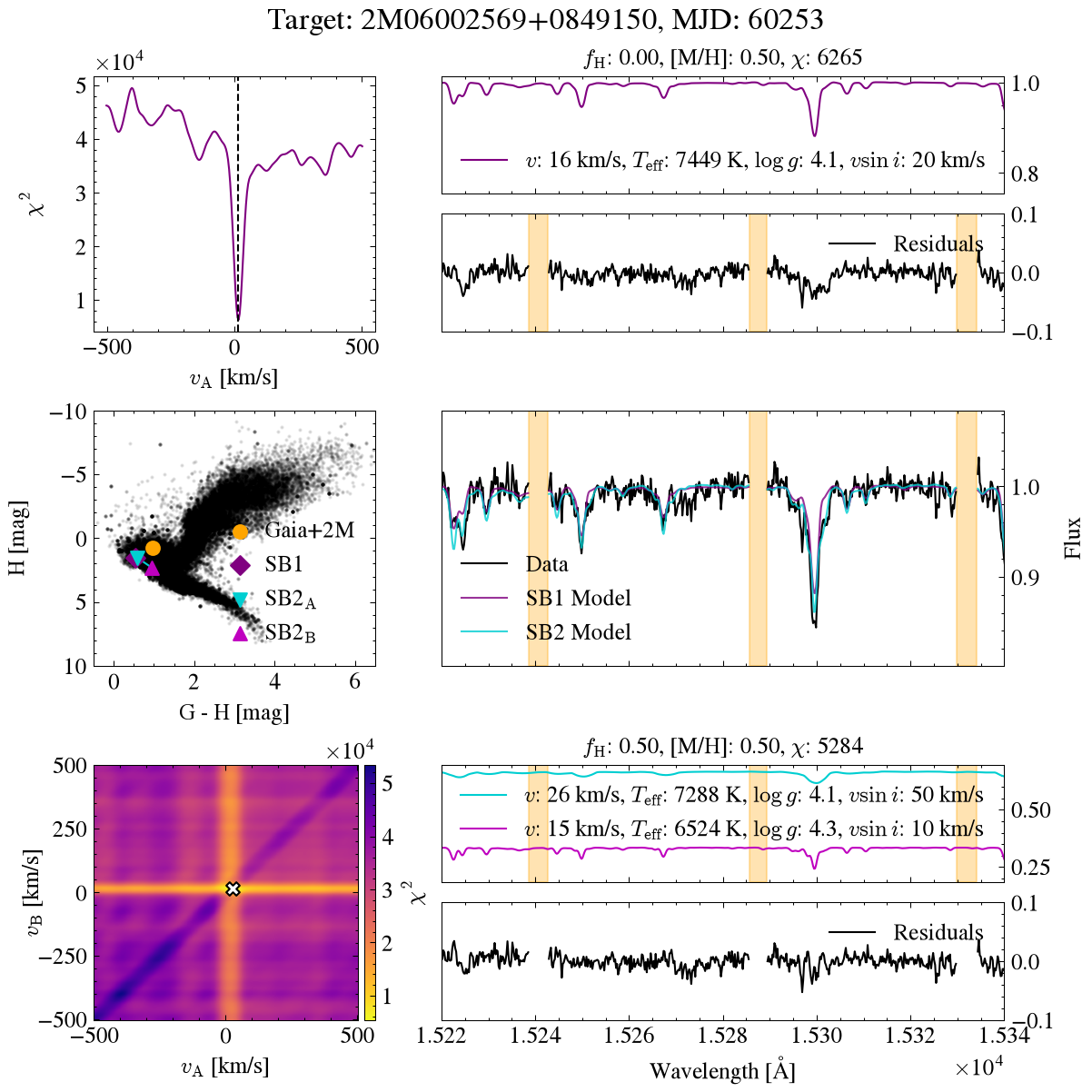}
    \caption{Result of our analysis pipeline for one of the SB1 targets with a high dynamically implied secondary mass.}
    \label{fig:sample_suspic_SB1_d}
\end{figure*}

\begin{figure*}
    \centering
    \includegraphics[width=0.6\linewidth]{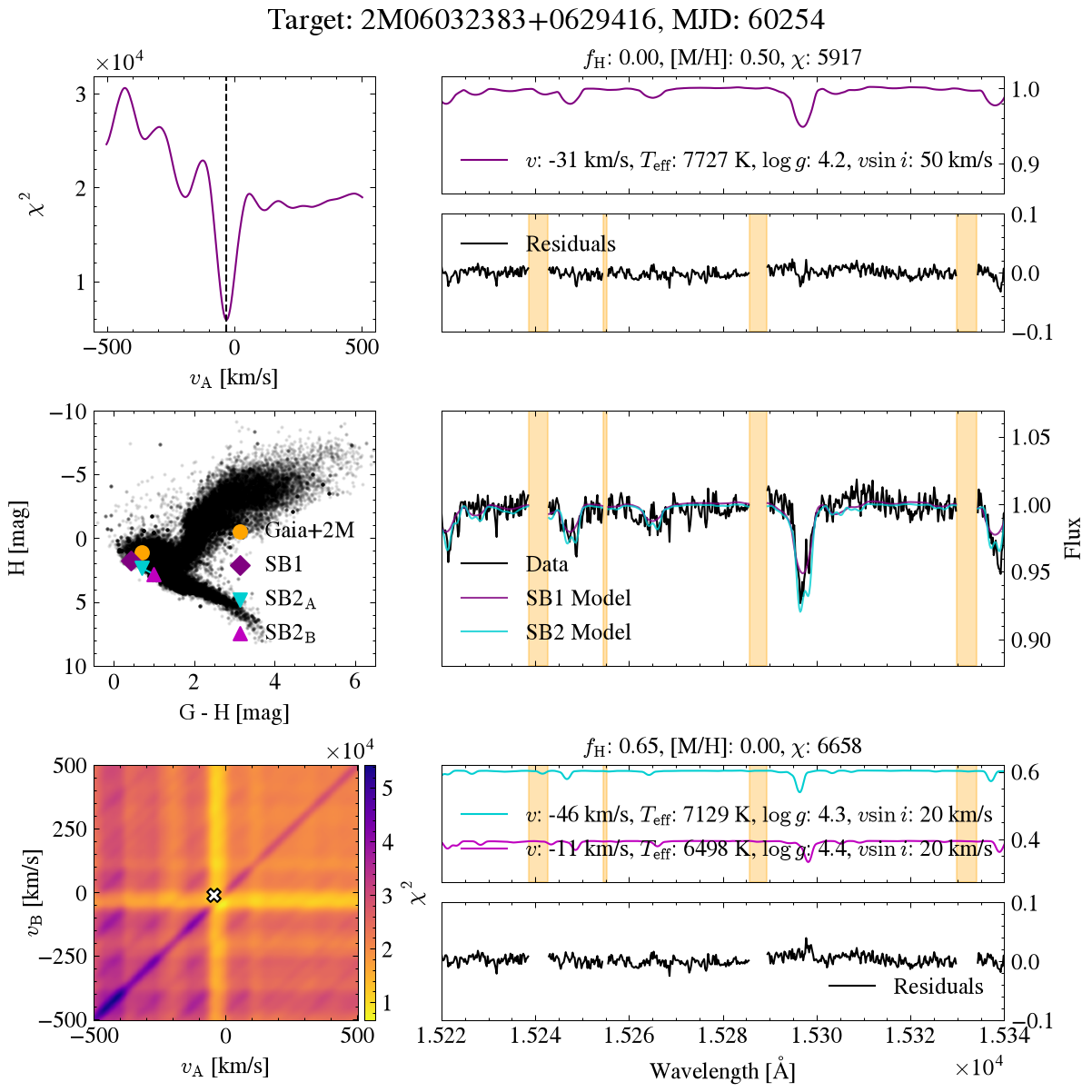}
    \caption{Result of our analysis pipeline for one of the SB1 targets with a high dynamically implied secondary mass.}
    \label{fig:sample_suspic_SB1_e}
\end{figure*}

\begin{figure*}
    \centering
    \includegraphics[width=0.6\linewidth]{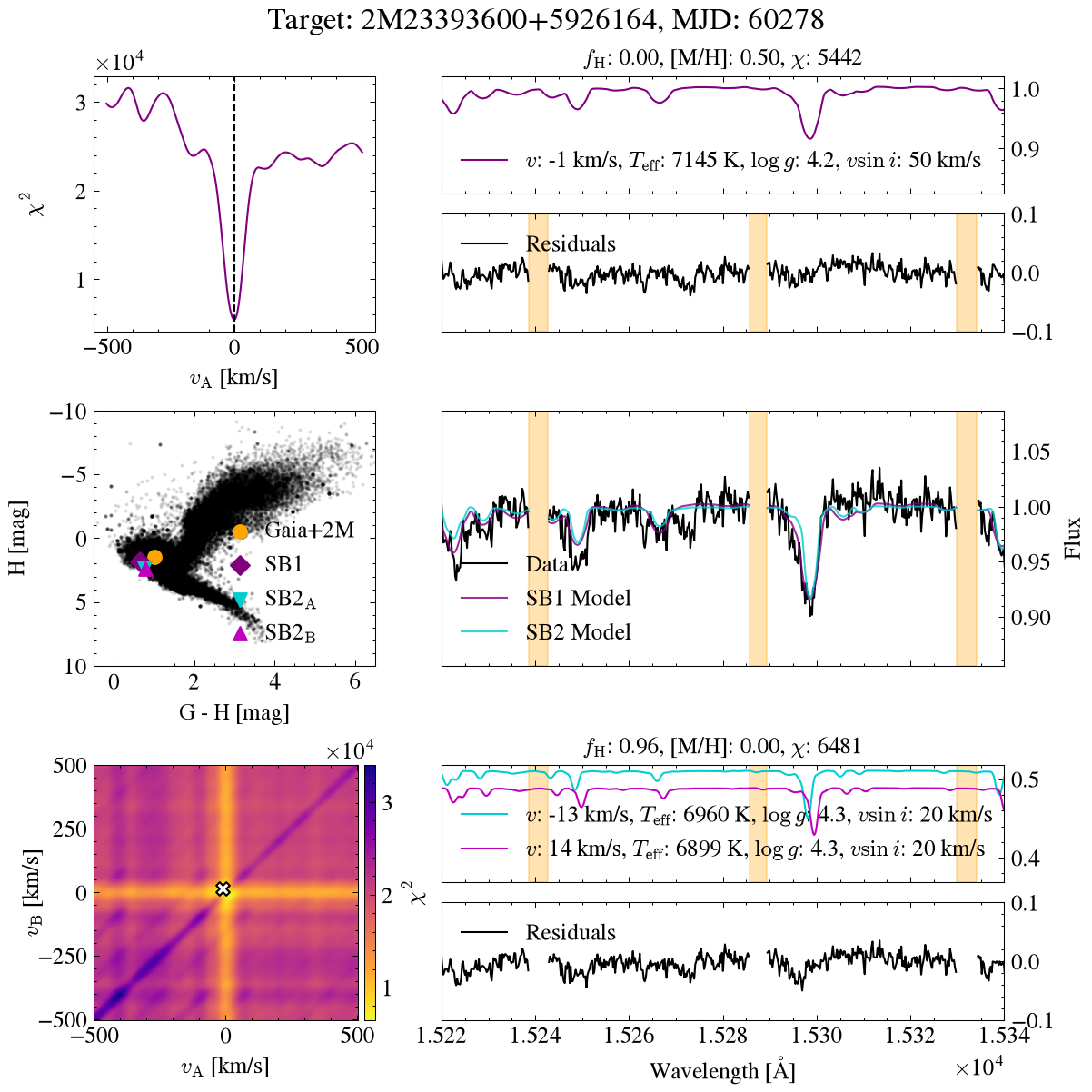}
    \caption{Result of our analysis pipeline for one of the SB1 targets with a high dynamically implied secondary mass.}
    \label{fig:sample_suspic_SB1_f}
\end{figure*}

\begin{figure*}
    \centering
    \includegraphics[width=0.6\linewidth]{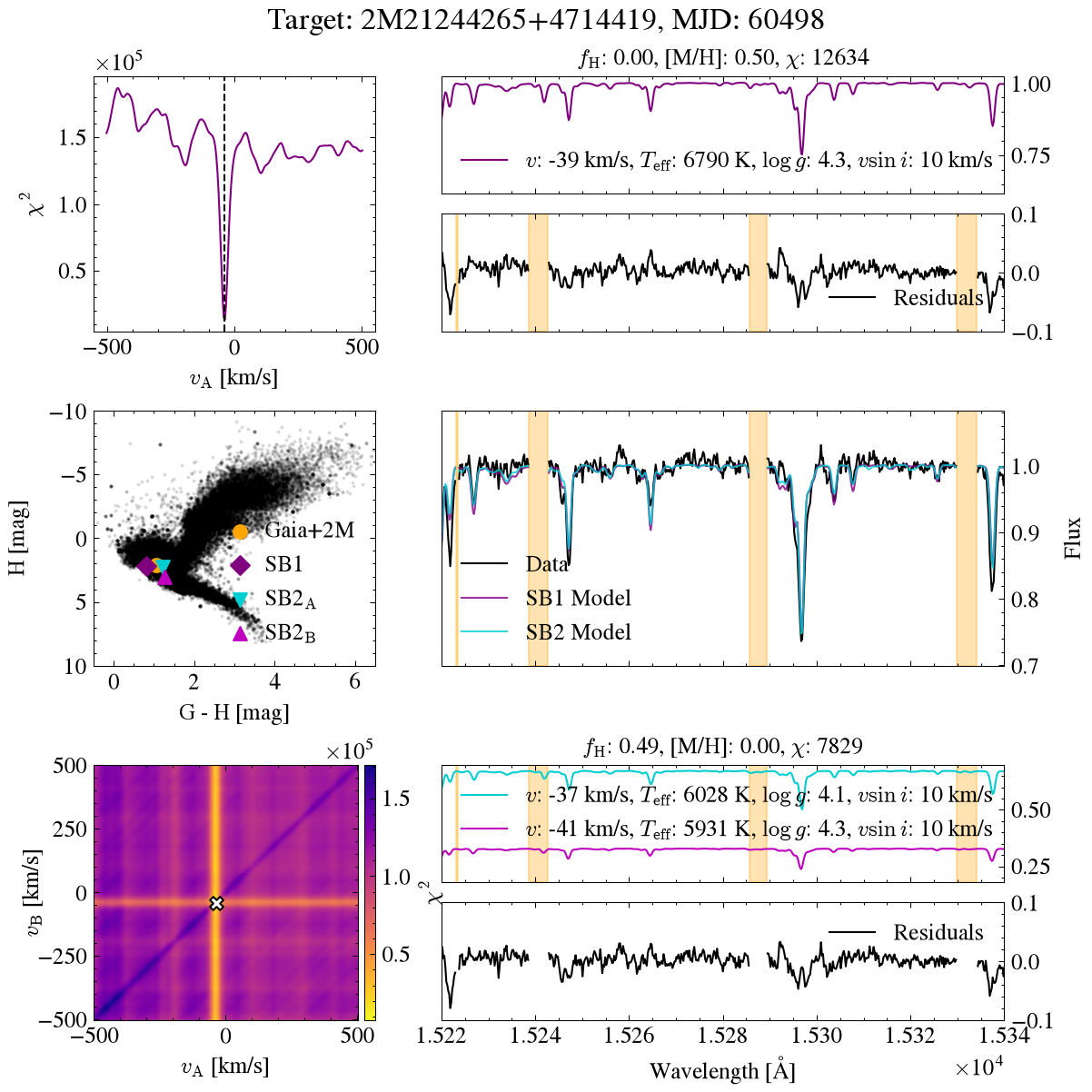}
    \caption{Result of our analysis pipeline for one of the SB1 targets with a high dynamically implied secondary mass.}
    \label{fig:sample_suspic_SB1_g}
\end{figure*}

\begin{figure*}
    \centering
    \includegraphics[width=0.6\linewidth]{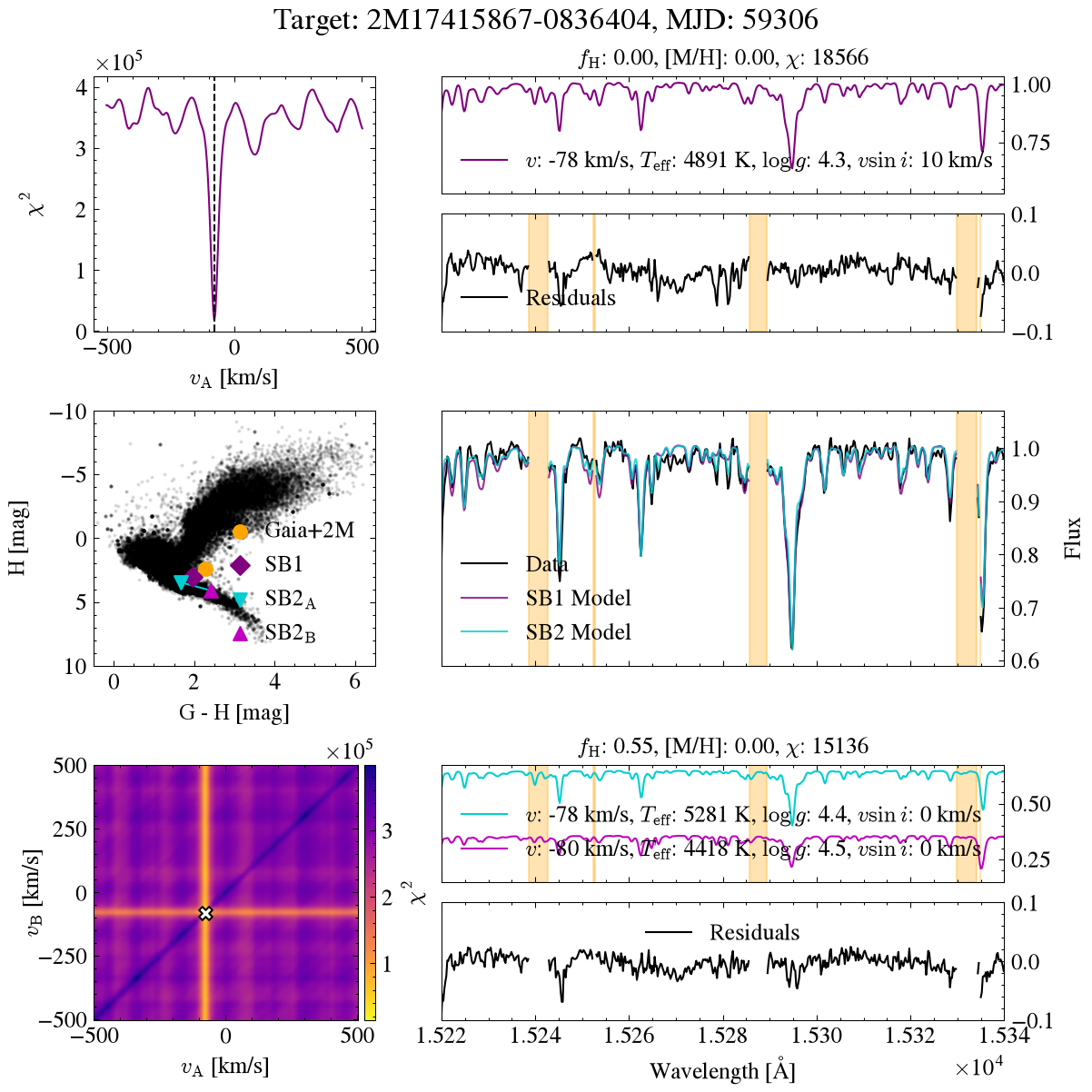}
    \caption{Result of our analysis pipeline for one of the SB1 targets with a high dynamically implied secondary mass.}
    \label{fig:sample_suspic_SB1_h}
\end{figure*}

\begin{figure*}
    \centering
    \includegraphics[width=0.6\linewidth]{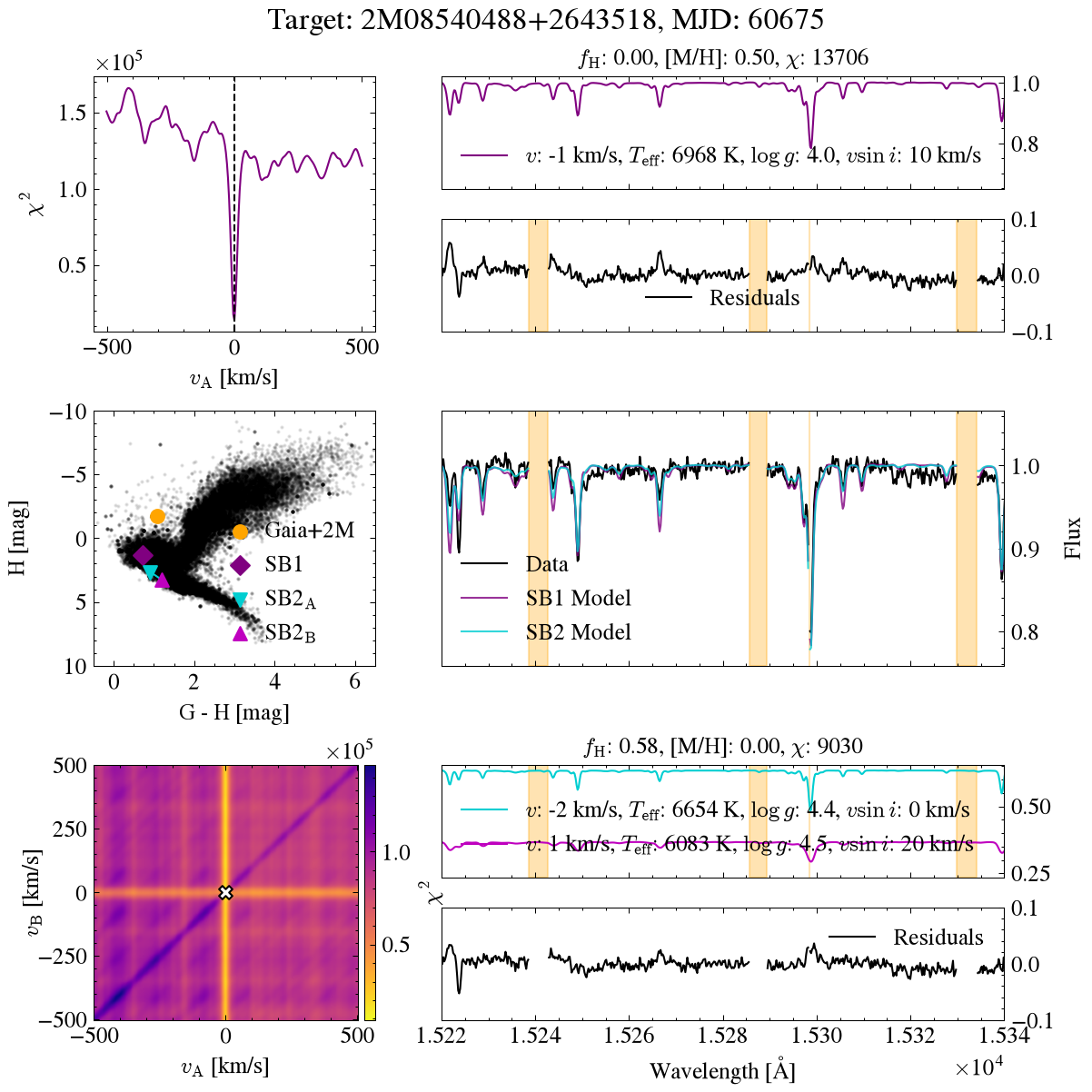}
    \caption{Result of our analysis pipeline for one of the SB1 targets with a high dynamically implied secondary mass.}
    \label{fig:sample_suspic_SB1_i}
\end{figure*}

Figures \ref{fig:sample_suspic_SB1_a} to \ref{fig:sample_suspic_SB1_i} show the remaining SB1 candidate systems with high dynamically inferred secondary masses. One of the systems has already been displayed in Figure \ref{fig:sample_suspic_SB1} in the main text. Similarly to that system, we note comparable quality of spectral fits for the best-fit SB1 and SB2 solutions for each target. Additionally, the SB2 solution consistently suggests approximately the same velocity for the primary and secondary model, thus failing our criteria for SB2 classification. 

\bsp	
\label{lastpage}
\end{document}